\ifdefined\pdfinfoomitdate\pdfinfoomitdate=1\pdftrailerid{}\fi
\documentclass[11pt,letterpaper]{article}
\usepackage[margin=1in,headheight=14pt]{geometry}
\usepackage[T1]{fontenc}
\usepackage{amsmath,amsthm,mathtools,booktabs,etoolbox}
\IfFileExists{newtxtext.sty}{\usepackage{newtxtext,newtxmath}}{\usepackage{txfonts}}
\IfFileExists{inconsolata.sty}{\usepackage[scaled=0.94]{inconsolata}}{}
\usepackage{microtype,xcolor}
\usepackage{algorithm,algpseudocode}
\algrenewcommand\algorithmicindent{1.35em}
\usepackage[font=small,labelfont=bf,labelsep=period]{caption}
\definecolor{ink}{RGB}{21,71,109}
\definecolor{ochre}{RGB}{147,72,16}
\usepackage[round]{natbib}
\usepackage[colorlinks=true,linkcolor=ink,citecolor=ink,urlcolor=ink,
  pdftitle={Online Inverse Linear Optimization with Optimal Regret Rates and Quadratic Overhead per Round}]{hyperref}
\usepackage{bookmark}
\usepackage{tikz}
\newtheorem{theorem}{Theorem}
\newtheorem{lemma}[theorem]{Lemma}
\newtheorem{proposition}[theorem]{Proposition}

\newenvironment{keywords}{\begin{quote}\small\textbf{Keywords.}\enspace\ignorespaces}{\end{quote}}

\AtBeginEnvironment{table}{}
\newcommand{\ball}{\mathbb{B}_2^d}
\newcommand{\R}{\mathbb{R}}
\newcommand{\V}{\mathcal{V}}
\newcommand{\Reg}{\operatorname{Reg}}

\DeclareMathOperator{\tr}{tr}
\DeclareMathOperator*{\argmax}{arg\,max}
\newcommand{\arx}[1]{\href{https://arxiv.org/abs/#1}{\mbox{arXiv:\nolinkurl{#1}}}}
\title{Online Inverse Linear Optimization with\\
  Optimal Regret Rates and Quadratic Overhead per Round}
\author{Zheyu Zhou\\[2pt]
  {\small Department of Mechanical \& Industrial Engineering, University of Toronto}\\
  {\small\texttt{zheyu.zhou@mail.utoronto.ca}}}
\hypersetup{pdfauthor={Zheyu Zhou}}

\date{}
\makeatletter
\renewcommand{\@maketitle}{\vspace*{-1ex}\begingroup\centering
  {\LARGE\bfseries\@title\par}
  \ifx\@author\@empty\else\vskip 1em{\large\@author\par}\fi
  \endgroup\vspace{1em}}
\makeatother

\begin{document}
\maketitle
\begin{abstract}
In online inverse linear optimization, a learner commits to an estimate
of an expert's fixed, unknown linear utility before seeing each menu.
It recommends a maximizer under this estimate and sees only the
expert's choice. On the \(d\)-dimensional Euclidean unit ball, Cai et al.\
obtained \(O(d)\) regret with quadratic work per round beyond menu
optimization. Gupta et al.\ achieved \(O(\sqrt d)\) regret deterministically,
but their work bound grows with time.
Our deterministic learner attains the minimax regret rate
\(O(\sqrt{\min\{T,d\}})\) without knowing the horizon \(T\).
Each round uses one linear optimization call and \(O(d^2)\) additional
exact real operations, with a large absolute constant.
For the strong separation game with known radius \(R\), we obtain
\(O(R\sqrt d)\) cumulative loss with quadratic work per round, answering
a question of Gupta et al.
A fixed variance cutoff limits how many updates our basic rule stores
individually. We spread matrix computations across rounds to keep the work
quadratic. Each group of delayed feedback vectors enters the error bound
through its sum, so opposite vectors cancel.
Separately, we prove that deterministic minimax regret equals
\(2\sqrt T\) for \(1\le T\le 2d-1\).
\end{abstract}
\begin{keywords}
Online inverse optimization, regret bounds, cutting planes, variable metrics
\end{keywords}

\section{Introduction}\label{sec:intro}

A route planner recommends paying a \$3 toll to save ten minutes.
The traveler takes the free route. Were they almost indifferent,
or was the recommendation a costly mistake? The planner sees only
the choice. Tomorrow it must recommend a route from a different menu.

In \emph{online inverse linear optimization} (IO), a learner estimates
the expert's fixed, unknown utility vector \(w\) before seeing each menu.
It recommends a maximizer of estimated utility and sees only the expert's
choice. Regret is the sum of the utility gaps over \(T\) rounds
\citep{barmann17,barmann}.
Both \(w\) and the actions lie in the \(d\)-dimensional Euclidean unit ball.

\citet{cai} achieve \(O(d)\) regret with \(O(d^2)\) work per round beyond
one linear optimization (LO) call. \citet{gupta} attain the optimal
\(O(\sqrt d)\) rate for \(T\ge d\) \citep{sakaue2026}, but their work bound
grows with time. Can we attain the optimal rate with quadratic work in
\emph{every} round?

We attain \(O(\sqrt{\min\{T,d\}})\) regret with one LO call and
\(O(d^2)\) additional work in every round (Theorem~\ref{thm:clock}).
The key is to postpone some matrix updates while controlling the
error caused by changes in the estimate.

In the \emph{strong separation game}, we query \(p\) and see a vector
\(g\) with \(\|g\|_2\le1\). The loss \((w-p)^\top g\ge0\) is hidden.
In IO, half the difference between the expert's action and ours gives
such a reply. Optimality bounds the utility shortfall by twice this loss
(Section~\ref{sec:model}).

For \(\|w\|_2\le R\) with known \(R\), \citet[Section~4]{gupta} ask for
\(O(R\sqrt d)\) loss with \(\operatorname{poly}(d)\) work per round.
Theorem~\ref{thm:clock} gives this loss with quadratic work in each
round. The constant in the work bound is large.

\newpage
\begin{theorem}[Quadratic work in every round]\phantomsection\label{thm:clock}
Fix an integer \(d\ge1\) and a game \ifdefined\ClockExcerpt defined above\else
in Section~\ref{sec:model}\fi. In IO, fix the learner's tie rule before play.
Use the clock rule in Appendix~\ref{app:clock} with the changes in
Appendix~\ref{app:clocksharp}. This deterministic learner needs only \(d\). For every target \(w\in\ball\)
fixed before play and every adaptive legal play, it satisfies
\[
 \Reg_T^{\mathrm{IO}}\le\min\{4.6088\sqrt T,\,6.5178\sqrt d\},\qquad
 \Reg_T^{\mathrm{str}},\,\Reg_T^{\mathrm{hom}}\le3.2589\sqrt d
\]
in the respective games on every prefix of length \(T\ge1\) from initialization.
In IO the learner commits to a nonzero estimate before seeing the menu
and uses one linear optimization (LO) call per round. The bound allows
all maximizing choices on both sides. The vector games use no LO.
Each round uses \(O(d^2)\) additional exact field operations and comparisons,
including initialization in round one. Peak storage is
\(O(d^2\log^2(2d))\) words, including temporary space.
\end{theorem}

\begin{table}[htbp]
\centering
\caption{Unit-ball IO with optimal reports. Averages cover \(T\) rounds. Work excludes LO.
Unstarred rules can commit before the menu and use one call per round.
The starred rule samples after the menu and uses \((dT)^{O(d)}\) approximate
calls per round for \(T\ge2\) with rational feedback and outputs.
Prior bounds count unit-cost square roots. A dash means unstated.
\(\dagger\) With exact feedback, Appendix~\ref{app:table-notes} specializes
Algorithm~4 of \citet{sakaue2026small} to \(\epsilon=1\) and converts Gupta et al.'s skipping rule to IO.
\(\ddagger\)~Very large work constant, \(O(d^2\log^2(2d))\) peak words
(Appendix~\ref{cl:work}).}
\label{tab:history}
\footnotesize
\setlength{\tabcolsep}{3pt}
\begin{tabular}{@{}lccc@{}}
\toprule
Learner & Total regret & Worst-round work & Average work\\
\midrule
Gradient descent \citep{barmann} & \(O(\sqrt T)\) & \(O(d)\) & \(O(d)\)\\
Online Newton step \citep{sakaue2025} & \(O(d\log(2T))\) & \(O(d^2)\) + projection & \(O(d^2)\) + projection\\
Permanent metric \citep{cai} & \(O(d)\) & \(O(d^2)\) & \(O(d^2)\)\\
Matrix weights\({}^*\) \citep{sakaue2026} & \(O(\sqrt d)\) expected & \textemdash & \textemdash\\
Revocable, skipping \citep{gupta}\({}^\dagger\) & \((\tfrac{51}{4}+\tfrac{0.06}{d})\sqrt d\) & \(O(d^3\log^2(2t))\) & \(O(d^2\log(2T))\)\\
Base rule \citep[Alg.~4]{sakaue2026small}\({}^\dagger\) & \(O(\sqrt d)\) & \(O(d^3\log^2(t+2))\) & \(O(d^2\log(T+2))\)\\
Mixture \citep[Alg.~5]{sakaue2026small} & \(O(\sqrt d)\) & \textemdash & \(O(d(d+T)\log(T+2))\)\\
\midrule
This paper, clock rule (Thm.~\ref{thm:clock})\({}^\ddagger\) & \(\le6.5178\sqrt d\) & \(O(d^2)\) & \(O(d^2)\)\\
\bottomrule
\end{tabular}
\end{table}

\paragraph{Which replies need a record?}
We first give a direct update with work polynomial in \(d\)
(Sections~\ref{sec:overview}--\ref{sec:proof}).
The squared speed of the estimate in a changing metric is the
\emph{variance} of the reply. \citet[Proposition~3.3]{gupta} lower a
variance cutoff over time and keep \(O(d\log(2t))\) records in round \(t\).
With a fixed cutoff, at most \(O(d\log(2d))\) records coexist.
We fold low-variance replies into a permanent matrix \citep{cai}.
This reduces future variance but can increase the distance to the
target. One potential controls both the distance and cumulative loss.

\paragraph{How can a reply wait?}
Many records can expire in a single round. To meet the quadratic
work bound, the clock rule limits immediate deletions and prepares
matrix updates over several rounds. The cost of waiting depends on
the sum of the pending replies, so opposite replies cancel.
Section~\ref{sec:schedule} explains the argument.
Appendices~\ref{sec:clocks}--\ref{app:clocksharp} give the full construction
and proof of Theorem~\ref{thm:clock}.

\paragraph{Exact regret at short horizons.}
For \(1\le T\le d\), the arguments of \citet{shivaswamy}
imply deterministic minimax regret \(2\sqrt T\).
Their lower bound uses a fresh coordinate in each round.
We show that each additional coordinate can force two more mistakes,
extending equality through \(T=2d-1\) (Section~\ref{sec:lower-bounds}).

\paragraph{Related work.}
For each prior \(O(\sqrt d)\)-regret rule in Table~\ref{tab:history},
the stated work or LO bound depends on time.
In contextual search, \citet{cosson} achieve \(O(\sqrt d)\) expected loss
with quadratic work per round. They see the context before posting a price.
In IO we commit before seeing the menu. See Appendix~\ref{app:related} for further comparisons.

\section{From choices to separating directions}\label{sec:model}

Fix an integer \(d\ge1\). The target \(w\in\ball=\{x\in\R^d:\|x\|_2\le1\}\)
is fixed before play and hidden from the learner. The environment may use
\(w\), the public history and the current query. The learner sees neither
utilities nor losses. A legal prefix follows the rules from initialization for
\(T\ge0\) rounds, even if play must then stop. An anytime learner does not use the horizon.

\paragraph{Online inverse linear optimization (IO).}
In round \(t\) the learner commits to \(0\ne\hat w_t\in\R^d\).
The environment offers a nonempty compact menu \(X_t\subseteq\ball\).
The learner recommends \(\hat x_t\in\argmax_{x\in X_t}\hat w_t^\top x\)
(a proper choice), then observes \(x_t^\star\in\argmax_{x\in X_t}w^\top x\).
For determinism, fix the learner's tie rule before play. The bounds allow
any maximizers, even if the expert breaks ties after seeing \(\hat x_t\).
Regret is \(\Reg_T^{\mathrm{IO}}=\sum_{t=1}^T w^\top(x_t^\star-\hat x_t)\).

With \(x_{\mathrm{toll}}=0\) and \(x_{\mathrm{free}}=(-10,3)/11\)
in minutes and dollars saved, choosing the free route reveals \(3w_2\ge10w_1\).
The loss \((3w_2-10w_1)/11\) of recommending the toll route remains unknown.

\paragraph{Two vector games.}
In the \emph{strong game}, the learner queries \(p_t\in\R^d\)
and sees only \(g_t\in\ball\) with \(r_t=(w-p_t)^\top g_t\ge0\).
The score \(r_t\) is the loss.
\citet{gollapudi}, \citet{cai} and \citet{gupta} analyze unit replies.
Allowing shorter replies as in \citet[Appendix~A]{gupta} saves a normalization.

In the \emph{homogeneous game}, the learner submits \(\hat w_t\ne0\) and
receives a unit vector \(v_t\) with
\(\hat w_t^\top v_t\le0\le w^\top v_t\). The loss is \(w^\top v_t\).
Write \(\Reg_T^{\mathrm{str}}\) and \(\Reg_T^{\mathrm{hom}}\) for the two
cumulative losses. In dimension one, homogeneous play ends if \(w\) and
\(\hat w_t\) have the same nonzero sign.

\paragraph{One update for all three games.}
The direct rule maps the strong query \(p_t\) to
\begin{equation}\label{eq:estimate}
 \hat w_t=p_t/\max\{1,\|p_t\|_1\}\quad\text{if }p_t\ne0,
 \qquad \hat w_t=-e_1\quad\text{otherwise}.
\end{equation}
In IO use \(g_t=(x_t^\star-\hat x_t)/2\) \citep[Appendix~A.4]{gupta}.
Then \(\|g_t\|_2\le1\) and optimality gives
\(\hat w_t^\top g_t\le0\le w^\top g_t\).
Since \(p_t\) is a nonnegative multiple of \(\hat w_t\),
\begin{equation}\label{eq:half}
 p_t^\top g_t\le0\le w^\top g_t,\qquad
 w^\top(x_t^\star-\hat x_t)=2w^\top g_t\le2r_t .
\end{equation}
The IO loss is at most twice the strong loss, even at \(p_t=0\).
Agreement gives \(g_t=0\). In homogeneous play set \(g_t=v_t\), so
\(w^\top v_t\le r_t\). Both conversions use \(O(d)\) work and space.

For known \(R>0\) and \(\|w_R\|_2\le R\), query \(Rp_t\) in the strong game.
Each reply is legal for \(p_t\) at \(w_R/R\) since
\((w_R-Rp_t)^\top g_t=R(w_R/R-p_t)^\top g_t\). For \(R=0\), query zero.

The clock rule applies~\eqref{eq:estimate} to its internal point \(p_t\).
Its strong query is \(q_t=\alpha p_t\) with \(\alpha>0\)
(Appendix~\ref{cl:units}). In IO the menu may depend on the magnitude of \(\hat w_t\).

\paragraph{Cost model.}
Each exact real operation \((+,-,\times,\div)\) or comparison costs one unit.
Peak space counts all words (reals or indices), including scratch space.
We count LO calls separately and exclude menu storage and oracle costs,
including tie-breaking. Unless stated otherwise, constants are uniform
in \(d\), time and play. Unmarked logs are natural.
Appendix~\ref{app:memory} treats finite memory and gives bit costs for a separate rounded learner.

\section{What should the learner remember?}\label{sec:overview}

How can we shorten steps along a direction we have seen before?
For a reply \(g\), use velocity \(H^{-1}g\) with \(H\) initially \(I\).
For \(H=I+b e_1e_1^\top\) with \(b>0\), \(H^{-1}\) divides the first
component of \(g\) by \(1+b\) and leaves the rest unchanged.

\paragraph{The cost of a step.}
Write \(\|x\|_H^2=x^\top Hx\) for positive definite \(H\).
Starting at \(p\) and holding \(H\) fixed for time \(\alpha\) gives
\[
 \|w-p-\alpha H^{-1}g\|_H^2-\|w-p\|_H^2
 =-2\alpha r+\alpha^2s^2,\qquad
 r=(w-p)^\top g,\quad s^2=g^\top H^{-1}g .
\]
We call \(s^2\) the \emph{variance} of \(g\). The step costs \(\alpha^2s^2\) even when \(r=0\).

\paragraph{Large variance.}
If the variance at the end of the move exceeds a fixed cutoff \(\theta\),
the one-part rule adds \(bgg^\top/s^2\) to \(H\). The new record cancels the variance cost
in the potential. We delete it after sufficient motion along \(g\) in either
direction. To bound the list length, the proof reinserts the survivors in
creation order. Each raises the trace by at most \(b/\theta\) and multiplies
the determinant by at least \(1+b\).

\paragraph{Small variance.}
Even if \(s^2\le\theta\) in every round, the bound \(T\alpha^2\theta\) grows with \(T\).
For \(0<s^2\le\theta\) we make a \emph{light update}, adding
\(\eta gg^\top\) to the permanent part \(B\) of \(H\), initially \(I\).
This reduces variance along \(g\). At the starting point \(p\), it would
raise \(\|w-p\|_B^2\) by \(\eta r^2\). With \(u^2=g^\top B^{-1}g\), Cauchy--Schwarz gives
\[
 \eta r^2\le(\eta u)\,\|w-p\|_B\,r \qquad (r\ge0).
\]
We need \(\eta u\) small enough for the progress term \(-2\alpha r\)
to absorb this increase, yet large enough for the drop in \(\tr(B^{-1/6})\)
to cover the variance cost. This tradeoff requires a bound on \(\|w-p\|_B\).
Proposition~\ref{prop:invariant} bounds distance and cumulative loss together by induction.

\section{The one-part rule}\label{sec:algorithm}

A deletion can change the variance of \(g\), so we test the variance after the move.

Start with \(p=0\), \(H=B=I\) and an empty list. Write \(p_t,H_t,B_t\)
for the values at the start of round \(t\). Store \(W=H^{-1}\)
and \(F\) with \(F^\top F=B^{-1}\), both initially \(I\).
Query \(p_t\) in the strong game and use~\eqref{eq:estimate} in the other games.
In IO use one LO call and the half-difference in Section~\ref{sec:model}.
In the vector games use the reply directly.

\paragraph{Parameters.}
Let \(k=8/5\), \(b=1/(k^2-1)=25/39\) and \(a_0=39/80\). Set
\begin{equation}\label{eq:params}
 K=\frac{\lceil256\sqrt d\rceil}{256},\qquad
 \alpha=\frac{a_0}{K},\qquad
 \theta=(\alpha/2^{22})^3 .
\end{equation}
\(\alpha\) balances \(1/\alpha\) and \(\alpha d\) in the regret bound
(equation~\eqref{eq:coef}). Lemma~\ref{lem:light} explains \(\theta\).
To find \(256K\), scan \(j=1,\ldots,256d\) until \(j^2\ge256^2d\).
Then \(\sqrt d\le K\le(257/256)\sqrt d\).

\paragraph{What a record stores.}
Round \(i\) ends at \(p_i^+=p_{i+1}\). Write \(H_i^-\) for the metric
after all deletions in that round, before the final update. A record
stores the direction \(g_i\), the variance \(s_i^2=g_i^\top(H_i^-)^{-1}g_i\)
and the anchor \(a_i=g_i^\top p_i^+\). Define
\begin{equation}\label{eq:state}
 z_i(x)=1+\frac{g_i^\top x-a_i}{\alpha s_i^2},\qquad
 H=B+\sum_{i\ \mathrm{live}}\frac{b}{s_i^2}g_i g_i^\top .
\end{equation}
Starting at \(1\), \(z_i\) tracks motion along \(g_i\) from the anchor.
The one-part rule deletes the whole record when \(z_i\) first reaches
either wall, \(-k\) or \(k\).

\paragraph{How the point moves.}
Skip zero replies. Otherwise move at velocity \(H^{-1}g\) for time \(\alpha\).
At each hit, delete all records at a wall before resuming with the new velocity.
For \(d=1\), \(w=1\) and strong replies \(1/2\) and \(1\), the first record
slows the second move to \(39/64\). Deleting it restores speed \(1\)
(Figure~\ref{fig:deletion}). Algorithm~\ref{alg:update} handles hits at time \(\alpha\)
before testing \(s^2\).

\begin{algorithm}[tb]
\caption{Direct one-part rule after receiving \(g\) at \(p\)}\label{alg:update}
\begin{algorithmic}
\Statex \emph{Update \(W\) by~\eqref{eq:inverse} after every change to \(H\).}
\If{\(g=0\)}
  \State \Return the current state
\EndIf
\State \(t_{\mathrm{left}}\gets\alpha\)
\While{\(t_{\mathrm{left}}>0\)}
  \State \(\dot p\gets Wg\). Find the first wall time \(\Delta\) along \(p+x\dot p\) (\(+\infty\) if none)
  \State \(\delta\gets\min\{t_{\mathrm{left}},\Delta\}\), \quad \(p\gets p+\delta\dot p\), \quad \(t_{\mathrm{left}}\gets t_{\mathrm{left}}-\delta\)
  \If{\(\delta=\Delta\)}
    \State Mark all records at a wall, even if \(t_{\mathrm{left}}=0\)
    \ForAll{marked records \(i\)}
      \State \(H\gets H-b g_i g_i^\top/s_i^2\). Discard record \(i\)
    \EndFor
  \EndIf
\EndWhile
\State \(p^+\gets p\), \quad \(H^-\gets H\), \quad \(s^2\gets g^\top Wg\)
\If{\(s^2>\theta\)}
  \State Append \((g,s^2,g^\top p^+)\). Set \(H\gets H+bgg^\top/s^2\)
\Else
  \State Compute \(\eta\) and update \(F\) by~\eqref{eq:field}
  \State \(B\gets B+\eta gg^\top\), \quad \(H\gets H+\eta gg^\top\)
\EndIf
\State \Return the updated state with the next query \(p^+\)
\end{algorithmic}
\end{algorithm}

\paragraph{Finding the next wall.}
The slope of \(z_i\) is \(\kappa_i=g_i^\top\dot p/(\alpha s_i^2)\).
Minimize \((\operatorname{sgn}(\kappa_i)k-z_i(p))/\kappa_i\)
over nonzero slopes, using \(+\infty\) for an empty set. Mark all ties
before changing \(H\). Each hit removes at least one record and leaves
the point strictly inside the remaining walls.

\paragraph{Implementing the two matrices.}
We store \(W\) to compute velocities and \(F\) to set the size of a light update.
Neither \(H\) nor \(B\) needs a separate copy. For each change
\(H\gets H+\gamma aa^\top\), including each deletion in a tie, immediately apply
\begin{equation}\label{eq:inverse}
 W\gets W-\frac{\gamma(Wa)(Wa)^\top}{1+\gamma a^\top Wa}.
\end{equation}
The denominator is the ratio of the new determinant to the old one.
It is positive since \(H\succeq B\succeq I\) throughout.

\paragraph{The light update.}
If \(0<s^2\le\theta\), form \(f=Fg\) and \(u^2=f^\top f=g^\top B^{-1}g\).
Here \(s^2\) uses the full metric after deletions, while \(u^2\) uses only its permanent part.
We need \(u\) only to within a factor of two. Set \(U=\|f\|_\infty>0\) in \(O(d)\) work, then double it while \(U^2<u^2\).
Since \(u\le\sqrt d\,\|f\|_\infty\), after \(O(\log(2d))\) doublings
we have \(u\le U<2u\). Set
\begin{equation}\label{eq:field}
 h=\frac{\alpha}{16U},\qquad \eta=h(2+hu^2),\qquad
 F\gets\left(I-\frac{hff^\top}{1+hu^2}\right)F .
\end{equation}
This avoids square roots. The left factor fixes \(f^\perp\) and
scales \(f\) by \(1/(1+hu^2)\). Since \(1+\eta u^2=(1+hu^2)^2\),
its square is \(I-\eta ff^\top/(1+\eta u^2)\).
Write \(F_+\) for the new factor. Since \(F^\top f=B^{-1}g\),
\eqref{eq:inverse} gives \(F_+^\top F_+=(B+\eta gg^\top)^{-1}\).

\section{Analysis of the one-part rule}\label{sec:proof}

To analyze a light update we need the starting distance to \(w\).
Proposition~\ref{prop:invariant} bounds distance and cumulative loss together.
We first bound the total cost \(J_T\) of light updates and the cost \(M_T\)
of the surviving records. Both bounds allow arbitrary replies in \(\ball\).

\subsection{The cost of all light updates}
We charge light updates to the decrease in \(\Phi(B)=\tr(B^{-1/6})\),
which starts at \(d\). Only the proof uses \(\Phi\).
On a light round \(0<s\le u\le1\) since \(H^-\succeq B\succeq I\).
Here \(\alpha\le1/2\).
By~\eqref{eq:field}, \(\alpha/32\le hu\le\alpha/16\), so
\begin{equation}\label{eq:rate}
 \alpha/16\le \eta u=2hu+(hu)^2u
 \le (1/8+1/512)\alpha\le\alpha/7 .
\end{equation}

\begin{lemma}[Light updates]\phantomsection\label{lem:light}
Run Algorithm~\ref{alg:update} from initialization on arbitrary
replies in \(\ball\). With \(P=2^{-15}\), every light update \(B^+=B+\eta gg^\top\) satisfies
\begin{equation}\label{eq:light}
 j:=s^2(1+\eta s^2)\le P\bigl(\Phi(B)-\Phi(B^+)\bigr).
\end{equation}
Thus \(J_T:=\sum_{t\le T:\,\mathrm{light}}j_t\le Pd\) for every \(T\ge0\).
\end{lemma}
\begin{proof}
Put \(X=B^{-1}\), \(Y=(B^+)^{-1}\). Choose orthonormal eigenbases for \(X,Y\)
with eigenpairs \((x_i,\psi_i)\), \((y_j,\varphi_j)\), respectively. Multiply the tangent inequality
\(x_i^{1/6}-y_j^{1/6}\ge x_i^{-5/6}(x_i-y_j)/6\)
by \(|\psi_i^\top\varphi_j|^2\) and sum. Each row and column of weights
sums to one. As in \citet[Lemmas~2.2--2.3]{cai}, this gives
\begin{equation}\label{eq:drop}
 \Phi(B)-\Phi(B^+)\ge\tfrac16\tr(X^{-5/6}(X-Y))
 =\frac{\eta\,g^\top X^{7/6}g}{6(1+\eta u^2)}
 \ge\frac{(\eta u)u^{4/3}}{6(1+\eta u^2)} .
\end{equation}
The equality uses~\eqref{eq:inverse}. The last step applies Jensen's
inequality to \(x^{7/6}\), with masses \((\psi_i^\top g)^2\) at \(x_i\)
and \(1-\|g\|_2^2\) at zero.

The exponent \(4/3\) in~\eqref{eq:drop} explains the cubic cutoff. Indeed,
\(s^2=s^{2/3}s^{4/3}\le\theta^{1/3}u^{4/3}\).
Since \(\eta s^2\le\eta u^2\le1/14\), the ratio of \(j\) to the trace
drop is at most \(6(15/14)^2\cdot16\theta^{1/3}/\alpha<P\).
The decreases telescope to at most \(d\).
\end{proof}

\subsection{The records that survive}
The sum of the stored variances controls regret. The number of records controls work.
\begin{lemma}[Survivors]\phantomsection\label{lem:survivors}
Run Algorithm~\ref{alg:update} from initialization on any finite sequence
of replies in \(\ball\). Its \(m\) live records satisfy
\begin{equation}\label{eq:survivors}
 \sum_{i\ \mathrm{live}}\frac{b s_i^2}{1+b}\le d,\qquad
 (1+b)^m\le\left(1+\frac{mb}{d\theta}\right)^d .
\end{equation}
In particular, \(m=O(d\log(2d))\).
\end{lemma}
\begin{proof}
Following \citet[Lemma~2.7 and Proposition~3.3]{gupta}, start with
\(C=I\) and reinsert only the survivors in order of creation.
Just before inserting \(b g_i g_i^\top/s_i^2\), we have \(C\preceq H_i^-\).
Indeed, all earlier survivors were present at the birth of record \(i\),
and the permanent matrix already dominated \(I\). Hence
\(x=g_i^\top C^{-1}g_i\ge s_i^2\). By~\eqref{eq:inverse}, the drop in
\(\tr(C^{-1})\) is
\[
 \frac{b\|C^{-1}g_i\|_2^2}{s_i^2+bx}
 \ge\frac{b x^2}{(1+b)x}\ge\frac{b s_i^2}{1+b},
\]
using \(\|g_i\|_2\le1\). The drops sum to at most \(d\).
Each insertion multiplies the determinant by \(1+bx/s_i^2\ge1+b\)
and raises the trace by at most \(b/\theta\). The arithmetic--geometric
mean inequality on the eigenvalues gives the second bound.
With \(y=m/d\) and \(a=\log(1+b)>0\), it implies
\(ay\le\log(1+b/\theta)+\log(1+y)\). Now
\(\log(1+y)\le ay/2+O_a(1)\) by maximizing the difference, and
\(\theta^{-1}=O(d^{3/2})\).
\end{proof}

\subsection{One inequality for every prefix}\label{sec:potential}
To avoid a logarithmic factor in regret, weight each survivor by
its variance. Set \(M_T=\sum_{i\ \mathrm{live\ after}\ T}b k^2s_i^2\).
Define \(A=(1+b)k^2=4096/975\), \(c=b(k-1)=5/13\) and
\(\lambda=2(1-c)=16/13\). Lemmas~\ref{lem:light} and~\ref{lem:survivors}
give the dimension bound in
\begin{equation}\label{eq:floor}
 J_T+M_T\le\min\{(A+P)d,\,2T\}.
\end{equation}
For the time bound, each light round contributes \(j_t\le 1+1/14<2\).
Each survivor contributes at most \(bk^2=1+b<2\) and was born on a
distinct nonlight round.

\begin{proposition}[Distance and cumulative loss]\phantomsection\label{prop:invariant}
Fix \(T\ge0\) and run Algorithm~\ref{alg:update} from initialization
on any \(g_1,\ldots,g_T\in\ball\).
For every \(w\in\ball\) with \(r_t=(w-p_t)^\top g_t\ge0\) for \(1\le t\le T\),
\begin{equation}\label{eq:prefix}
 \|w-p_{T+1}\|_{B_{T+1}}^2+\lambda\alpha\sum_{t=1}^T r_t
 \le\|w\|^2+\alpha^2(J_T+M_T).
\end{equation}
\end{proposition}
\begin{proof}
How can we delete a record without losing progress?
Write \(y_i=z_i(w)\). The record adds
\(\alpha^2 b s_i^2(z_i(p)-y_i)^2\) to the squared distance in \(H\).
Subtract the smaller of its two wall values. This preserves the
derivative and leaves a nonnegative term at either wall. Set
\begin{equation}\label{eq:potential}
 \begin{aligned}
 L(z,y)&=(z-y)^2-(k-|y|)^2=z^2-2yz+2k|y|-k^2,\\
 \V&=\|w-p\|_B^2+\alpha^2\sum_{i\ \mathrm{live}} b s_i^2 L(z_i(p),y_i).
 \end{aligned}
\end{equation}
Deleting a record cannot increase \(\V\), even at a tie. A live record can
contribute a negative term, but \(L(z,y)\ge-k^2\) for \(|z|\le k\). Thus
\(\|w-p_{T+1}\|_{B_{T+1}}^2\le\V_{T+1}+\alpha^2 M_T\).
The learner never needs \(w\) or \(\V\).

\paragraph{Motion.}
For \(g\ne0\), let \(p(x)\) be the point at time \(x\) in the round,
\(r=(w-p(0))^\top g\) and \(\xi(x)=g^\top(p(x)-p(0))\).
Each deletion decreases \(H\), so the slope \(g^\top H^{-1}g\) of
\(\xi(x)\) can only increase. Thus \(\xi(x)\) lies below its chord and
\(0\le\xi=\xi(\alpha)\le\alpha s^2\), even with endpoint hits.
The gap \(e=\alpha s^2-\xi\ge0\) vanishes if no record leaves.
For a record born at the endpoint,
\begin{equation}\label{eq:sign}
 \alpha s^2 y_i=\alpha s^2+g^\top(w-p^+)=r+e .
\end{equation}
On each segment the varying part of \(\V\) is exactly
\(\|w-p(x)\|_H^2\), with derivative \(-2r+2\xi(x)\).
Including the nonpositive jumps, the change before the final update is
\begin{equation}\label{eq:motion}
 \Delta_{\mathrm{move}}\V\le-2\alpha r+2\int_0^\alpha\xi(x)\,dx
 \le-2\alpha r+\alpha\xi=-2\alpha r+\alpha^2s^2-\alpha e .
\end{equation}

\paragraph{New record.}
At birth \(z=1\). Since \(r\ge0\), \eqref{eq:sign} gives \(y_i\ge0\).
Using \(b(1-k^2)=-1\), the new term
\(\alpha^2s^2 b L(1,y_i)=-\alpha^2s^2+2c\alpha(r+e)\)
cancels the variance cost in~\eqref{eq:motion}, giving
\begin{equation}\label{eq:ordinary}
 \Delta\V\le-\lambda\alpha r-(1-2c)\alpha e\le-\lambda\alpha r .
\end{equation}

\paragraph{Light update.}
Suppose for now that \(\|w-p(0)\|_B\le5\). Then \(0\le r\le5u\)
by Cauchy--Schwarz. The constant \(5\) leaves room for errors in
Appendix~\ref{app:robustproofs}. At \(p^+\) the score is \(r-\xi\), so changing \(B\)
increases the squared distance by
\[
 \eta(r-\xi)^2\le\eta r^2+\eta\alpha^2s^4
 \le(5\alpha/7)r+\eta\alpha^2s^4
\]
by~\eqref{eq:rate}. As \(5/7<2c\), adding~\eqref{eq:motion} gives
\(\Delta\V\le-\lambda\alpha r+\alpha^2j\).
This is the only step that needs a bound on the starting distance.

\paragraph{Closing the induction.}
At \(T=0\), \(\V_1=\|w\|^2\) and \(J_0=M_0=0\).
For \(T\ge1\), assume~\eqref{eq:prefix} for every shorter prefix.
By~\eqref{eq:floor} and nonnegativity of losses, every starting squared
distance through round \(T\) is at most
\(E^2:=1+\alpha^2d(A+P)\le2+2^{-17}<25\), since \(a_0^2 A=624/625\).
This verifies the distance bound for each light update. A zero reply changes nothing.
Summing gives \(\V_{T+1}+\lambda\alpha\sum_{t\le T}r_t
\le\|w\|^2+\alpha^2 J_T\).
Adding \(\alpha^2 M_T\) proves~\eqref{eq:prefix}.
\end{proof}

\paragraph{Regret of the direct rule.}
Let \(\zeta=K/\sqrt d\in[1,257/256]\). Equations~\eqref{eq:floor}
and~\eqref{eq:prefix} give
\begin{equation}\label{eq:coef}
 \frac{\Reg_T^{\mathrm{str}}}{\sqrt d}\le
 \frac{E^2}{\lambda\alpha\sqrt d}
 =\frac{\zeta/a_0+a_0(A+P)/\zeta}{2(1-c)}<3.331 .
\end{equation}
By convexity in \(\zeta>0\), it suffices to substitute \(1\) and
\(257/256\). Both values are below \(3.331\).
By Section~\ref{sec:model}, the same bound holds in homogeneous play
and IO regret is below \(6.662\sqrt d\). These bounds hold from
initialization on every legal prefix for every fixed \(w\in\ball\),
including all maximizing choices in IO.

\paragraph{Work and space.}\label{sec:complexity}
With \(m=O(d\log(2d))\) live records at the start, a round has at most
\(m\) deletions and \(m+1\) segments. Each velocity and scan costs
\(O(d^2+md)\). Rank-one updates take \(O(d^2)\) each, including
\eqref{eq:field} via \(f^\top F\). Thus a round uses
\(O(d^3\log^2(2d))\) operations and \(O(d^2+md)\) words including
temporary storage. Initialization costs \(O(d^2)\).
Reusing list slots avoids absolute time indices.
Each record leaves at most once, so the first \(T\) rounds have at most
\(2T\) segments. Average work is \(O(d^2\log(2d))\) for every \(T\ge1\).

\subsection{From direct updates to quadratic work}\label{sec:schedule}
The direct rule answers the question of \citet[Section~4]{gupta},
but may scan \(O(d\log(2d))\) records repeatedly in one round.
The clock rule caps immediate deletions at level~0. Since its variance
cutoff there is independent of \(d\), the determinant argument in
Lemma~\ref{cl:budget} gives \(O(d)\) live records. Level~0 needs only
a constant number of \(O(d^2)\) scans per round. Slower levels group
small replies for later use.

\paragraph{The cost of waiting.}
A move \(v\) changes the total score of the waiting replies in \(I\) by
\[
 \sum_{i\in I}\bigl((w-p-v)^\top g_i-(w-p)^\top g_i\bigr)
 =-v^\top\sum_{i\in I}g_i .
\]
Opposite replies cancel. The rule keeps merged groups intact and tests
the variance of each sum before letting it wait longer.
Lemma~\ref{cl:adjacent} bounds the cost of intervening moves.
A hypothetical final update accounts for replies still waiting
(Appendix~\ref{cl:induction}).

\paragraph{The work in a single round.}
The slower levels have periods \(n=1,2,4,\ldots\).
For \(n\ge2\), the last possible arrival leaves \(n/2\) rounds to prepare the update.
Doubling \(n\) doubles this time but multiplies the leading matrix cost
bound by only \(7/4\). Even at simultaneous deadlines, the per-round
bounds sum geometrically with ratio \(7/8\). The quadratic bound holds with
one part per record and includes canceled work (Appendix~\ref{cl:work}).

\paragraph{The \(\sqrt T\) bound.}
By~\eqref{eq:half}, the observed IO replies remain legal for
\(\rho w\), \(0<\rho\le1\). On this path, regret scales by \(\rho\)
and the initial squared distance by \(\rho^2\). Applying~\eqref{cl:target} gives
\(\Reg_T^{\mathrm{IO}}=O(\rho\sqrt d+T/(\rho\sqrt d))\).
For \(1\le T\le d\), \(\rho=\sqrt{T/d}\) makes both terms \(\sqrt T\).
For \(T>d\), use the dimension bound. Only the proof uses \(T\)
(Appendix~\ref{cl:induction}). Appendix~\ref{app:clocksharp} adjusts the step size
and splits large records to obtain the constants in Theorem~\ref{thm:clock}.

\section{Minimax regret and the exact short-horizon value}\label{sec:lower-bounds}

The IO regret rate in Theorem~\ref{thm:clock} remains optimal even among
policies that know the horizon before play.
For \(d,T\ge1\), let \(V_{d,T}=\inf_{\pi}\sup_{w\in\ball,\,\mathcal E}
\mathbb E_{\pi,\mathcal E,w}[\Reg_T^{\mathrm{IO}}]\) denote minimax IO regret.
The policy \(\pi\) includes tie-breaking and may
use \(T\). Given \(\pi\), the environment fixes \(w\) and its adaptive
strategy \(\mathcal E\) before the learner's private draws.
Strategies are measurable for the Hausdorff Borel structure on menus
(Appendix~\ref{app:table-notes}). Restricting \(\pi\) to deterministic
policies gives \(V^{\mathrm{det}}_{d,T}\).

\begin{theorem}[Minimax regret]\phantomsection\label{thm:minimax}
For every \(d,T\ge1\),
\[
 \sqrt{\min\{T,d\}}\le V_{d,T}\le V^{\mathrm{det}}_{d,T}
 \le \min\{2\sqrt T,\,6.5178\sqrt d\}.
\]
For deterministic policies, \(V^{\mathrm{det}}_{d,T}\ge 2\sqrt{\min\{T,2d-1\}}\).
In particular,
\[
 V^{\mathrm{det}}_{d,T}=2\sqrt T\qquad(1\le T\le2d-1).
\]
\end{theorem}

\begin{proof}
We first lower bound the regret of any randomized policy.
Set \(m=\min\{T,d\}\). Before play draw \(\sigma\) uniformly from
\(\{\pm1\}^m\), independently of the learner, and let
\(w=\sum_{i=1}^m\sigma_i e_i/\sqrt m\).
Offer \(\{\pm e_i\}\) for \(i\le m\), then repeat the last menu.
Given the learner's private draws and the past, each new sign remains
fair. Each fresh axis therefore costs \(1/\sqrt m\) in expectation.
Later losses are nonnegative, so some fixed sign vector forces expected
regret at least \(\sqrt m\) \citep[cf.\ Proposition~2.2]{sakaue2026}.

\noindent\textbf{Upper bound.}\enspace
Start at \(p_1=0\), commit by~\eqref{eq:estimate} and set \(p_{t+1}=p_t+g_t\).
This is the Preference Perceptron \citep[Algorithm~1 and Theorem~1]{shivaswamy}
with internal weight \(2p_t\). At zero every action maximizes that objective.
By~\eqref{eq:half}, \(\|p_{t+1}\|_2^2\le\|p_t\|_2^2+1\), so
\(\Reg_T^{\mathrm{IO}}=2w^\top p_{T+1}\le2\sqrt T\).
When \(T\) is known, choose this policy or the one in
Theorem~\ref{thm:clock} according to which bound is smaller.
Randomized policies include the deterministic ones, proving the first display.

\noindent\textbf{Two rounds per additional coordinate.}\enspace
The sign construction in the proof of \citet[Lemma~2]{shivaswamy}
matches \(2\sqrt T\) for \(T\le d\). To go beyond \(d\), we use the
previous expert actions to construct a second pair for each new axis.

Fix \(d,T\ge1\) and a deterministic IO policy for \(T\), including its
tie rule. Simulate \(s=\min\{T,2d-1\}\) rounds before play.
On each antipodal pair the simulated expert takes the action opposite the
recommendation, so \(g_j=x_j^\star\). Start with \(\{\pm e_1\}\) and maintain
\[
 S_k=\sum_{j=1}^k g_j,\qquad
 \|S_k\|_2^2=k,\qquad S_k^\top g_j>0\quad(1\le j\le k).
\]
The norm controls regret and the inequalities keep earlier choices optimal.
After each odd \(k<s\), offer the pair on the next unused axis and write
\(g=g_{k+1}\). Since \(g\) is orthogonal to all
earlier replies, \(S_k+g\) preserves their inner products and has inner
product one with \(g\). Its squared norm is \(k+1\).
If another round is needed, offer \(\{\pm h\}\) with
\[
 h=\frac{S_k-kg}{\sqrt{k(k+1)}}.
\]
This unit vector is orthogonal to \(S_k+g\). For either reply
\(g_{k+2}=\varepsilon h\), \(\varepsilon\in\{-1,1\}\), we have
\[
 S_{k+2}=\left(1+\frac{\varepsilon}{\sqrt{k(k+1)}}\right)S_k
       +\left(1-\varepsilon\sqrt{\frac{k}{k+1}}\right)g.
\]
Both coefficients are positive for \(k\ge1\), so all previous inner
products stay positive. Also \(S_{k+2}^\top g_{k+2}=1\) and
\(\|S_{k+2}\|_2^2=k+2\). We may stop after either round, giving
\(1+2(d-1)\) rounds in total if needed.

Now fix \(w=S_s/\sqrt s\) and the recorded menus before actual play.
The target is unit and \(w^\top g_j>0\) makes every simulated expert
choice unique. By determinism, replay reproduces all recommendations
and incurs \(2w^\top S_s=2\sqrt s\) regret. If \(T>s\), repeating the
last pair adds nonnegative regret.
This proves the deterministic bound, including \(d=1\).
\end{proof}

\paragraph{Longer horizons.}
For every \(\epsilon>0\), all sufficiently large \(d\) and \(T\ge13d\),
Theorem~\ref{thm:lower} gives
\(V^{\mathrm{det}}_{d,T}\ge(4\sqrt{47/50}-\epsilon)\sqrt d\).
After fixing the sign of a coordinate, the adversary uses a tree of
comparisons to choose its magnitude. The ratio of the upper coefficient to this limiting
lower coefficient is \(6.5178/(4\sqrt{47/50})<1.69\).

\pdfbookmark[1]{AI use disclosure}{disclosure}
\section*{AI use disclosure}
AI systems contributed extensively to the research and writing.
OpenAI's GPT-6.3 Astra helped explore update rules, test adversarial
inputs and develop the upper and lower bound proofs. Anthropic's
Claude Opus 5.5 assisted with organization, review planning and
editing. Codex assisted with drafting, restructuring and
verification. It helped develop the clock rules and their proofs, including the waiting argument and the schedule for matrix updates. It also derived the finite bound in
Appendix~\ref{app:lower}, proposed the symmetric removal rule,
analyzed it for suboptimal reports and bounded the number of
parts that can remain in memory. A GPT-6.3 Astra review supplied
the construction for \(T\le 2d-1\). For earlier drafts,
separate runs using GPT-6.3 Astra and GPT-6.2 Sol audited mathematical
arguments and checked selected computations in exact arithmetic. I, Zheyu Zhou, take full responsibility for the content of this paper.

\pdfbookmark[1]{References}{references}

\clearpage
\appendix
\section{A deletion changes the variance}\label{app:example}
\begin{figure}[htb]
\centering
\begin{tikzpicture}[x=4.75cm,y=2.3cm,font=\small,>=stealth]
 \def\hit{0.4923076923}
 \def\speed{0.609375}
 \def\last{0.8076923077}
 \begin{scope}
 \node[anchor=south] at (.5,1.14) {Velocity};
 \draw[gray!70,densely dotted] (0,1)--(1,1)--(1,0);
 \draw[gray!80,dashed] (\hit,0)--(\hit,1.02);
 \draw[->] (0,0)--(1.09,0);
 \draw[->] (0,0)--(0,1.15);
 \node[below left] at (0,0) {\(0\)};
 \node[left] at (0,\speed) {\(\frac{39}{64}\)};
 \node[left] at (0,1) {\(1\)};
 \node[below] at (\hit,0) {\(\frac{32}{65}\)};
 \node[below] at (1,0) {\(1\)};
 \draw[very thick,ink] (0,\speed)--(\hit,\speed);
 \draw[very thick,ink] (\hit,1)--(1,1);
 \draw[ink,thick,fill=white] (\hit,\speed) circle (1.8pt);
 \fill[ink] (\hit,1) circle (1.95pt);
 \node[anchor=west,ochre] at (.53,.46) {deletion};
 \end{scope}
 \begin{scope}[xshift=7.3cm]
 \node[anchor=south] at (.5,1.14) {Displacement divided by \(\alpha\)};
 \draw[gray!70,densely dotted] (0,\last)--(1,\last)--(1,0);
 \draw[gray!80,dashed] (0,.3)--(\hit,.3)--(\hit,0);
 \draw[->] (0,0)--(1.09,0);
 \draw[->] (0,0)--(0,1.15);
 \node[below left] at (0,0) {\(0\)};
 \node[left] at (0,.3) {\(\frac{3}{10}\)};
 \node[left] at (0,\last) {\(\frac{21}{26}\)};
 \node[below] at (\hit,0) {\(\frac{32}{65}\)};
 \node[below] at (1,0) {\(1\)};
 \fill[ink!10] (0,0)--(\hit,.3)--(1,\last)--cycle;
 \draw[ochre,thick,dashed] (0,0)--(1,\last);
 \draw[ink,very thick] (0,0)--(\hit,.3)--(1,\last);
 \fill[ink] (\hit,.3) circle (1.9pt);
 \node[ochre] at (.32,.63) {chord};
 \draw[ochre,->] (.32,.54)--(.435,.37);
 \end{scope}
\end{tikzpicture}
\caption{Round two, with elapsed time measured in units of \(\alpha\).
The velocity jumps when the old record leaves. Displacement is convex
and lies below its chord. This bounds the integral in~\eqref{eq:motion}
even when several records leave during a round.}
\label{fig:deletion}
\end{figure}
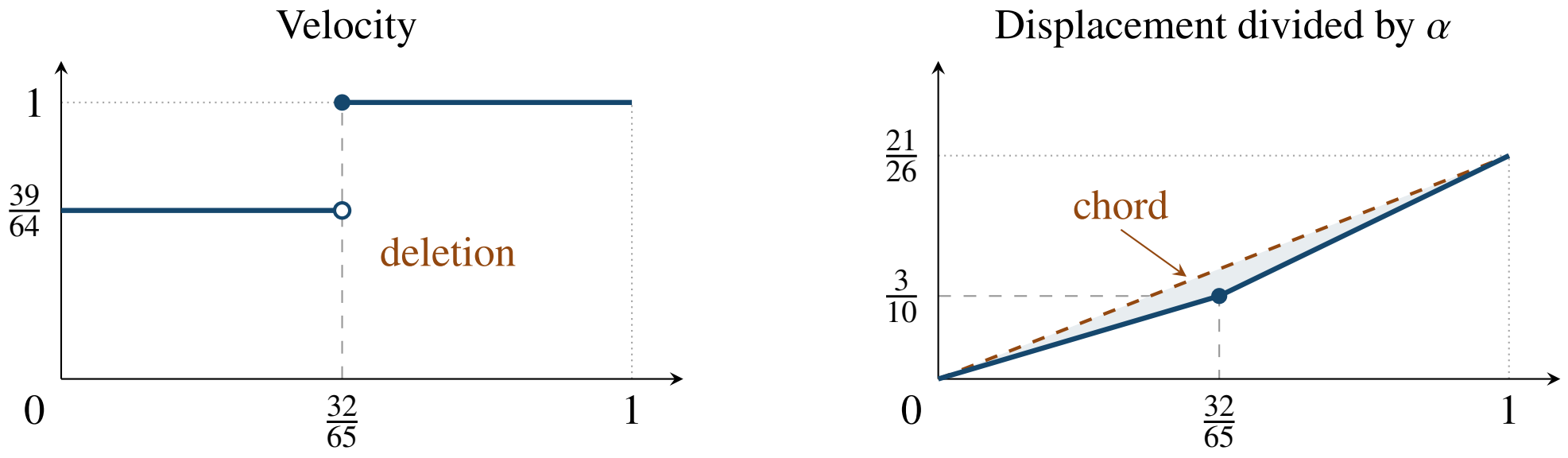

The variance used for a new record can change during a single move.
To see why, run Algorithm~\ref{alg:update} with \(d=1\), \(w=1\), and strong replies \(g_1=1/2,\ g_2=1\).
The first round ends at \(p_2=\alpha/2\) with \(s_1^2=1/4\), so its
record makes \(H=1+b=64/39\). In round two, the initial velocity
is \(39/64\). The first record reaches \(z_1=8/5\) when the point has
moved \(3\alpha/10\), at time \(32\alpha/65\). Removing the record restores
\(H=1\), and the velocity becomes \(1\). The final variance is \(1\), up from
\(39/64\). Adding the displacements before and after the hit gives
\(\alpha(3/10+1-32/65)=21\alpha/26\), as in Figure~\ref{fig:deletion}.

\paragraph{Why retaining every nonzero reply can give an unbounded list.}
Change only the cutoff in Algorithm~\ref{alg:update} by setting \(\theta\) to
zero. In the strong game, take \(d=1\), \(w=1\) and \(g_t=4^{-t}\) for every
\(t\ge1\). The queries satisfy
\(0\le p_t\le\alpha\sum_{j\ge1}4^{-j}=\alpha/3<1\), so the replies
are legal. Before the first deletion, each update multiplies \(H\) by \(1+b\).
Record \(i\) starts at \(z_i=1\). In round \(i+\ell\), \(\ell\ge1\),
the increase in its position up to a hypothetical first hit is at most
\(g_{i+\ell}H_i^-/(g_i H_{i+\ell}^{\mathrm{start}})=(4(1+b))^{-\ell}\),
where \(H_{i+\ell}^{\mathrm{start}}\) is the metric at the start of the round.
These increments are positive and sum to less than \(1/3<k-1\).
Neither wall can be reached. For every \(T\ge1\), all \(T\) records
survive through round \(T\).

\clearpage
\section{Why small replies can wait}\label{sec:clocks}

A single round can make many records expire. The clock rule limits
how many it deletes immediately and prepares other updates while
small replies wait. The two examples below show how the learner
decides when to use a group of replies.
Appendix~\ref{app:clock} proves the cost and regret bounds for the
underlying one-part clock rule. Appendix~\ref{app:clocksharp} gives
the changes that yield the constants of Theorem~\ref{thm:clock}.

\paragraph{Which replies can wait?}
Level 0 handles immediate moves. Level \(j\ge1\) has a box that
ticks every \(n_j=2^{j-1}\) rounds. The last level \(L\) is the
first with \(n_L^2\ge d\). Write \(W_j\) for the inverse metric
through level \(j\) and \(s_j=S/256^j\), where \(S=2^{-192}\).
A reply is \emph{small} if \(g^\top W_0g\le S\). A flag marks a record
near a wall. A counter limits level-0 deletions and partial restorations
(Appendix~\ref{cl:rule}). A round is \emph{quiet} if preparation leaves
room in the counter, no level-0 record is flagged and the reply is small.
Every other round is \emph{immediate}.

\paragraph{One move and four replies.}
In the units of Appendix~\ref{cl:units}, the score of \(g\) at \(p\)
is \((u-p)^\top g\), where \(u=w/\alpha\) and \(p\) is the internal point. Suppose
\(g_5,\ldots,g_8\) are waiting after the learner moves by \(\mu_8\)
at the end of round 8. If we use all four together, this move
changes their total score by
\[
 -\mu_8^\top(g_5+g_6+g_7+g_8).
\]
We want to bound the inner product with the \emph{sum}. For example,
opposite replies cancel exactly. Taking absolute values one reply at
a time loses that cancellation. Which replies can we safely sum?

\paragraph{A twelve-round example.}
All twelve rounds are quiet. Each level has a copy of the internal
point. At commitment, all active copies agree with this point.
Initially only level 0 is active. Visit ticking boxes in increasing order,
skipping empty ones. Send the sum \(G\) in box \(j\) to box \(j+1\)
if \(j<L\), level \(j\) is active, no record there is flagged and
\(G^\top W_jG\le s_j\). Otherwise use this box and all higher boxes
and stop testing. This is an \emph{event}. Deposit all arrivals,
including the new reply in box 1, \emph{after} the tests.

Take \(d=16\), \(w=(1/4,\ldots,1/4)\) and menus
\(\{\pm 2^{-120}e_t\}\) for \(1\le t\le12\). The learner takes the
negative action at ties. The expert takes the positive action.
The events at rounds 2, 4 and 8
activate levels 1, 2 and 3 in order. The table lists rounds of origin.
Parentheses mark a group that can never split.

\begin{center}
\begin{tabular}{@{}rcccl@{}}
\toprule
After round & Box 1 & Box 2 & Box 3 & Replies used this round\\
\midrule
4 & 4 & 3 & empty & 2\\
6 & 6 & 5 & \((3,4)\) & none\\
8 & 8 & 7 & \((5,6)\) & \(3,4\)\\
9 & 9 & \(7,8\) & \((5,6)\) & none\\
10 & 10 & 9 & \((5,6),(7,8)\) & none\\
11 & 11 & \(9,10\) & \((5,6),(7,8)\) & none\\
12 & 12 & 11 & \((9,10)\) & \(5,6,7,8\)\\
\bottomrule
\end{tabular}
\end{center}

After round 10, box 3 holds exactly the four replies waiting after round 8.
The pair \((9,10)\) arrives after the round-12 test, so we already know
which sum to test and have two rounds to prepare.

\paragraph{The modified example.}
On fresh axes the displayed inner product vanishes. Now change just
menus 7 and 8 to \(\{\pm 2^{-104}e_3\}\). The round-3 reply along
\(e_3\) is still waiting when each recommendation is made. Both
are ties for the learner. The two new replies pass their individual
tests, but their sum has squared norm \(2^{-206}\), above box 2's
threshold \(2^{-208}\). In round 10, box 2 acts on \(7,8\) and also
uses \(5,6\) from box 3. Now \(\mu_8=2^{-120}(e_3+e_4)\), and the
cost attributed to this move is
\[
 |\mu_8^\top(g_7+g_8)|+|\mu_8^\top(g_5+g_6)|=2^{-223}+0.
\]

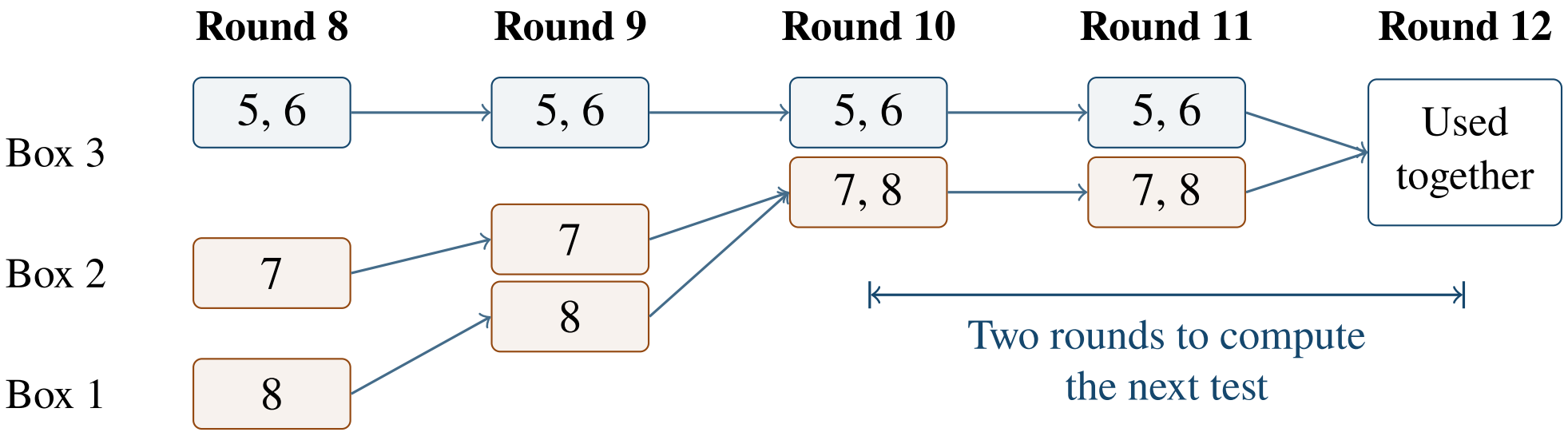
\begin{figure}[htb]
\centering
\begin{tikzpicture}[x=2.47cm,y=1cm,group/.style={draw=ink,fill=ink!6,
rounded corners=2pt,minimum height=5.8mm,minimum width=13mm,inner sep=1pt},
pair/.style={group,draw=ochre,fill=ochre!7}]
\foreach \x/\lab in {0/8,1/9,2/10,3/11,4/12}
 \node[font=\small\bfseries] at (\x,3.05) {Round \lab};
\foreach \y/\lab in {2/3,1/2,0/1}
 \node[anchor=east,font=\small] at (-.5,\y) {Box \lab};
\foreach \x in {0,1,2,3} \node[group] (ab\x) at (\x,2.33) {5, 6};
\node[pair] (c) at (0,1) {7};
\node[pair] (d) at (0,0) {8};
\node[pair] (c1) at (1,1.28) {7};
\node[pair] (d1) at (1,.64) {8};
\foreach \x in {2,3} \node[pair] (cd\x) at (\x,1.67) {7, 8};
\node[draw=ink,rounded corners=2pt,align=center,minimum width=1.6cm,minimum height=1.21cm] (used) at (4,2) {\small Used\\[-1pt]\small together};
\foreach \p/\q in {ab0/ab1,ab1/ab2,ab2/ab3,ab3/used,cd3/used,cd2/cd3,c/c1,d/d1,c1/cd2,d1/cd2}
 \draw[->,semithick,ink!80] (\p.east) -- (\q.west);
\draw[ink,semithick,|<->|] (2,.82)--(4,.82);
\node[ink,font=\small,align=center] at (3,.28){Two rounds to compute\\the next test};
\end{tikzpicture}
\caption{Replies waiting after round 8 in the original example.
Each column shows the state after that round.}
\label{fig:clock}
\end{figure}

Figure~\ref{fig:clock} tracks the original example. In the modified
example all four replies are used at round 10.
Appendix~\ref{cl:potential} verifies both paths.

\paragraph{Consecutive events.}
Suppose two successive events in a run of quiet rounds have levels
\(j\) and \(j'\). Let \(t\) be the first event's round and put
\(i=\min\{j,j'\}\). Just before box \(i\) is tested at \(t+n_i\),
it contains precisely the replies in boxes 1 through \(i\) after
round \(t\). The proof of Lemma~\ref{cl:adjacent} shows why. These
replies now form at most two groups, neither of which can split.
We can bound the effect of the move at \(t\) on each group by using
its sum, even if we use that sum much later.

\paragraph{When can we start computing?}
For a box of period \(n\ge2\), the last possible arrival for its
next test is at the midpoint of the period. We start computing then. If a lower box acts first,
we discard the proposed move but finish the inverse for the next update.
For \(n\ge2\), doubling the period multiplies the main matrix work bound
by \(7/4\) and doubles the time available. The resulting factor \(7/8\) per level
lets us sum the costs even when every clock ticks. Appendix~\ref{cl:work}
counts all work, including canceled moves. The constant is very large.
The counter permits \(2^{171}\) level-0 deletions and partial restorations
combined in a single round.

\clearpage
\section{One clock per scale}\label{app:clock}

We first analyze the clock rule with one part per record.
The difficulty is to use a reply at a later point without paying for
the delay on every intervening round. Appendix~\ref{sec:clocks}
illustrates the solution. Here we give the complete rule and proof.
Appendix~\ref{app:clocksharp} changes only the step size and the
treatment of large records to prove Theorem~\ref{thm:clock}.

\begin{center}
\begin{tabular}{@{}ll@{}}
\toprule
Question & Where it is answered\\
\midrule
What has to telescope? & \ref{cl:units}, \ref{cl:potential}\\
Which move does the learner make? & \ref{cl:state}--\ref{cl:rule}\\
Why can a reply wait through many moves? & \ref{cl:wait}\\
What pays for a move or an interruption? & \ref{cl:events}--\ref{cl:now}\\
Why do the bounds hold on every prefix? & \ref{cl:resources}--\ref{cl:induction}\\
What happens when every clock ticks? & \ref{cl:work}\\
How can we skip repeated short steps? & \ref{cl:skip}\\
\bottomrule
\end{tabular}
\end{center}

\paragraph{Guide to the notation.}
In Appendices~\ref{app:clock} and~\ref{app:clocksharp}, \(p_t\) is the
internal point. The strong query is \(q_t\). The clock thresholds and
coefficients below are local to these two appendices.
\begin{center}
\small
\begin{tabular}{@{}llc@{}}
\toprule
Symbol & Meaning & Defined in\\
\midrule
\(\alpha,u\) & Step size and scaled target \(w/\alpha\) & \ref{cl:units}\\
\(q_t,\sigma_t\) & Strong query \(\alpha p_t\) and score \((u-p_t)^\top g_t\) & \ref{cl:units}\\
\(\lambda,C_{\mathrm{dim}},C_{\mathrm{time}}\) & Score multiplier and two fixed coefficients & \ref{cl:units}\\
\(g_t,G\) & One reply and a sum of replies & \ref{cl:units}, \ref{cl:state}\\
\(L,n_j\) & Last level and period of box \(j\) & \ref{cl:state}\\
\(S,s_j,A_j\) & Initial cutoff, level cutoff and input bound \(s_{j-1}\) & \ref{cl:state}\\
\(P_i,h\) & Copy of the point at level \(i\) and last active level & \ref{cl:state}\\
\(C_i,H_j,W_j\) & Level contribution, cumulative metric and inverse & \ref{cl:state}\\
\(x,a,z,y\) & Birth variance, anchor, current and target coordinates & \ref{cl:state}\\
\(b,k,m,U\) & Weight, wall radius, offset and large-record cutoff & \ref{cl:state}\\
\(\theta\) & Fraction of a restoration step & \ref{cl:state}\\
\(J,D\) & Grid divisions and counter capacity & \ref{cl:rule}\\
\(V,M\) & Potential and total weighted offset & \ref{cl:potential}\\
\(\mu_t,\mathcal M_t\) & Event move and replies left waiting & \ref{cl:potential}, \ref{cl:wait}\\
\(R_\phi,e_\phi,E_t\) & Original score sum, flush error and cost of a move & \ref{cl:wait}\\
\(X,\Pi,Z\) & Total light variance, paid-event sum and budget factor & \ref{cl:wait}, \ref{cl:events}\\
\(\delta,\tau_i,\xi_i\) & Insertion margin, piece duration and piece variance & \ref{cl:now}\\
\bottomrule
\end{tabular}
\end{center}

\subsection{The inequality we need}\label{cl:units}
Fix \(d\ge1\) and a target \(w\in\ball\) before play. Consider any legal
prefix from initialization. The learner is the same at every horizon.
The decimal parameters below are exact. Set
\[
 K_0=\frac{\lceil4096\sqrt d\rceil}{4096},\qquad
 K=\frac{41}{40}K_0,\qquad \alpha=\frac1{2K},\qquad u=\frac w\alpha .
\]
In this proof \(p_t\) denotes the \emph{internal} point when the learner
commits. In the strong game the public query is \(q_t=\alpha p_t\).
For a legal strong reply \(g_t\) with \(\|g_t\|_2\le1\), write
\[
 \sigma_t=(u-p_t)^\top g_t,\qquad
 (w-q_t)^\top g_t=\alpha\sigma_t\ge0 .
\]
The learner does not observe \(u\) or \(\sigma_t\).
In IO and homogeneous play it submits the estimate \(p_t/\max\{1,\|p_t\|_1\}\) when \(p_t\ne0\),
and \(-e_1\) otherwise. This specifies the exact public estimate even
for an environment that reacts to its magnitude. In IO recommend a
maximizer and take \(g_t=(x_t^\star-\hat x_t)/2\). In homogeneous
play take \(g_t\) to be the unit reply. In both cases \(p_t^\top g_t\le0\le w^\top g_t\).
Hence the losses are at most \(2\alpha\sigma_t\) and \(\alpha\sigma_t\),
respectively, including at ties.

\paragraph{The target inequality.}
We will prove that every legal prefix of length \(T\ge1\) satisfies
\begin{equation}\label{cl:target}
 \lambda\sum_{t=1}^T\sigma_t
 \le\|u\|^2+\min\{C_{\mathrm{dim}} d,C_{\mathrm{time}} T\},\quad
 (\lambda,C_{\mathrm{dim}},C_{\mathrm{time}})=(1.23068,4.2011,1.6412).
\end{equation}
The first term in the minimum gives the dimension guarantee.
In IO, \(p_t^\top g_t\le0\le w^\top g_t\) lets us use a smaller
comparator on the same path to obtain the time guarantee.

\paragraph{Why two estimates are needed.}
A move \(p\gets p+H^{-1}G\) in a fixed metric \(H\succ0\) changes
\(\|p-u\|_H^2\) by
\[
 -2(u-p)^\top G+\underbrace{G^\top H^{-1}G}_{\text{variance}} .
\]
If \(G\) is a sum of earlier replies, the first term uses today's point
instead of their original query points. We must bound this error even
if the signs of the delayed scores have changed. The second term must
also be summed over arbitrarily many moves. The clocks control the
first cost. Records and a permanent matrix control the second.

We pair each run of quiet rounds with the next immediate round
if one follows (Appendix~\ref{cl:rule}). The quiet run leaves a fixed residual \(2^{14}S\) in
Lemma~\ref{cl:quiet}. The immediate round saves at least that much
in Lemma~\ref{cl:immediate}. At most one residual survives at the
end of a prefix. Lemma~\ref{cl:budget} bounds it together with the
record offsets and the permanent updates.

For a positive semidefinite matrix \(C\) we write
\(\|a\|_C^2=a^\top Ca\), allowing this to be a seminorm.

\subsection{The information saved with a reply}\label{cl:state}

A \emph{plan} for a group of replies stores their sum \(G\), a depth
\(j\) and a displacement vector. The depth tells us which matrices
were used to compute the displacement. When we combine groups, we add
their reply vectors and compute a new displacement for the sum.

\paragraph{Levels.}
Level 0 handles immediate moves. Slower levels \(j=1,\ldots,L\)
have periods \(n_j=2^{j-1}\), with \(L\) the least index such that
\(n_L^2\ge d\). The clock at level \(j\) ticks at positive multiples
of \(n_j\). A box at this level holds plans of depth \(j-1\).
The variance thresholds are
\begin{equation}\label{cl:thresholds}
 S=2^{-192},\qquad s_j=S/256^j\quad(0\le j\le L),\qquad
 A_j=s_{j-1}\quad(1\le j\le L).
\end{equation}
Thus \(A_j\) bounds the variance of each input to box \(j\).
To go one level farther, the combined group must pass the stricter
test at \(s_j=A_j/256\). The factor 256 makes the bounds on lengths
decrease by a factor of 16 per level.

\paragraph{Why keep copies of the point?}
Suppose we use a plan based only on level 0. Moving all levels would
change the distances measured in matrices that the plan ignored.
Instead we give each level its own point \(P_i\). We move the base
\(p\) and precisely the copies used by the plan. To include a copy
that fell behind, we first bring it back to the base.

Initially \(p=P_0=\cdots=P_L=0\), all boxes and record lists are empty,
and the active depth is \(h=0\). Active copies \(P_0,\ldots,P_h\)
equal \(p\). With \(h=-1\) only the base is active. Coincidence of
points alone does not activate a level.

\paragraph{Records.}
A record at level \(i\) stores \(G\), a variance \(x>0\) fixed at
creation and an anchor \(a\). At creation set \(a=G^\top P_i-x\)
using the point after the move. Its two coordinates are
\[
 z=(G^\top P_i-a)/x,\qquad y=(G^\top u-a)/x .
\]
Thus \(z\) starts at 1 and tells us how far the copy has moved
along \(G\). Only the proof uses \(y\). A record contributes a
weight \(b\) to the metric and has walls at \(\pm k\).
The offset \(m\) will be used only in the proof. The next table
gives the complete set of parameters. Put \(U=2^{-96}\).
\begin{center}
\begin{tabular}{@{}lccccc@{}}
\toprule
Record & \(b\) & \(k\) & \(m\) & Flag at & Level-0 deletion at\\
\midrule
Large (\(i=0,\ x\ge U\)) & \(0.6411\) & \(1.6\) & \(2.5599\)
 & \(k-2^{-29}\) & \(k-2^{-28}\)\\
All others & \(2^{-40}\) & \(2^{36}\) & \(k^2/16\) & \(k/2\) & \(3k/8\)\\
\bottomrule
\end{tabular}
\end{center}
A test succeeds when \(|z|\) is \emph{at least} its threshold.
A flag requests attention before the wall is reached. The lower
deletion threshold at level 0 allows a short move between detecting
a flag and processing it. At a slow deletion we select a flagged record
before the move and delete it afterwards.
Use the first eligible record in list order. Append new records
and fill a vacancy with the last record.

\paragraph{Plans and their execution.}
Let \(B=F=I\) initially, with \(F^\top F=B^{-1}\). Only the last
level uses the permanent matrix \(B\). Define
\begin{equation}\label{cl:metric}
 C_i=\sum_{\text{records at }i}\frac{b}{x}GG^\top+
 \mathbf{1}_{i=L}(B-I),\qquad
 H_j=I+\sum_{i=0}^j C_i,\qquad W_j=H_j^{-1},\qquad H_{-1}=I.
\end{equation}
A plan of depth \(0\le j\le h\) stores \(W_jG\) and adds it to the base
and copies \(0,\ldots,j\) when executed. To \emph{flush} a collection
of plans, add their displacements simultaneously to the specified
points, then discard the plans. A reply is used when its plan executes.

\paragraph{Restoring one level.}
When \(h=j-1\), we want a common point for \(p\) and \(P_j\).
The minimizer of
\(\|v-p\|_{H_{j-1}}^2+\|v-P_j\|_{C_j}^2\)
is \(p+f=P_j+e\), where
\begin{equation}\label{cl:restore}
 f=W_j C_j(P_j-p),\qquad e=p+f-P_j,\qquad
 Q_*=\|f\|_{H_{j-1}}^2+\|e\|_{C_j}^2 .
\end{equation}
For budget \(R>0\), take \(\theta=1\) if \(Q_*\le R\), and
\(\theta=R/Q_*\) otherwise. Add \(\theta f\) to \(p\) and all
lower copies, and \(\theta e\) to \(P_j\). A full step sets \(h=j\).
A partial step leaves \(h=j-1\). This definition also covers \(Q_*=0\).

\subsection{One complete round}\label{cl:rule}
Two order conventions matter. The learner prepares the base
\emph{before} committing. A group created on a quiet round can be
tested by its destination box only \emph{after} that round.
Fix \(J=2^{84}\) and \(D=2^{171}\). Reset the counter to
zero at the start of each round. Count every level-0 deletion and every partial
level-0 restoration, across both preparation and motion.

\paragraph{1. Prepare, commit, receive.}
If \(h=-1\), repeat the following. Delete a flagged level-0 record if
one exists. Otherwise restore level 0 with budget \(J^{-2}\).
Stop at a full restoration or when the counter reaches \(D\).
In all cases commit at the resulting \(p_t=p\) and receive \(g=g_t\)
as in Appendix~\ref{cl:units}. If preparation filled the counter,
add \(g\) to the base alone, keep \(h=-1\) and end the round.
In this case no plan was waiting.

\paragraph{2. Choose a branch.}
If there is no level-0 flag and \(g^\top W_0g\le S\), use the quiet
branch. Use the immediate branch otherwise. A round whose preparation
fills the counter also counts as immediate. The update permits \(g=0\).

\paragraph{3a. Immediate branch.}
Flush all waiting plans and set \(h=0\). Start with one unit of
motion time remaining. Repeat these steps in order.
\begin{enumerate}
\item If any level-0 record passes the immediate deletion test, delete
the first such record. If the counter reaches \(D\), use velocity
\(g\) on the base alone for the remaining time, set \(h=-1\), and
end without inserting. This applies even with zero remaining time.
Otherwise restart the loop.
\item If time remains, try moving \(p,P_0\) at velocity \(W_0g\) for
all of it. Take this full step if the trial endpoint satisfies every
level-0 wall \(|z|\le k\). Otherwise take a step of duration \(1/J\).
Restart the loop, including at the final endpoint.
\item With no time left, compute \(x=g^\top W_0g\) after the deletions.
If \(x>S\), insert \((G,x)=(g,x)\) at level 0. End with \(h=0\).
\end{enumerate}
Time is a multiple of \(1/J\), so a short step always fits.
Appendix~\ref{cl:skip} explains how to skip identical steps exactly.

\paragraph{3b. Quiet branch.}
Set aside the new depth-0 plan for \(g\), even for \(g=0\).
Visit ticking boxes in increasing order, testing only their old contents.
Skip empty boxes. At box \(j\), let \(G\) sum its reply vectors.
Use the first applicable row of the following table.
\begin{center}
\begin{tabular}{@{}lll@{}}
\toprule
Condition at a nonempty box & Plans for this box & Decision\\
\midrule
A record at \(j\) is flagged & keep old plans & delete that record\\
\(h=j-1\) & keep old plans & restore \(j\)\\
\(x\le s_j,\ j<L\) & one new plan at \(j\) & send on, continue\\
\(x>s_j\) & one new plan at \(j\) & insert at \(j\)\\
\(x\le s_j,\ j=L\) & one new plan at \(L\) & light update\\
\bottomrule
\end{tabular}
\end{center}
Only after the first two tests fail do we compute \(W_jG\) and
\(x=G^\top W_jG\). Sending on empties box \(j\) and sets aside the
new plan for box \(j+1\). Every other decision is an event. At an
event save \(p^-=p\), flush the selected plans for this box and all
plans from higher boxes, then clear those boxes. Perform the decision
using the resulting points and stop visiting boxes.
\begin{itemize}
\item A deletion sets \(h=j-1\). A restoration uses budget \(2^{14}A_j\).
\item An insertion uses \(G,x\) and sets \(h=j\). A light update leaves \(h=L\).
\end{itemize}
Finally deposit every plan set aside this round, including the fresh
one for box 1. Do this even when no event occurred. Unvisited boxes
keep their previous contents unless flushed.

\paragraph{The light update.}
This is the last box's alternative to making a record. For \(G=0\)
leave the matrices unchanged. Otherwise let \(n=n_L\), set \(\bar G=G/n\),
\(f_0=F\bar G\) and \(v^2=f_0^\top f_0\). Double \(v_+\), starting at
\(\|f_0\|_\infty\), until \(v_+^2\ge v^2\). Set
\begin{equation}\label{cl:light}
 \beta=\frac{\alpha}{16v_+},\qquad \eta=\beta(2+\beta v^2),\qquad
 F\gets F-\frac{\beta f_0(f_0^\top F)}{1+\beta v^2},\qquad
 B\gets B+\eta \bar G\bar G^\top .
\end{equation}
The factor multiplying \(F\) on the left fixes \(f_0^\perp\) and
scales \(f_0\) by \(1/(1+\beta v^2)\). Since
\(1+\eta v^2=(1+\beta v^2)^2\), squaring that factor gives
\(I-\eta f_0f_0^\top/(1+\eta v^2)\). This proves \(F^\top F=B^{-1}\)
after the update by the rank-one inverse formula. The algorithm uses
no square roots. We show below that \(v\le1\), so \(v\le v_+<2v\)
gives \(\alpha/16\le\eta v\le(1/8+1/512)\alpha<\alpha/7\).

\subsection{What a saved plan guarantees}\label{cl:potential}

A \emph{stretch} is a maximal run of quiet rounds within the prefix.
Start counting it after any preparation for its first query. At this
point \(h=0\) and the boxes are empty. End it with the flush that
precedes the next immediate move. If the prefix ends first, append a
flush for analysis only. Call either one the terminal flush. The learner
never uses a hypothetical endpoint to make a recommendation.

\begin{lemma}[Contents of the boxes]\phantomsection\label{cl:box}
At the end of each quiet round the occupied boxes form an initial
segment. Box 1 holds one plan, and each other box holds at most two.
All plans in box \(j\) together represent at most \(n_j\) replies.
Each such plan has depth \(j-1\le h\), uses the current \(W_{j-1}\)
and satisfies \(\|G\|_{W_{j-1}}\le\sqrt{A_j}\).
At the end of a round with an event at \(j\), precisely boxes 1 through
\(j\) are occupied, each with one new plan.
\end{lemma}
\begin{proof}
The ticking boxes also form an initial segment. A successful test
empties its box but sends one group to the next box at the end of the
round. An event clears its own box and all higher ones. Every lower
box was nonempty and passed, and box 1 receives the fresh reply.
This proves the occupancy statements by induction, including rounds
with no event. An immediate round empties all boxes.

Between consecutive ticks of \(j>1\), including arrivals at the first
tick and excluding arrivals at the second, a group can arrive only
at the first tick and at the midpoint. Each arrival represents at most
\(n_{j-1}\) replies, so the entire box represents at most
\(2n_{j-1}=n_j\). A quiet round clears box 1 before depositing the
fresh reply. This also proves
\(\|G/n_L\|\le1\) at a light update, hence \(v\le1\) since \(B\succeq I\).

At creation, the variance test certifies the claimed norm.
An event at or below a plan's depth consumes it before changing its
metric. An event above that depth leaves the metric unchanged and
keeps the participating copies aligned. All plans set aside on an
event round have depth strictly less than the event level.
Thus the stored displacements remain valid. Each reply belongs to
one group until used, and merging never splits a group.
\end{proof}

\paragraph{Checking the examples in Appendix~\ref{sec:clocks}.}
The periods are \(1,2,4\). In the original example all metrics
remain identities until the update at the end of round 12. Every tested sum has squared norm at most
\(4\cdot2^{-240}<s_3\). The events at \(2,4,8\) restore levels
\(1,2,3\), respectively, using the old plans. At round 12 the last
level is already active and performs a light update. All earlier moves
lie in the span of previously offered axes. This verifies the ties
on fresh axes after the first round and the stated path. In the
modified example, the internal third coordinate stays zero through the
query on round 8. Both changed replies have variance \(2^{-208}\le s_1\).
In round 10 their sum fails the \(s_2\) test. Its insertion comes
after the flush, so both examples have identical moves through
round 8.

\paragraph{A square for each moving point.}
In the following sums each record uses its own \(x,b,k,m,z,y\).
Let \(M\) denote the sum of the offsets of the live records, including
their weights. Define
\begin{equation}\label{cl:energy}
\begin{aligned}
 V&=\|p-u\|^2+\|P_L-u\|_{B-I}^2+
     \sum_{\mathrm{live}}xb\big(z^2-2zy+2k|y|-m\big),\\
 M&=\sum_{\mathrm{live}}xbm,\qquad
 \mathcal E(\Delta)=\|\Delta p\|^2+\sum_{i=0}^L\|\Delta P_i\|_{C_i}^2 .
\end{aligned}
\end{equation}
The offset makes it possible to cancel a variance at insertion.
Within the walls, \(k|y|-zy\ge0\). Hence
\begin{equation}\label{cl:floor}
 \|p-u\|^2+\|P_L-u\|_{B-I}^2\le V+M .
\end{equation}

With the records and \(B\) fixed, \(V\) differs from
\(\|p-u\|^2+\sum_i\|P_i-u\|_{C_i}^2\) by a constant independent
of the points. Indeed \(x(z-y)=G^\top(P_i-u)\). A depth-\(j\)
plan moves the base and active copies through \(j\) together. Its
linear term is \(2(p-u)^\top H_jW_jG=2(p-u)^\top G\), and its
quadratic term is \(\|G\|_{W_j}^2\). For simultaneous plans the
linear terms add. For the quadratic term we first add the lengths
\(\sqrt{\mathcal E}\) and then square, retaining possible cross terms.

\paragraph{Restoration can only help.}
In~\eqref{cl:restore}, \(H_{j-1}f+C_je=0\) and \(p+f=P_j+e\).
The derivative of \(V\) along the restoring line therefore vanishes
at the full step. Its quadratic coefficient is \(Q_*\), so
\[
 \Delta V=-\theta(2-\theta)Q_*,\qquad
 \mathcal E=\theta^2 Q_*\le R .
\]
In particular a partial restoration drops \(V\) by at least \(R\).

\paragraph{How far can one event move?}
At level \(j\) the current plans have total length at most
\(2\sqrt{A_j}\). Replacing them by one plan preserves the bound by
\(W_j\preceq W_{j-1}\). All higher boxes together add at most
\(2\sum_{i>j}\sqrt{A_i}\le(2/15)\sqrt{A_j}\). Thus the flush costs
at most \(9A_j\) in quadratic terms. Restoration can add length at
most \(128\sqrt{A_j}\). Since the base and copies below \(j\) make
the same move \(\mu_t\), in the metric just before the event we have
\begin{equation}\label{cl:step}
 \|\mu_t\|_{H_{j-1}}\le(3+128)\sqrt{A_j}=131\sqrt{A_j}.
\end{equation}
The terminal flush moves the base and \(P_0\) together by \(b_*\),
with \(\|b_*\|_{H_0}\le3\sqrt S\). It cannot move \(P_L\), as no
pending plan has depth \(L\).

\begin{lemma}[Safety of the walls]\phantomsection\label{cl:walls}
Every live coordinate stays in \([-k,k]\), including at an interrupted
endpoint. A slow deletion has \(|z|\ge3k/8\) after its flush. A level-0
flag just before the terminal flush still passes the immediate deletion
test afterwards.
\end{lemma}
\begin{proof}
Each record contributes its own nonnegative term to \(\mathcal E\), so
\begin{equation}\label{cl:margin}
 \sqrt{bx}\,|\Delta z|\le\|\Delta P_i\|_{C_i}.
\end{equation}
We give the margins explicitly because an event may encounter tied flags.

\emph{Slow levels.} At birth on level \(i>0\),
\(s_i<x\le4A_i\) by the variance test and Lemma~\ref{cl:box}.
An event at \(j\ge i\) has total length at most \(131\sqrt{A_j}\),
so a coordinate changes by at most \(131\cdot16\cdot2^{20}<k/8\).
At \(j<i\), only old plans from boxes above \(i\) reach this copy.
Their length is at most \(2\sum_{\ell>i}\sqrt{A_\ell}\), which gives
an even smaller change. This covers a terminal flush as well.

Starting below the flag, one move leaves \(|z|<5k/8\). While the flag
persists, a deeper event would require a successful test at \(i\), which
is impossible. An event at \(i\) deletes a flagged record, possibly a
different one. An event at or below \(i\) in this situation leaves
\(h<i\) and clears every old plan reaching \(i\). No new plan can reach
the copy while inactive, and a flag blocks restoration. Thus at most
one further flush moves the still-flagged copy. This leaves it inside
the wall, and a selected record still has \(|z|\ge k/2-k/8\) at deletion.
If a flag clears, the same argument starts afresh.

\emph{Level 0.} On a quiet round, no level-0 flag is set just after preparation. The quiet move and
a possible following terminal flush change a coordinate by at most
\(134\sqrt{S/(bx)}\). For a large record this is below \(2^{-34}\),
even using \(b\ge1/512\). For all others it is below \(k/8\) since
\(x>S\). These margins imply both safety and the flag assertion.

A level-0 restoration or a short step has length at most \(1/J\).
By~\eqref{cl:margin} its coordinate change is at most
\(J^{-1}\sqrt{512/U}<2^{-31}\) on large records and
\(J^{-1}/\sqrt{2^{-40}S}=k/16\) on the others.
Restoration starts below the flag and motion starts below the deletion
threshold. A long step tests the endpoint directly. A base-only
remainder leaves all copies fixed. Finally each new record starts
at \(z=1\), below its flag. This proves the invariant by induction.
\end{proof}

\subsection{How much can waiting cost?}\label{cl:wait}

Fix one stretch, including its terminal flush. At each event we use
two groups for the analysis. One contains the replies from the
current box and the other contains those from all higher boxes. Omit an
empty group. At the terminal flush use just one group. Index these
flushes in order by \(\phi\). Write \(\mathcal I_\phi\) for this partition
of the replies used at flush \(\phi\), and \(p_\phi^-\) for the point just
before it. Define
\begin{equation}\label{cl:delay}
 R_\phi=\sum_{I\in\mathcal I_\phi}\sum_{s\in I}\sigma_s,\qquad
 e_\phi=\sum_{I\in\mathcal I_\phi}
     \left|\sum_{s\in I}(p_s-p_\phi^-)^\top g_s\right|.
\end{equation}
The linear term of this flush is at most \(-2R_\phi+2e_\phi\). Indeed,
for each group \(I\) the score at use differs from the sum of the
original scores by \(\sum_{s\in I}(p_s-p_\phi^-)^\top g_s\).
We keep the current group separate because an insertion will use
its score alone.

\paragraph{Reversing the order of summation.}
Imagine putting a mark on each reply still waiting just after the
event at round \(t\), including the fresh reply. Call this set \(\mathcal M_t\).
The move \(\mu_t\) occurs after the query at \(t\), so it affects
exactly these replies in~\eqref{cl:delay}. It does not affect the
score of a reply used by the event itself. Expanding \(p_s-p_\phi^-\)
as a sum of intervening moves and taking the triangle inequality
over moves gives
\begin{equation}\label{cl:reverse}
 \sum_\phi e_\phi\le\sum_{t\text{ an event}} E_t,\qquad
 E_t=\sum_\phi\ \sum_{I\in\mathcal I_\phi}
 \left|\mu_t^\top\sum_{s\in I\cap \mathcal M_t}g_s\right|.
\end{equation}
A set of marked replies known to stay in a single eventual group
can therefore be charged using its vector sum. We can split an
intersection into several such sets by the triangle inequality.
The next lemma finds the sets without looking beyond the next event.

\begin{lemma}[Cost of intervening moves]\phantomsection\label{cl:adjacent}
Write \(N_*\) for the sum of \(A_j\) over all events other than light
updates, counting each occurrence at its own level \(j\).
Let \(X\) be the sum of the light variances in this stretch. Then
\begin{equation}\label{cl:adjbound}
 \sum_\phi e_\phi\le800N_*+2X+400S .
\end{equation}
\end{lemma}
\begin{proof}
We bound each \(E_t\) in~\eqref{cl:reverse}. Suppose the current
and next event levels are \(j,j'\), and put \(i=\min\{j,j'\}\).

\emph{The old box at the next tick.}
Just after round \(t\) there is one marked group in every box
\(1,\ldots,j\). At the start of round \(t+n_i\), box \(i\) contains
exactly the marked replies from boxes 1 through \(i\), with no other
replies mixed in. To verify this, both event times lie on the \(n_i\)
grid. No event intervenes strictly before that tick. For \(i=1\) the
fresh reply from \(t\) is the entire old box. Inductively, box \(i\)
keeps its old group. Its only arrival before its test comes at
\(t+n_i/2=t+n_{i-1}\). By the induction hypothesis, that arrival
combines precisely the old groups below \(i\). Any output from below
at \(t+n_i\) arrives after the test. If the event is at that tick,
all nonempty lower boxes pass since \(j'\ge i\).

\emph{The norm bound.}
Use the at most two groups just identified, plus the original marked
groups above \(i\) individually. They partition \(\mathcal M_t\). Each stays
inside a single eventual accounting group since a plan can only
be merged or executed. The first two groups have norms at most
\(\sqrt{A_i}\) in \(W_{i-1}\). This matrix has not changed since
just before the event at \(t\). For the groups originally in boxes
\(\ell>i\), use the bound \(\sqrt{A_\ell}\) in the corresponding
\(W_{\ell-1}\) at \(t\). All these bounds hold in the smaller pre-event
matrix \(W_{j-1}\). Consequently their norms sum to at most
\[
 2\sqrt{A_i}+\sum_{\ell=i+1}^j\sqrt{A_\ell}
 \le (2+1/15)\sqrt{A_i}<3\sqrt{A_i}.
\]
Duality with~\eqref{cl:step} gives \(E_t\le393\sqrt{A_jA_i}\le393A_i\).
If either event is nonlight, a nonlight endpoint at the smaller
level exists, since only level \(L\) can be light. Assign the bound
to that endpoint, choosing a nonlight one on ties. Each endpoint
is used at most twice, so these terms cost at most \(786N_*\).

\emph{Two consecutive light updates.}
Charging a fixed amount at every light update could grow with time.
Here \(i=j=j'=L\). The entire marked set reaches the old last box at
\(t+n_L\), and the box must act at that tick. It uses this set as one
group. Let \(G,G'\) be the current and next sums, and \(H,H'\) their
pre-event metrics. Then \(\mu_t=H^{-1}G\). For \(G\ne0\), Cauchy--Schwarz gives
\(\eta \bar G\bar G^\top\preceq\eta v^2 B\preceq H/14\), hence \(H'\preceq2H\).
For \(G=0\) we have \(H'=H\). For the two actual variances \(x,x'\),
\[
 E_t=|\mu_t^\top G'|
 \le\sqrt{x}\,\|G'\|_{H^{-1}}
 \le\sqrt{2xx'}\le x+x'.
\]
Each light variance is used by at most two pairs, for a total of \(2X\).

\emph{Last event.} If no event follows, use the original marked
groups directly. Their norms sum to at most
\(\sum_{\ell=1}^j\sqrt{A_\ell}<3\sqrt S\). The cost is at most
\(393S\). With no event there is no intervening movement. Rounding
up the three bounds proves~\eqref{cl:adjbound}.
\end{proof}

\subsection{Adding up the events in one stretch}\label{cl:events}

Put \(Z=2^{14}\). We use the following bound on the starting point of
each light update.
\begin{equation}\label{cl:before}
 \|p_\phi^- -u\|_B\le 2/\alpha .
\end{equation}
Appendix~\ref{cl:induction} will establish it from a strictly shorter
prefix. No other event needs this hypothesis.

\begin{lemma}[Quiet rounds]\phantomsection\label{cl:quiet}
If~\eqref{cl:before} holds at every light update in a stretch, then the
stretch, including its terminal flush, satisfies
\begin{equation}\label{cl:quietineq}
 \Delta V+\lambda\sum_{t\text{ in the stretch}}\sigma_t
 \le 14X+ZS .
\end{equation}
\end{lemma}
\begin{proof}
Count an insertion, a deletion or a partial restoration as a
\emph{paid event}. Write \(\Pi\) for the sum of \(A_j\) over these
events. We first bound each event separately.
\begin{center}
\begin{tabular}{@{}ll@{}}
\toprule
Operation including its flush & Upper bound on \(\Delta V+\lambda R_\phi\)\\
\midrule
Paid event at \(j\) & \(3e_\phi+16A_j-ZA_j\)\\
Full restoration at \(j\) & \(3e_\phi+16A_j\)\\
Light update of variance \(x\) & \(3e_\phi+2x\)\\
Terminal flush & \(2e_\phi+9S\)\\
\bottomrule
\end{tabular}
\end{center}
Here \(R_\phi\) sums the scores of the original replies, all nonnegative.
By~\eqref{cl:delay} the flush itself costs at most
\(-2R_\phi+2e_\phi+9A_j\), with \(9S\) in place of \(9A_j\) at the terminal
flush. This already proves the terminal and full restoration rows.

\paragraph{Partial restoration and deletion.}
A partial restoration releases at least \(ZA_j\) by~\eqref{cl:restore}.
Deletion releases at least \(xb(z^2-m)\) by the wall bound.
A slow record has \(bm=2^{28}\). At \(|z|\ge3k/8\) the release is
at least \(2^{28}x>2^{28}s_j=2^{20}A_j\).

\paragraph{Insertion.}
Write \(G\) for the current box's sum. This time the flush uses the
plan of depth \(j\). It moves the base and copies through \(j\) by
the same vector, of \(H_j\)-norm at most \(3\sqrt{A_j}\).
Since \(\|G\|_{W_j}\le2\sqrt{A_j}\), the score of \(G\) changes
by at most \(6A_j\) during the flush. Its absolute score just before
the flush is at most \(R_\phi+e_\phi\) by the separate group for the current
box. Consequently \(x|y|\le R_\phi+e_\phi+x+6A_j\) at birth.
The record starts at \(z=1\) and \(2b(k+1)<1/4\). Its contribution
is at most
\[
 -(2^{28}-b)x+\tfrac14(R_\phi+e_\phi+x+6A_j).
\]
Adding the flush and \(\lambda R_\phi\) proves the first row because
\(\lambda+1/4<2\), \(x>A_j/256\) and
\((2^{28}-b-1/4)/256>Z\).

\paragraph{Light update.}
Here there are no higher plans. Let \(r=(u-p_\phi^-)^\top G\), which
can have either sign. We have \(|r|\le R_\phi+e_\phi\) and
\(|r|\le2n_Lv/\alpha\) by~\eqref{cl:before}. The quadratic cost
of the flush is \(x\le n_L^2v^2\). After it the score is \(r-x\).
For nonzero \(G\), the increase from changing \(B\) is at most
\[
 \frac{\eta}{n_L^2}(r-x)^2
 \le\frac{2\eta r^2}{n_L^2}+\frac{2\eta x^2}{n_L^2}
 \le\frac{4|r|}{7n_L}+\frac{x}{7},
\]
using \(\eta v\le\alpha/7\), \(v\le1\) and \(\alpha\le1/2\).
Now \(\lambda+4/7<2\) gives the third row. For \(G=0\) the
flush displacement and matrix change vanish and \(R_\phi\le e_\phi\).

\paragraph{Counting the full restorations.}
Each full restoration increases \(h\) by one. After a paid event at
\(j\), we have \(h\ge j-1\). Until the next paid event the sum of
scales of full restorations is at most
\(A_j(1+1/256+\cdots)=(256/255)A_j\). Initially it is at most
\((256/255)S\). Light updates leave \(h=L\). Adding the paid events
themselves gives \(N_*\le3\Pi+2S\).

\paragraph{Summing the rows.}
Each reply contributes to exactly one \(R_\phi\), even at the terminal
flush. By Lemma~\ref{cl:adjacent}, the left side of~\eqref{cl:quietineq} is at most
\[
\begin{aligned}
 3\sum_\phi e_\phi+16N_* -Z\Pi+2X+9S
 &\le 8X+2416N_*-Z\Pi+1209S\\
 &\le 8X-9136\Pi+6041S
 \le 14X+ZS .
\end{aligned}
\]
This leaves just one additive \(ZS\) per stretch, regardless of length.
\end{proof}

\subsection{Why an immediate round covers an interruption}\label{cl:now}

Set \(c=b(k-1)=0.38466\) for a large record, so
\(\lambda=2(1-c)\). We keep a small margin \(\delta=2^{-26}\).
It accounts for the movement between the query and the start of
the immediate motion.

\begin{lemma}[Immediate rounds]\phantomsection\label{cl:immediate}
Each immediate round, including preparation and excluding the terminal
flush already counted in~\eqref{cl:quietineq}, satisfies
\begin{equation}\label{cl:nowineq}
 \Delta V+\lambda\sigma_t\le-ZS .
\end{equation}
\end{lemma}
\begin{proof}
We first bound the decrease available at a counter stop, then
analyze the motion. For large records, \(b((k-2^{-28})^2-m)>2^{-32}\), so deletion
releases at least \(2^{-32}x\ge2^{-32}U\). For other level-0
records the release is at least \(2^{28}x>2^{28}S\).
Thus every level-0 deletion releases at least \(2^{28}S\).
A partial restoration releases at least \(J^{-2}=2^{-168}\).
Each counted operation releases at least \(J^{-2}\), and
\(D/J^2=8\). We will see that 8 covers the entire remaining cost.

\paragraph{Motion at changing speeds.}
Write \(b_*=0\) if the query was followed by no terminal flush.
Let \(s=g^\top b_*\). Divide the motion into pieces of duration
\(\tau_i>0\), with \(\sum_i \tau_i=1\). Their variances \(\xi_i\) are
nondecreasing since deletions only reduce the metric. The base-only
remainder, if present, uses \(\xi_i=\|g\|^2\). Let \(x\) be the final
variance after endpoint deletions, taking \(x=\|g\|^2\) at a counter
stop. Then
\[
 \xi=\sum_i \tau_i\xi_i\le x\le1,\qquad |s|\le3\sqrt{Sx}.
\]
The last bound uses duality before deletions and the terminal flush
bound. A round that fills the counter during preparation has \(s=0\) and one base-only piece.

At the start of piece \(i\), the displacement along \(g\) since the
query is \(s+\sum_{\ell<i}\tau_\ell \xi_\ell\). Thus the cost of motion,
excluding deletions, equals
\[
 -2\sigma_t+2s+\sum_i \tau_i^2 \xi_i+
 2\sum_{\ell<i}\tau_\ell \tau_i \xi_\ell
 = -2\sigma_t+2s+\xi+\sum_{\ell<i}\tau_\ell \tau_i(\xi_\ell-\xi_i).
\]
The last sum is nonpositive. After adding \(\lambda\sigma_t\)
the residual is at most \(1+6\sqrt S\). A full counter covers this
and \(ZS\). Without a stop, \(x\le S\) means a flag caused the
immediate branch, because the variance never decreased. By
Lemma~\ref{cl:walls} a deletion then releases at least \(2^{28}S\),
covering \(x+2|s|+ZS\le(7+Z)S\).

\paragraph{Insertion when \(S<x<U\).}
At birth \(xy=\sigma_t+x-\xi-s\). As before, the new term is at most
\[
 -(2^{28}-b)x+\tfrac14(\sigma_t+x+|s|).
\]
Here \(|s|\le3x\), so with motion and \(\lambda\sigma_t\) the sum is
at most \(-(2^{28}-b-8)x\le-ZS\).

\paragraph{Insertion when \(x\ge U\).}
Put \(\sigma_*=\sigma_t+x-\xi\ge0\). Although \(\sigma_*\) is nonnegative,
\(xy=\sigma_*-s\) need not be. At \(s=0\) the last two terms below add
to \(2c\sigma_*\). Changing \(s\) can increase them by at most
\(2b(1+k)|s|<5|s|\) when \(s\ne0\). Since
\(b(m-1)=1.00005189>1+\delta\), the insertion costs at most
\[
 -b(m-1)x-2b(\sigma_*-s)+2bk|\sigma_*-s|
 \le -(1+\delta)x+2c\sigma_*+5|s|.
\]
Adding the motion and \(\lambda\sigma_t\) cancels the original score.
What remains is at most
\[
 -(1-2c)(x-\xi)-\delta x+7|s|
 \le-\delta x/2\le-ZS .
\]
Indeed \(7|s|/x\le21\sqrt{S/U}\le\delta/2\) and
\(\delta U/2\ge ZS\). This proves all cases.
\end{proof}

\subsection{Two quantities that stay bounded}\label{cl:resources}

From here on, \(X\) is the sum of all light variances through the end
of the prefix. \(M\) is the offset sum in~\eqref{cl:energy} at its
endpoint. We bound both without assuming~\eqref{cl:before}.
This is what makes the induction below possible.

\begin{lemma}[Permanent updates and live records]\phantomsection\label{cl:budget}
For every prefix of length \(T\ge1\),
\begin{equation}\label{cl:budgeteq}
 M+14X+ZS\le\min\{C_{\mathrm{dim}} d,C_{\mathrm{time}} T\}.
\end{equation}
At every level \(j\), including level 0, fewer than
\(2^{49}(j+1)d\) records are live at any time.
\end{lemma}
\begin{proof}
\textbf{Summing the light variances.}\enspace
Let \(Y=B^{-1}\) before a nonzero light update and let \(Y'\) be
the new inverse. The trace starts at \(\tr(I)=d\). As in the trace
argument of \citet[Lemmas~2.2--2.3]{cai},
\begin{equation}\label{cl:sixth}
 \tr(Y^{1/6})-\tr((Y')^{1/6})
 \ge \tfrac16\tr\big(Y^{-5/6}(Y-Y')\big)
 =\frac{\eta \bar G^\top Y^{7/6}\bar G}{6(1+\eta v^2)}
 \ge\frac{\alpha v^{4/3}}{128}.
\end{equation}
For the first step, apply the scalar tangent inequality to each pair
of old and new eigenvalues. Weight it by the squared inner product
of the corresponding orthonormal eigenvectors and sum. The weights
in each row and column sum to one. The equality uses the rank-one
inverse update. For the last step apply Jensen's inequality for
\(x^{7/6}\) with masses given by the squared coordinates of \(\bar G\)
in the old eigenbasis. Put the remaining mass \(1-\|\bar G\|^2\) at
zero. This gives \(\bar G^\top Y^{7/6}\bar G\ge v^{7/3}\). Now use
\(\eta v\ge\alpha/16\) and \(\eta v^2\le1/14\).

The cutoff makes the power \(4/3\) useful. With \(n=n_L\),
\(x\le s_L=2^{-200}n^{-8}\) and \(x\le n^2v^2\). Taking one
third of the first bound and two thirds of the second in a geometric
mean gives
\[
 x\le s_L^{1/3}(n^2v^2)^{2/3}
   =2^{-200/3}n^{-4/3}v^{4/3}\le2^{-64}\alpha v^{4/3}.
\]
For the last inequality, \(n\ge\sqrt d\) and
\(K\le(41/40)(4097/4096)\sqrt d\). Summing~\eqref{cl:sixth}
gives \(X\le2^{-57}d\). Also \(X\le ST\) since there is at most
one event per round. A zero light update contributes zero.

\paragraph{Bounding the number of records.}
As in \citet[Lemma~2.7]{gupta}, replay just the records that are
still alive, in order of creation. Do this separately at each level
\(j\), starting with \(C=I\). Just before adding \(bGG^\top/x\),
\(C\) is dominated by the metric used to define \(x\) at birth.
Every earlier survivor at this level was present then, and all
omitted terms are positive semidefinite. Thus \(v_C=G^\top C^{-1}G\ge x\).

Each replayed record multiplies the determinant by
\(1+bv_C/x\ge1+2^{-40}\). Its trace increment is at most
\(2^{192+10j}\), since \(b\le1\), \(\|G\|\le2^j\) and \(x>s_j\).
Writing the number of live records as \(\nu d\), the arithmetic--geometric
mean inequality on the eigenvalues gives
\[
 (1+2^{-40})^\nu\le1+\nu\,2^{192+10j}.
\]
At \(\nu_0=2^{49}(j+1)\), the logarithm on the left is at least
\(256(j+1)\) by \(\log(1+2^{-40})\ge2^{-41}\).
The logarithm on the right is below \(242+11j\), using
\(\log(j+1)\le j\). The difference of the two logarithms is convex
and zero at zero. Hence the inequality fails for \(\nu\ge\nu_0\).
This count holds during a round too, since insertions end the changes
to a list and deletions only shorten it.

\paragraph{Why the offsets cost only order \(d\).}
For a large record \(\|G\|\le1\). Replaying it drops \(\tr(C^{-1})\) by
\[
 \frac{b\|C^{-1}G\|^2}{x+bv_C}
 \ge\frac{bv_C^2}{x+bv_C}\ge\frac{bx}{1+b}.
\]
These drops sum to at most \(d\), including when we omit the
nonnegative drops of other records from the sum. Thus the offset
\(xbm\) of large records totals at most \(m(1+b)d=4.20105189d\).
For each other record \(bm=2^{28}\), but \(x<U\) at level 0 and
\(x\le4A_j\) at positive levels. The count just proved bounds their
combined offset by
\[
 2^{77}d\left(U+4\sum_{j\ge1}(j+1)A_j\right)
 < (2^{-19}+2^{-110})d ,
\]
because \(\sum_{j\ge1}(j+1)A_j<3S\). This gives the dimension
side of~\eqref{cl:budgeteq} after adding \(14X+ZS\).
For the time side there is at most one birth per round. A large
record costs at most \(bm=1.64115189\), and every other record costs
less than one. Use \(X\le ST\) and \(ZS\le ZST\) for \(T\ge1\).
\end{proof}

\subsection{Closing the induction and obtaining both bounds}\label{cl:induction}

Let \(V_T^\circ\) denote \(V\) after the last immediate round if
the prefix ends with one, or after the hypothetical terminal flush
if it ends quietly. A terminal flush changes neither \(B\) nor \(M\).
We prove by induction on prefix length that
\begin{equation}\label{cl:tel}
 V_T^\circ+\lambda\sum_{t=1}^T\sigma_t
 \le \|u\|^2+14X+ZS .
\end{equation}
Set \(V_0^\circ=\|u\|^2\), the initial potential.
The base case \(T=0\) needs no budget bound.

\paragraph{The one place the induction hypothesis is used.}
Consider any light update in the current prefix, at round \(t\).
Its old box is nonempty, so there was no preparation at \(t\).
Just before the flush, \(h=L\) and \(P_L=p^-\). The shorter prefix
through \(t-1\) ends quietly. Its hypothetical flush leaves \(P_L\)
fixed and changes the base from \(p^-\) to \(p^-+b_*\), with
\(\|b_*\|\le3\sqrt S\). By~\eqref{cl:floor},~\eqref{cl:budgeteq}
and~\eqref{cl:tel} on this shorter prefix, dropping the nonnegative
original scores yields
\[
 \|p^-+b_*-u\|^2+\|p^--u\|_{B-I}^2\le\alpha^{-2}+C_{\mathrm{dim}}d .
\]
Only the first square contains \(b_*\). The triangle inequality on
the pair of vectors \((p^--u,(B-I)^{1/2}(p^--u))\) gives
\[
 \|p^--u\|_B\le\sqrt{\alpha^{-2}+C_{\mathrm{dim}}d}+3\sqrt S<2/\alpha,
\]
since \(1+\alpha^2 C_{\mathrm{dim}}d\le1+C_{\mathrm{dim}}/(4(41/40)^2)<2.01\).
This establishes~\eqref{cl:before} for every light update needed at
the current length. No hypothetical point was used for a query.

\paragraph{Sum the actual stretches.}
Lemma~\ref{cl:quiet} now applies. Add it once per stretch and
Lemma~\ref{cl:immediate} once per immediate round. Preparation before
a quiet round only decreases \(V\) or leaves it unchanged. Each
stretch except possibly the last is followed by its own immediate
round, so the terms \(+ZS\) and \(-ZS\) leave at most \(ZS\).
Count every actual terminal flush once and append a hypothetical one
only at the final quiet endpoint. This gives~\eqref{cl:tel}.
Since \(V_T^\circ\ge-M\), Lemma~\ref{cl:budget} proves~\eqref{cl:target}.

\paragraph{Dimension bound.}
Put \(\zeta=K/\sqrt d\). Multiplying~\eqref{cl:target} by
\(\alpha/\lambda\) bounds strong loss by
\[
 \frac{2\zeta+C_{\mathrm{dim}}/(2\zeta)}{\lambda}\sqrt d .
\]
The same holds for homogeneous play. IO costs at most twice as much.
The function \(4\zeta+C_{\mathrm{dim}}/\zeta\) is convex. At each endpoint
of \([41/40,(41/40)(4097/4096)]\) it is less than \(6.662\lambda\).

\paragraph{Time bound for the same IO learner.}
For every \(0<\rho\le1\), the inequalities \(p_t^\top g_t\le0\le w^\top g_t\)
make the original vector sequence legal against \(\rho w\).
We make no assumption about the expert's choices in a different play.
Applying~\eqref{cl:target} to this comparator along the actual path gives
\[
 \frac{\lambda\rho}{2\alpha}\Reg_T^{\mathrm{IO}}
 \le\frac{\rho^2}{\alpha^2}+C_{\mathrm{time}} T .
\]
When \(\rho=\alpha\sqrt{C_{\mathrm{time}} T}\le1\), the resulting coefficient
\(4\sqrt{C_{\mathrm{time}}}/\lambda\) is below \(4.164\) since
\(16C_{\mathrm{time}}<(4.164\lambda)^2\). In the remaining case,
\(T>4(41/40)^2d/C_{\mathrm{time}}\).
The dimension bound suffices because
\(6.662^2 C_{\mathrm{time}}<4(41/40)^2(4.164)^2\). Neither the horizon nor
\(\rho\) is an input to the algorithm.

\subsection{Doing the work before the test is due}\label{cl:work}

A direct implementation of all the tests on their tick rounds would
be too expensive. The key distinction is between the time at which a
box receives its last input and the time at which the box must act.
We first show that a decision computed in that interval is safe to
use. We then count the work, even when the decision is discarded.

\paragraph{Work that cannot wait.}
Store \(W_0\) explicitly. For a signed change \(\gamma GG^\top\)
to its metric, update
\[
 W_0\gets W_0-
 \frac{\gamma(W_0G)(W_0G)^\top}{1+\gamma G^\top W_0G}.
\]
The denominator is a positive determinant ratio. Lemma~\ref{cl:budget}
gives \(O(d)\) records at level 0, so a scan, velocity, restoration,
trial or inverse change costs \(O(d^2)\). An application of \(C_0\)
uses a scan of the list. There are at most \(D\) deletions and partial
restorations together, at most one full restoration and at most
\(J\) motion steps. Repeating a test after a deletion or at an endpoint
changes the bound only by a constant factor. The light update costs
\(O(d^2)\) using \(f_0^\top F\) first in~\eqref{cl:light}. Its
doubling loop takes at most \(\lceil\log_2\sqrt d\rceil\) doublings.

There are at most \(D+1\) signed changes to the logical matrices in a
round. The extra one allows an insertion, a slow deletion or a
permanent update. Log each change at all affected positive levels
in \(O(dL)\) work. Advancing the clocks, copying points and stored
plans, summing plans and executing simultaneous flushes fit
\(O(d(L+1)^3)=O(d^2)\) even at coincident deadlines. This allowance
also covers the small copies used below.

\begin{lemma}[When can computation start?]\phantomsection\label{cl:snapshot}
For each tick of box \(j\) at round \(t\), put \(n=n_j\) and
\(q=\max\{1,n/2\}\). If the test reaches this box and finds it nonempty,
its action is determined by the data after round \(t-q\).
Use the initialized state at time zero.
\end{lemma}
\begin{proof}
For \(j=1\) the old box holds the preceding reply if present.
For \(j>1\) the last possible arrival before the test is the
midpoint \(t-n/2\). An arrival at \(t\) comes after the test.
An empty old box therefore stays empty until the test.

Every event strictly between the snapshot and the test has smaller
index, since higher periods are multiples of \(n\). Such an event
empties this box and all higher ones. No output can refill this box
before the test. An immediate interruption also clears it. An
immediate round or smaller event at \(t\) takes priority over the
proposal. Preparation can occur only with no pending plans.

In the remaining case the old box is nonempty and still needed.
Only smaller boxes could have changed. The points, matrices, depth,
flags and old plans for this and higher boxes agree with the snapshot.
Lower promotions at \(t\) are still set aside. Thus the stored data
suffice even to compute the restoration after the proposed flush.
\end{proof}

\paragraph{What to keep after an interruption.}
Start a job for this test using the snapshot. During rounds
\(t-q+1,\ldots,t\), first compute the snapshot inverse, then work
on the proposed action. At each round do the scheduled work before
using the new reply. Copy points and box contents at the snapshot.
Read the live lists only while the proposal remains valid. If a
change invalidates it, cancel the remaining reads before the next
slice. At delivery apply the priority rules of Appendix~\ref{cl:rule}.

Finish the inverse at every scheduled snapshot, even for an empty
box or a canceled action. It starts the next job.
Otherwise, clearing a box could also discard a matrix change that
a later test needs. Successive snapshots at one level are \(n\)
rounds apart and \(q\le n\), so the previous inverse is ready in time.

\paragraph{Computing the inverse without scanning the history.}
Log signed changes with their own copies of the vectors, so list
edits cannot change them. At each snapshot close the log and switch
buffers. The first job starts from the identity. Each closed log
contains at most \((D+1)n\) changes. Replay them chronologically in
at most \(D+1\) batches of at most \(n\) changes. In one batch let
\(W\) be the old inverse, \(Z_0\) the matrix of columns and
\(\Gamma\) the diagonal of nonzero signed coefficients. With \(Y=WZ_0\)
the inverse after the batch is
\begin{equation}\label{cl:wood}
 W-Y(\Gamma^{-1}+Z_0^\top Y)^{-1}Y^\top .
\end{equation}
Indeed multiplying by \(W^{-1}+Z_0\Gamma Z_0^\top\) gives the identity.
The determinant ratio of the two positive definite endpoints equals
\(\det\Gamma\,\det(\Gamma^{-1}+Z_0^\top WZ_0)\). Thus the small
matrix is nonsingular even with repeated columns or mixed signs.
Use pivoted elimination on its actual width in \(O(n^3)\) operations.

\paragraph{Where the factor \(7/8\) comes from.}
For products of square blocks of side \(n\), the seven-product
recursion of \citet{strassen} uses \(O(n^{\omega_{\mathrm{S}}})\) field operations,
\(\omega_{\mathrm{S}}=\log_2 7\). The seven recursive calls can reuse scratch
one at a time, so space is bounded by a geometric sum of order
\(n^2\). Tile each long axis in blocks of length \(n\), padding
only the products. Since \(n<2\sqrt d\), the rectangular products
in~\eqref{cl:wood} cost \(O(d^2 n^{\omega_{\mathrm{S}}-2})\).
Doubling \(n\) multiplies this bound by \(7/4\) but doubles the
available time. Thus the per-round bound for these products has ratio \(7/8\)
once \(n\ge2\).

\paragraph{A bound in every round.}
An application of \(C_i\) uses its list and, if \(i=L\), the
permanent term. Store \(B\) as well as \(F\) for this purpose.
All scans through level \(j\) cost \(O((j+1)^2d^2)\) by
Lemma~\ref{cl:budget}. The inverse, products, tests and proposed
vectors for one job fit a budget
\[
 c_0\big(d^2 n^{\omega_{\mathrm{S}}-2}+n^3+(j+1)^2d^2\big)
\]
for an absolute integer \(c_0\) large enough for the fixed loops
and \(D+1\) batches. Spend at most this budget divided by \(q\),
rounded up, on each of the \(q\) rounds, pausing at primitive
instructions. Delivery then needs only the vector operations and
at most one list edit or light update counted earlier.
Since \(q\ge n/2\), even charging every level in the same round
costs at most a constant times
\[
 d^2\sum_{j\ge1}\left((7/8)^{j-1}+
 \frac{(j+1)^2}{2^{j-1}}\right)+\sum_{j=1}^L n_j^2+L
 =O(d^2).
\]
Both series converge and \(\sum_j n_j^2<4n_L^2/3<16d/3\).
The bound includes all canceled work.

\paragraph{The first round and peak space.}
Scan integers up to \(4096d\), comparing squares to \(4096^2d\),
to compute \(4096K_0\). Generate periods, thresholds and budgets
by rational operations, using \(n_j^{\omega_{\mathrm{S}}}=7^{j-1}\).
A countdown by unit instructions implements a rounded-up quota.
Only relative clock positions are needed. Start with a shared identity
and empty lists. Reserve address ranges without clearing unused cells,
and count private copies and first writes in the corresponding jobs.
For \(d=1\) the only clock has \(n=q=1\).

Summing the list sizes gives \(O(d^2(L+1)^2)\) words. Both log
buffers together take \(O((D+1)d\sum_j n_j)\) words.
Jobs, matrices and scratch take \(O(\sum_j(d+n_j)^2)\), and
points, plans, snapshots and counters take
\(O(d(L+1)^2+(L+1)^3)\) more. This proves the peak bound in
Theorem~\ref{thm:clock}. Only the IO recommendation needs LO.
The work constant is very large. The counter permits \(2^{171}\)
level-0 deletions and partial restorations combined in one round.

\subsection{An exact shortcut for repeated short steps}\label{cl:skip}
A failed full trial might be followed by many identical short steps.
At the start of a trial all coordinates are strictly inside their
immediate deletion thresholds. Along the proposed ray this strict
condition holds on an interval containing the start, since every
coordinate is affine. A failed wall test puts the final endpoint
outside that interval. Use integer bisection to find the first grid
point outside it. Search over \(0,\ldots,J\), declaring points
past the remaining time to fail. This takes at most 84 further list
scans. Move directly to that grid point and run the deletion test.

Before the chosen point there is no deletion, the proposed velocity
is constant, and every full trial would end at the same unacceptable
endpoint. The first failing grid point still respects the true wall
by Lemma~\ref{cl:walls}. The skipped steps never increment the counter.
Thus all ties, deletions and subsequent points agree with the literal
rule. A successful full trial is always taken directly. A new search
may be required after each deletion.

\section{Completing the proof of Theorem~\ref{thm:clock}}\label{app:clocksharp}
The one-part clock rule already has quadratic work in every round.
Its analysis charges \(4.20105189d\) for large records still present
at the end of a prefix. We reduce this charge to just over \(4d\)
by removing weight gradually. The same choice of parameters below
gives both bounds in Theorem~\ref{thm:clock}.

\subsection{Two changes to the rule}
We change the step size by setting \(K=K_0\), so \(\alpha=1/(2K_0)\),
and split each large record into \(N=512\) parts sharing \(G,x,a\).
The walls must leave enough room for a deletion to pay for a
move that stops just short of a wall.
For \(0\le\ell\le N\) put
\(\omega_\ell=N/(2N-\ell)\). For \(1\le\ell\le N\) set
\[
 b_\ell=1/N,\qquad k_\ell=\omega_{\ell-1}+\omega_\ell,\qquad
 m_\ell=4\omega_{\ell-1}\omega_\ell+\delta,\qquad \delta=2^{-26}.
\]
Keep a suffix of the parts, initially all of them. The flag, wall and
deletion tests for a large record use the first remaining part.
Delete that part alone and count one deletion. Remove the record
when empty. All clocks, other records, budgets and thresholds stay
unchanged. With total remaining weight \(Q=\sum b_\ell\), use \(Q\)
in place of \(b\) in~\eqref{cl:metric} for this record. In
\eqref{cl:energy} sum the contributions of the remaining parts.

\subsection{Three checks for the proof}
\paragraph{1. Motion and deletion.}
The walls increase strictly and \(k_1-1=1/(4N-2)>2^{-29}\).
Thus \(z=1\) starts below the first flag. While a part survives,
\(1/512\le Q\le1\), so~\eqref{cl:margin} with \(Q\) gives exactly
the large-record margins used in Lemma~\ref{cl:walls}. Moreover
\[
 k_\ell^2-m_\ell=(\omega_\ell-\omega_{\ell-1})^2-\delta
 >2^{-22}-\delta .
\]
Indeed the smallest difference is \(1/(4N-2)\). Since \(k_\ell<2\),
moving in by \(2^{-28}\) reduces the square by less than \(2^{-26}\).
Hence \(b_\ell((k_\ell-2^{-28})^2-m_\ell)>2^{-32}\).
This is the deletion payment used in Lemma~\ref{cl:immediate}.
Removing weight reduces the metric, as required in the motion proof.

\paragraph{2. Offsets of surviving records.}
The choice of \(m_\ell\) gives
\(4b_\ell\omega_{\ell-1}\omega_\ell=4(\omega_\ell-\omega_{\ell-1})\).
For the suffix starting after part \(r\) we have
\(Q=1-r/N\) and \(\omega_r=1/(1+Q)\). Consequently
\begin{equation}\label{cl:suffix}
 \sum_{\ell=r+1}^N b_\ell m_\ell
 =4(1-\omega_r)+\delta Q=\frac{4Q}{1+Q}+\delta Q.
\end{equation}
In the replay of Lemma~\ref{cl:budget} use the weights still present
at the end. Older survivors had at least those weights when the new
record was created, so the same matrix comparison holds. The
determinant bound still counts records because \(Q\ge2^{-40}\)
for every nonempty one. Each large record now drops the inverse
trace by at least \(xQ/(1+Q)\). Multiplying~\eqref{cl:suffix} by
\(x\) shows that these records cost at most \((4+2\delta)d\) in
total and at most \(2+\delta\) each.

\paragraph{3. The signed insertion term.}
For a fresh large record,
\[
 c=\sum_{\ell=1}^N b_\ell(k_\ell-1)
   =2\sum_{i=N+1}^{2N}\frac1i+\frac1{2N}-1,\qquad
 \lambda=2(1-c),\qquad 1.2274103<\lambda<1.228 .
\]
The last bounds follow by summing the indicated rational numbers.
This choice of \(N\) gives the insertion bound needed below while
retaining the deletion margin in step 1.

At birth \(Q=1\), and~\eqref{cl:suffix} gives offset \(2+\delta\).
With \(\sigma_*=\sigma_t+x-\xi\ge0\) and the same \(s\) as in
Lemma~\ref{cl:immediate}, the inserted term is
\[
 -(1+\delta)x-2(\sigma_*-s)+2(1+c)|\sigma_*-s|
 \le -(1+\delta)x+2c\sigma_*+5|s|.
\]
The inequality follows by evaluating at \(s=0\) and using
\(2+2(1+c)<5\). This is exactly the upper bound needed in the
one-part proof. We still have \(1-2c>0\), \(\lambda+1/4<2\) and
\(\lambda+4/7<2\), so the other cases are unchanged.

\subsection{Regret and work of the clock rule}
The offset estimate above, the unchanged small-record bound and the
trace estimate~\eqref{cl:sixth} give~\eqref{cl:budgeteq} with
\[
 C_{\mathrm{dim}}=4+2^{-18},\qquad C_{\mathrm{time}}=2+2^{-18}.
\]
The induction uses \(1+C_{\mathrm{dim}}/4<2.01\). Now
\(1\le\zeta\le4097/4096\). At both endpoints
\(4\zeta+C_{\mathrm{dim}}/\zeta<6.5178\cdot1.2274103\). The two time cases follow from
\[
 16C_{\mathrm{time}}<(4.6088\cdot1.2274103)^2,\qquad
 6.5178^2 C_{\mathrm{time}}<4(4.6088)^2 .
\]
This proves the regret and loss bounds of Theorem~\ref{thm:clock}. A part deletion is a single signed
rank-one change. Each record needs only its first remaining index
in addition to the common data. All costs in Appendix~\ref{cl:work}
and the shortcut in Appendix~\ref{cl:skip} therefore still apply.

\clearpage
\section{Deterministic lower bounds for longer horizons}\label{app:lower}
The construction in Theorem~\ref{thm:minimax} gains two rounds per
additional coordinate. With more rounds, we can also compare a
coordinate's magnitude to a sequence of thresholds.

\begin{theorem}[Strict comparisons]\phantomsection\label{thm:lower}
For \(\epsilon>0\), put \(d_0(\epsilon)=1+\max\{289,\lceil(13/\epsilon)^4\rceil\}\).
Fix \(d\ge d_0(\epsilon)\), set \(n=d-1\) and take any \(T\ge H(d)=13(n-\lceil\sqrt n\rceil)\).
For every deterministic IO policy for \(T\), one can fix a target
\(w\in\ball\) and \(T\) two-action menus before play so that the expert's
maximizer is unique in every round and
\[
 \Reg_T^{\mathrm{IO}}\ge (4\sqrt{47/50}-\epsilon)\sqrt d .
\]
In each vector game, for every deterministic policy for \(T\) there exist
a target \(w\in\ball\) and \(T\) legal unit replies giving cumulative loss
at least \((2\sqrt{47/50}-\epsilon)\sqrt d\).
\end{theorem}

For \(d\ge290\) and \(T\ge H(d)\), the finite IO bound below exceeds \(2\sqrt{2d-1}\) exactly when
\(3021\le d\le3026\) or \(d\ge3043\).

\paragraph{From signs to magnitudes.}
In IO and homogeneous play, reserve \(w_0=a>0\).
Once the simulation fixes the sign \(\sigma\) of \(w_i\) for \(1\le i<d\),
we can compare \(|w_i|\) to \(h>0\) using
\(w^\top(\sigma e_i-(h/a)e_0)=|w_i|-h\).
We first simulate a sign query and then a comparison tree of depth
twelve on each of \(n-\lceil\sqrt n\rceil\) coordinates.
Each path leaves a consistent magnitude. As in Section~\ref{sec:lower-bounds},
we fix the whole target before play and replay the simulated choices.

Index the coordinates by \(0,\ldots,n\), where \(n=d-1\ge289\). Put
\[
 c_0=\frac{47}{50},\quad m=\lceil\sqrt n\rceil,\quad a=n^{-1/8},
 \quad B_*=\sqrt{1-a^2},\quad D_*=\frac{16B_*^2}{c_0a^2}.
\]
For an initial radius \(B_0\) and a shift \(D\), define
\[
 L(B_0,D)=2\sqrt{c_0}\,B_0\bigl(\sqrt{d+D}-\sqrt{m+1+D}\bigr).
\]
Fix one of the three games. For every prescribed \(T\ge13(n-m)\)
and every deterministic policy for that horizon with its tie-breaking rule
fixed, we construct a target and a legal \(T\)-round play. The loss
is at least \(L(1,0)\) in the strong game, \(L(B_*,D_*)\) in the
homogeneous game and \(2L(B_*,D_*)\) in IO.
Each block uses one coordinate. We first analyze a block at unit
scale, then choose the scale using the remaining radius.

\subsection{The scalar comparison}
After a sign query, our tree in Appendix~\ref{app:tree} determines a positive magnitude. Each
internal node has a threshold \(z\). Leaves in its left and right subtrees
satisfy \(u<z\) and \(u>z\), respectively.
Every leaf \(u\) lies strictly in \((0,4)\), satisfies all comparisons
on its path, and obeys
\begin{equation}\label{eq:tree}
 u+\sum_{\mathrm{path}}|u-z|\ge c_0+u^2 .
\end{equation}
The first term \(u\) comes from the sign query. With only that query,
\(u-u^2\le1/4\). One more comparison at \(z=17/32\) with leaves
\(1/4\) and \(1\) gives \(u+|u-z|-u^2=15/32\) at either leaf.
Appendix~\ref{app:tree} gives a tree of depth twelve with 244 leaves, each
satisfying \eqref{eq:tree}. Each coordinate costs at most thirteen rounds.

\subsection{Playing the comparisons}\label{app:blocks}

In the strong game, take \((w_0,B_0,D)=(0,1,0)\). In the other two models, we
reserve
coordinate zero and take \((w_0,B_0,D)=(a,B_*,D_*)\).
Start with the remaining radius \(B=B_0\) and write
\(M_\ell=\sqrt{1+D/\ell}\). For
\(\ell=n,\ldots,m+1\), the next coordinate is \(i=n+1-\ell\).
Set the scale \(\tau=B/\sqrt{c_0\ell}\) before the first query
of this block. At the first comparison, choose a sign
\(\sigma\in\{-1,1\}\) as specified below. Keep \(\tau,\sigma\) fixed and set
\(w_i=\sigma\tau u\) upon reaching leaf \(u\). Every leaf fits the remaining radius since
\(u^2<16<c_0\ell\). Write \(p[i]\) and \(\hat w[i]\) for coordinate \(i\) of the current
query and estimate, respectively.

\paragraph{Strong game.}
We first choose the sign so that \(\sigma p[i]\le0\) and reply
with \(\sigma e_i\). The learner incurs a loss of at least \(\tau u\). At a
node \(z\), if
\(\sigma p[i]\ge \tau z\), we reply with \(-\sigma e_i\) and take the left
branch, for a loss of \(\sigma p[i]-\tau u\ge \tau(z-u)\). Otherwise, we reply
with \(\sigma e_i\) and take the right branch, for a loss of
\(\tau u-\sigma p[i]\ge \tau(u-z)\). Each reply is legal for every leaf
remaining on the chosen branch. By \eqref{eq:tree}, the block costs
at least \(\tau(c_0+u^2)\).

\paragraph{Homogeneous game.}
For the initial reply, we use \(\sigma e_i\) with \(\sigma\hat w[i]\le0\).
At each node, we use the reserved coordinate to encode the threshold
in the unit direction
\begin{equation}\label{eq:treevector}
 v_z=\frac{\sigma e_i-(\tau z/a)e_0}{\sqrt{1+(\tau z/a)^2}},\qquad
 w^\top v_z=\frac{\tau(u-z)}{\sqrt{1+(\tau z/a)^2}} .
\end{equation}
If \(\hat w^\top v_z\ge0\), we reply with \(-v_z\) and take the left branch.
Otherwise, we reply with \(v_z\) and take the right branch. By construction,
the reply has a nonpositive inner product with the estimate. By the path
inequalities, its inner product with the target is strictly positive. Since
\(B\le B_*\) and
\(0<z<4\), we have \((\tau z/a)^2\le D_*/\ell\). Each denominator is
thus at most \(M_\ell\), so the block costs at least
\(\tau(c_0+u^2)/M_\ell\).

\paragraph{IO.}
After the learner commits to its estimate, we offer \(\{\pm e_i\}\)
and return \(\sigma e_i\), the action opposite to the recommendation.
The learner incurs regret of \(2\tau u\). At each node, again after commitment,
we offer the menu
\(\{\pm v_z\}\) from \eqref{eq:treevector}. If the recommendation is
\(v_z\), the expert chooses \(-v_z\) and we take the left branch.
Otherwise, the expert chooses \(v_z\) and we take the right branch.
For every leaf in the selected subtree, the expert's action is the
unique maximizer. The regret is \(2\tau|u-z|/\sqrt{1+(\tau z/a)^2}\).
The block costs at least \(2\tau(c_0+u^2)/M_\ell\) for any deterministic
selection from the pair. The argument uses no maximization by the learner. The
IO bound therefore extends beyond Section~\ref{sec:model} to arbitrary
deterministic choices from pairs.

\paragraph{Paying for the coordinates.}
Let \(x=u^2/c_0\), so \(0<x<16/c_0<m+1\le\ell\).
Set \(q=\sqrt{1-x/\ell}\) and update \(B'=Bq\) after the block.
Then \((B')^2=B^2-w_i^2\). We set the last \(m\) coordinates to zero.
In all three games, the block loss (half the regret in IO) is at least
\[
 \frac{\tau(c_0+u^2)}{M_\ell}
 =\frac{\sqrt{c_0}\,B(1+x)}{\sqrt{\ell+D}}.
\]
A large \(u\) gives more loss now but leaves less radius for later blocks.
To balance the two effects, we sum the bounds using
\[
 \Psi(\ell,B)=2\sqrt{c_0}\,B\bigl(\sqrt{\ell+1+D}-\sqrt{m+1+D}\bigr),
\]
which vanishes exactly at the stopping index \(\ell=m\). Write \(r=\sqrt{\ell+D}\) and \(s=\sqrt{m+1+D}\). Since
\(r\ge s\), \(x\le m+1\) and \(q\ge q^2=1-x/\ell\),
\[
 2r(r-s)\le 2(r^2-s^2)=2(\ell-m-1)
 \le 2\ell-x\le \ell(1+q).
\]
Multiplying by \(1-q\) bounds \(2r(r-s)(1-q)\) by \(x\).
Rationalizing gives \(2r(\sqrt{r^2+1}-r)\le1\). Consequently,
\[
 \frac{\Psi(\ell,B)-\Psi(\ell-1,B')}{\sqrt{c_0}\,B}
 = 2(\sqrt{r^2+1}-r)+2(r-s)(1-q)
 \le \frac{1+x}{r}.
\]
Each block covers the corresponding potential drop. Summing the drops gives
\(\Psi(n,B_0)=L(B_0,D)\)
because \(\Psi(m,B_{\mathrm{end}})=0\). Since \(m=O(\sqrt n)\),
\(D_*=O(n^{1/4})\) and \(B_*\to1\), both vector bounds divided
by \(\sqrt d\) tend to \(2\sqrt{c_0}\). The IO coefficient tends
to \(4\sqrt{c_0}\).

\paragraph{Fixing the instance.}
The simulation takes at most \(13(n-m)\) rounds. The radius recursion
gives \(\|w\|^2=w_0^2+B_0^2-B_{\mathrm{end}}^2\le1\).
Later coordinates cannot change a previous comparison, which uses
only its own coordinate and possibly coordinate zero. Thus all
simulated replies are legal for this one \(w\). Fix \(w\) before
play. Given the same preceding history, the deterministic policy
makes the same query and, in IO, the same choice from the recorded
pair. Thus, by induction, replay reproduces the simulation. The witness may
depend on \(T\) and the policy. For randomized policies, simulation may require
private draws.

Padding to \(T\) adds nonnegative losses. In IO, repeat the last pair
with its unique expert choice, fixing the entire menu sequence before
the first round. In the strong game, we orient
a coordinate vector to have a nonnegative inner product with \(w-p\).
In homogeneous play, we orient a unit vector orthogonal to the query
to have a nonnegative inner product with \(w\), which is possible
since \(d>1\). For a fixed deterministic anytime policy, the same
simulation followed by indefinite padding gives one target and one
play witnessing the bound at all \(T\ge13(n-m)\).

\paragraph{The finite IO coefficient.}
Write \(Y=n^{1/4}\), \(\beta=(m+1)/(n+1)\) and
\(\chi=D_* /(n+1)=16(Y-1)/(c_0(Y^4+1))\). Rationalizing gives
\[
 Q(n)=\frac{2L(B_*,D_*)}{\sqrt d}
 =4\sqrt{c_0(1-1/Y)}\,\frac{1-\beta}{\sqrt{1+\chi}+\sqrt{\beta+\chi}} .
\]
\paragraph{A sufficient dimension for Theorem~\ref{thm:lower}.}
Put \(x=1/Y\le1/4\). Since \(m\le\sqrt n+1\), we have
\(\beta\le x^2+2x^4\), \(\chi\le16x^3/c_0\) and
\(\beta+\chi\le(9/8+4/c_0)x^2<(49/9)x^2\). Hence
\[
 \frac{Q(n)}{4\sqrt{c_0}}
 =\sqrt{1-x}\big(\sqrt{1+\chi}-\sqrt{\beta+\chi}\big)
 \ge 1-x-\sqrt{\beta+\chi}\ge 1-\tfrac{10}{3}x .
\]
Since \((40/3)^2c_0<13^2\), we obtain
\(Q(n)\ge4\sqrt{c_0}-13n^{-1/4}\).
The homogeneous coefficient is \(Q(n)/2\). The strong coefficient
is at least this large, since \(B_*\le1\) and the rationalized
difference of roots decreases with \(\chi\). Thus, for every \(\epsilon>0\), the
following cutoff suffices in all three games.
\[
 d_0(\epsilon)=1+\max\{289,\lceil(13/\epsilon)^4\rceil\}.
\]

\paragraph{When does the tree improve the short-horizon bound?}
For \(n\ge289\), \(H(d)=13(n-m)\ge2d-1\). Compare the two IO
lower bounds at \(T\ge H(d)\) by taking their ratio
\[
 C(n)=\frac{Q(n)}{2\sqrt{2-1/d}}
 =2\sqrt{c_0\,\frac{(1-1/Y)(Y^4+1)}{2Y^4+1}}\,
      \big(\sqrt{1+\chi}-\sqrt{\beta+\chi}\big).
\]
Replacing \(m\) by \(Y^2\) or \(Y^2+1\) gives an upper bound \(C_+\)
or a lower bound \(C_-\), respectively. Both increase with \(Y\ge4\),
as does \(C\) while \(m\) is constant. Indeed, the fraction under the
first root increases since \((Y^4+1)(2Y^4+1)>4Y^4(Y-1)\).
The difference of roots decreases in each of \(\chi,\beta\), and both
arguments decrease in all three cases by differentiation.
The following six values suffice. Each entry is
\(\lfloor10^6(\text{ratio}-1)\rfloor\).
\[
\begin{array}{c|rrrrrr}
\text{ratio}& C_+(54^2)&C(3019)&C(3020)&C(3041)&C(3042)&C_-(56^2)\\
\hline
 &-3411&-8&33&-7&34&2913
\end{array}
\]
To reproduce the floors, use rational interval arithmetic, enclosing
each square root of an endpoint \(v\) by \([j,j+1]10^{-12}\) with
\(j=\lfloor\sqrt{\lfloor10^{24}v\rfloor}\rfloor\).
Take two successive roots for \(Y\) and use \(Y^4=n\) exactly.
The envelopes settle \(289\le n\le54^2\) and \(n\ge56^2\).
Between them \(m=55\) through \(n=55^2\), then \(m=56\).
The jump at \(n=3026\) temporarily reverses the comparison.
Thus \(C(n)>1\) exactly for \(3021\le d\le3026\) or \(d\ge3043\).

\subsection{The strict tree and its integer check}\label{app:tree}
In the Python~3 listing, \([Z,l,r]\) has threshold \(Z/s\) and children
\(l,r\). A leaf \(U\) represents \(u=U/s\). The open interval
\((\mathrm{lo},\mathrm{hi})\) enforces all strict comparisons on the path.
At each leaf, \(aU+b=U+\sum|U-Z|\), since left branches add \(Z-U\)
and right branches add \(U-Z\). Thus \(q=s(aU+b)-U^2\) equals
\(s^2(u+\sum|u-z|-u^2)\). Its minimum over the 244 leaves is
\(16\,538\,417\,192\,959>47s^2/50\), proving~\eqref{eq:tree} using integer
arithmetic.
\begingroup\footnotesize\setlength{\baselineskip}{10.5pt}
\raggedbottom
\begin{verbatim}
if not __debug__:
    raise RuntimeError("Run with assertions enabled")
s = 4194304
tree = [2818048,[942080,[180224,[8192,1,[40960,8193,[106496,40961,
  180223]]],[499712,[237568,180225,[356352,237569,[462848,[397312,
  356353,462847],499711]]],[802816,[626688,499713,[749568,[667648,
  626689,749567],802815]],942079]]],[1933312,[1253376,[983040,942081,
  [1073152,[991232,983041,[1019904,991233,[1060864,1019905,1073151]]],
  [1187840,[1110016,1073153,[1167360,1110017,1187839]],1253375]]],
  [1642496,[1368064,[1265664,1253377,[1294336,1265665,[1343488,
  1294337,1368063]]],[1527808,[1413120,1368065,[1486848,1413121,
  1527807]],[1622016,[1585152,[1540096,1527809,1585151],1622015],
  1642495]]],[1875968,[1769472,[1671168,1642497,[1728512,1671169,
  1769471]],[1859584,[1818624,1769473,1859583],1875967]],1933311]]],
  [2580480,[2244608,[2007040,1933313,[2125824,[2031616,2007041,
  [2080768,2031617,[2113536,[2097152,2080769,2113535],2125823]]],
  [2220032,[2170880,2125825,2220031],2244607]]],[2490368,[2359296,
  [2265088,2244609,[2310144,[2277376,2265089,[2293760,2277377,
  2310143]],[2347008,[2326528,2310145,2347007],2359295]]],[2457600,
  [2404352,[2363392,2359297,[2379776,2363393,2404351]],[2445312,
  [2416640,2404353,2445311],2457599]],2490367]],[2572288,[2551808,
  [2514944,2490369,[2539520,[2523136,2514945,2539519],2551807]],
  2572287],2580479]]],[2793472,[2727936,[2641920,[2588672,2580481,
  [2609152,2588673,2641919]],[2703360,[2670592,2641921,[2695168,
  [2678784,2670593,2695167],2703359]],2727935]],2793471],2818047]]]],
  [5120000,[3457024,[2908160,2818049,[3100672,[2932736,2908161,
  [2994176,2932737,[3076096,2994177,3100671]]],[3325952,[3182592,
  3100673,[3272704,[3207168,3182593,[3252224,3207169,3272703]],
  3325951]],[3444736,[3403776,3325953,3444735],3457023]]]],[4268032,
  [3678208,[3477504,3457025,[3534848,3477505,[3624960,3534849,
  3678207]]],[3989504,[3760128,3678209,[3878912,[3788800,3760129,
  [3846144,3788801,3878911]],3989503]],[4214784,[4104192,3989505,
  4214783],4268031]]],[4874240,[4538368,[4321280,4268033,[4419584,
  4321281,4538367]],[4788224,[4640768,4538369,4788223],4874239]],
  [5095424,[5025792,[4927488,4874241,[5001216,4927489,5025791]],
  5095423],5119999]]]],[7266304,[5685248,[5193728,5120001,[5357568,
  [5210112,5193729,[5259264,5210113,[5328896,5259265,5357567]]],
  [5558272,[5423104,5357569,[5509120,[5443584,5423105,5509119],
  5558271]],[5668864,[5632000,5558273,5668863],5685247]]]],[6443008,
  [5881856,5685249,[6168576,[5951488,5881857,[6066176,[5980160,
  5951489,[6029312,5980161,6066175]],6168575]],[6385664,[6275072,
  6168577,6385663],6443007]]],[7020544,[6692864,[6483968,6443009,
  [6574080,6483969,6692863]],[6926336,[6795264,6692865,[6889472,
  [6828032,6795265,6889471],6926335]],7020543]],[7241728,[7172096,
  [7073792,7020545,[7147520,7073793,7172095]],7241727],7266303]]]],
  [9338880,[7806976,[7331840,7266305,[7491584,7331841,[7684096,
  [7548928,7491585,[7639040,7548929,7684095]],[7790592,[7753728,
  7684097,7790591],7806975]]]],[8536064,[7995392,[7823360,7806977,
  [7868416,7823361,[7946240,7868417,7995391]]],[8273920,[8065024,
  7995393,[8171520,[8093696,8065025,[8138752,8093697,8171519]],
  8273919]],[8482816,[8376320,8273921,8482815],8536063]]],[9101312,
  [8781824,[8581120,8536065,[8679424,8581121,[8757248,[8708096,
  8679425,8757247],8781823]]],[9011200,[8884224,8781825,[8978432,
  [8916992,8884225,8978431],9011199]],9101311]],[9314304,[9252864,
  [9154560,9101313,9252863],9314303],9338879]]]],[11345920,[9867264,
  [9400320,9338881,[9560064,9400321,[9744384,[9613312,9560065,
  [9703424,9613313,9744383]],9867263]]],[10584064,[10055680,9867265,
  [10330112,[10117120,10055681,[10235904,10117121,10330111]],
  [10534912,[10436608,10330113,10534911],10584063]]],[11120640,
  [10821632,[10625024,10584065,[10711040,10625025,10821631]],
  [11046912,[10907648,10821633,11046911],11120639]],11345919]]],
  [13230080,[11870208,[11407360,11345921,[11563008,11407361,[11759616,
  [11620352,11563009,11759615],11870207]]],[12562432,[12054528,
  11870209,[12324864,[12124160,12054529,[12242944,12124161,12324863]],
  12562431]],[13049856,[12787712,[12603392,12562433,[12689408,
  12603393,12787711]],[12988416,[12873728,12787713,12988415],
  13049855]],13230079]]],[14864384,[13737984,[13299712,13230081,
  [13463552,13299713,[13647872,[13508608,13463553,13647871],
  13737983]]],[14364672,[13914112,13737985,[14184448,13914113,
  14364671]],[14770176,[14577664,14364673,14770175],14864383]]],
  [16056320,[15331328,[14938112,14864385,[15101952,14938113,
  15331327]],[15806464,[15507456,15331329,[15740928,15507457,
  15806463]],16056319]],[16642048,[16379904,[16146432,16056321,
  [16293888,16146433,16379903]],16642047],16777215]]]]]]]]]

def check(node, lo, hi, a=1, b=0, depth=0):
    if isinstance(node, int):
        assert lo < node < hi
        q = s*(a*node + b) - node*node
        assert 50*q >= 47*s*s
        return [(q, depth)]
    z, left, right = node
    assert lo < z < hi and depth < 12
    return (check(left, lo, z, a-1, b+z, depth+1)
            + check(right, z, hi, a+1, b-z, depth+1))

leaves = check(tree, 0, 4*s)
assert len(leaves) == 244 and max(d for q, d in leaves) == 12
assert min(q for q, d in leaves) == 16538417192959
\end{verbatim}
\clearpage
\endgroup

\clearpage
\section{Suboptimal reports}\label{app:robustproofs}
We now allow the expert to make mistakes. We use a modification of
Algorithm~\ref{alg:update} that removes a record's weight in 128 equal
parts. The learner processes every reply immediately. The quadratic
work bound of Theorem~\ref{thm:clock} concerns optimal feedback.

\subsection{Guarantees and benchmarks}\label{sec:robust}
In IO, the expert may now report any \(\tilde x_t\in X_t\).
We still measure regret against an optimal action \(x_t^\star\). Write \(\Delta_T=\sum_{t\le T}w^\top(x_t^\star-\tilde x_t)\)
for the expert's total shortfall and \(x_\pm=\max\{\pm x,0\}\).

\begin{theorem}[Robustness]\phantomsection\label{thm:robust}
Fix \(d\ge1\). Each rule below is anytime and needs no error budget.
It uses \(O(d^3\log^2(2d))\) operations in the worst round,
\(O(d^2\log(2d))\) on average over every nonempty prefix
and \(O(d^2\log(2d))\) peak words. This excludes one LO call per
IO round. The vector games require no LO. For every \(w\in\ball\) fixed before play,
its bound holds for every \(T\ge0\) and every adaptive \(T\)-round play
under the stated feedback.

\noindent\textup{(a)} In IO, the 128-part rule uses
\(g_t=(\tilde x_t-\hat x_t)/2\). For every maximizing recommendation
and every feasible report in each round,
\(\Reg_T^{\mathrm{IO}}<6.518\sqrt d+6\Delta_T\).

\noindent\textup{(b)} In homogeneous play, allow any unit \(v_t\) with
\(\hat w_t^\top v_t\le0\), regardless of the sign of \(w^\top v_t\).
The 128-part rule gives
\(\sum_{t\le T}(w^\top v_t)_+<3.259\sqrt d+6\sum_{t\le T}(w^\top v_t)_-\).

\noindent\textup{(c)} In the strong game, allow any \(g_t\in\ball\) and
either sign of \(r_t=(w-p_t)^\top g_t\). The lift at the end of this appendix runs the 128-part rule in dimension \(d+1\)
and gives \(\sum_{t\le T}(r_t)_+<28\sqrt d+6\sum_{t\le T}(r_t)_-\).
\end{theorem}

\paragraph{Earlier bounds.}
Write \(C_T=\sum_{t\le T}(r_t)_-\). For unit strong replies and radius \(R>0\), \citet[Theorem~3.6]{cai}
use a budget \(\bar C\ge0\) fixed before play to bound the sum of positive
scores by \(O(dR+\bar C)\) when \(C_T\le\bar C\).
Their fixed step \(\alpha=R/(4\sqrt3\,d)\) needs no budget and gives
\(O(dR)\) for \(C_T\le4dR/\sqrt3\).
\citet[Section~4]{gupta} sketch \(O(R\sqrt d+C_T)\) without knowing \(C_T\).
\citet[Appendix~H.8.2]{sakaue2026small} transfers this to IO, giving
\(O(\sqrt d+\Delta_T)\) against optimal actions.
At \(R=1\) we match both rates with work per round depending only on \(d\).

\paragraph{Regret against reports.}
Subtracting \(\Delta_T\) in (a) gives
\(\sum_{t\le T}w^\top(\tilde x_t-\hat x_t)=\Reg_T^{\mathrm{IO}}-\Delta_T
<6.518\sqrt d+5\Delta_T\).
For this benchmark, \citet[Corollary~8]{sakaue2026small} obtains
\(O(\sqrt d+d^{1/4}\sqrt{\Delta_T})\)
with \(O(Td(d+T)\log(T+2))\) total work, including projections
and excluding menu optimization
\citep[Appendix~D.5.3, Eq.~(148)]{sakaue2026small}. See Appendix~\ref{app:table-notes} for the work calculation.

\subsection{One record, several pairs of walls}
Use \(N=128\), \(a_0=1/2\) in~\eqref{eq:params} and the same light
update~\eqref{eq:field}. Each record consists of \(N\) parts of weight
\(b_\ell=1/N\), for a total of \(b=1\) at creation. For \(0\le j\le N\)
and \(1\le\ell\le N\), define
\[
 q_j=1-j/N,\qquad \omega_j=\frac{1}{1+q_j},\qquad
 k_\ell=\omega_{\ell-1}+\omega_\ell .
\]
Each record stores one direction, variance and anchor as in
\eqref{eq:state}, and one more integer \(j_i\), initially zero.
It counts how many parts have left. In \(H\), replace the multiplier
\(b\) of record \(i\) by \(q_{j_i}\).

For a record with \(j_i=j<N\), the current walls are
\(-k_{j+1}\) and \(k_{j+1}\). At the first hit of either wall, increase
\(j_i\) by one, subtract \(g_i g_i^\top/(N s_i^2)\) from \(H\), and
apply~\eqref{eq:inverse}. Discard the record when \(j_i=N\).
Otherwise keep its anchor. Since \(\omega_j\) increases strictly
from \(1/2\) to \(1\), we have \(1<k_1<\cdots<k_N<2\). After each nonfinal hit
the point is strictly inside the next pair of walls.
For example, the first hit leaves \(127/128\) of the weight.
If the point then crosses the opposite wall at the new width, the
second hit leaves \(126/128\). A removed part never returns.

As in Algorithm~\ref{alg:update}, mark every tie before changing any
weight. Process endpoint hits before computing \(s^2\). There are at
most \(Nm\) removals in a round starting with \(m\) records.

\subsection{How much can a survivor cost?}
Reinsert the survivors as in Lemma~\ref{lem:survivors}. Use the
\emph{current} weight \(q=q_{j_i}\) of each record, even if it lost
parts after other records were born. When \(i\) was born, each earlier
survivor had at least its current weight. Thus \(C\preceq H_i^-\)
still holds. Reinserting \(i\) lowers \(\tr(C^{-1})\) by at least
\(q s_i^2/(1+q)\), multiplies the determinant by at least \(1+q\)
and raises the trace by at most \(q/\theta\). Using \(1/N\le q\le1\)
gives
\begin{equation}\label{eq:stagedsurv}
 \sum_{i\ \mathrm{live}}\frac{q_{j_i}s_i^2}{1+q_{j_i}}\le d,\qquad
 (1+1/N)^m\le(1+m/(d\theta))^d .
\end{equation}
Since \(N\) is fixed, the logarithmic estimate in Lemma~\ref{lem:survivors}
again gives \(m=O(d\log(2d))\).
The estimates for work and peak storage in Section~\ref{sec:proof} follow
with \(Nm\) in place of \(m\) for the number of removals. Over \(T\)
rounds at most \(NT\) parts leave, counting ties separately.
Every nonfinal segment removes a part. Including initialization, the
\((N+1)T\) bound on segments gives the claimed average work.

\subsection{Choosing the walls}
The first bound in~\eqref{eq:stagedsurv} suggests allowing a record of
weight \(q\) a deficit of \(4s_i^2 q/(1+q)\) in units of \(\alpha^2\).
At birth this is \(2s_i^2\). One \(s_i^2\) offsets the quadratic
term at \(z=1\), and the other cancels the variance cost of motion.

To allocate this deficit, let \(A=4\), \(m_\ell=4\omega_{\ell-1}\omega_\ell\).
Then \(b_\ell m_\ell=4(\omega_\ell-\omega_{\ell-1})\).
Summing over the remaining parts gives
\begin{equation}\label{eq:suffix}
 \sum_{\ell>j}b_\ell m_\ell=\frac{4q_j}{1+q_j}\quad(0\le j\le N),
 \qquad \sum_{\ell=1}^N b_\ell m_\ell=2.
\end{equation}
A departing part needs \(k_\ell^2\ge m_\ell\).
Our rational choice of wall has exactly the slack
\(k_\ell^2-m_\ell=(\omega_\ell-\omega_{\ell-1})^2\).

Replace~\eqref{eq:potential} by
\begin{equation}\label{eq:stagedpotential}
 \begin{aligned}
 L_\ell(z,y)&=z^2-2yz+2k_\ell|y|-m_\ell,\\
 \V&=\|w-p\|_B^2+
 \alpha^2\sum_{i\ \mathrm{live}}s_i^2\sum_{\ell>j_i}
 b_\ell L_\ell(z_i(p),y_i).
 \end{aligned}
\end{equation}
Since \(|z_i(p)|\le k_\ell\) for every remaining part, we have
\(L_\ell\ge-m_\ell\), and \(L_\ell\ge0\) at either of its own walls.
These facts hold for either sign of \(y_i\).
Let \(M_T=\sum_{i\ \mathrm{live\ after}\ T}4s_i^2q_{j_i}/(1+q_{j_i})\).
Then \(\|w-p_{T+1}\|_{B_{T+1}}^2\le\V_{T+1}+\alpha^2M_T\).
By~\eqref{eq:stagedsurv} we have \(M_T\le4d\), and each record
contributes at most \(2\). The light update is unchanged and
\(\alpha\le1/2\), so the proof of Lemma~\ref{lem:light} applies
verbatim. Thus~\eqref{eq:floor} holds with \(A=4\).

\paragraph{The step that changes.}
Each \(L_\ell(z,y)-(z-y)^2\) is constant in \(z\). Thus motion still
obeys~\eqref{eq:motion}, since each removal decreases \(H\) and cannot
increase \(\V\). Put
\(c=\sum_\ell b_\ell(k_\ell-1)\), \(\lambda=2(1-c)\).
The term added at birth, in units of \(\alpha^2s^2\), is
\[
 \sum_{\ell=1}^N b_\ell L_\ell(1,y)
 =-1-2y+2(1+c)|y| .
\]

\paragraph{Choice of constants.}\label{app:numbers}
The coefficient \(c\) is the average of the forward
distances \(k_\ell-1\) from the initial position. We choose 128 so that
this average gives the stated constants with rational walls.
Using \(\omega_j=N/(2N-j)\) gives
\begin{equation}\label{eq:harmonic}
 0.386301<c=2\sum_{i=129}^{256}\frac1i+\frac1{256}-1<0.386302 .
\end{equation}
Indeed, \(\sum_{i=129}^{256}\lfloor10^{11}/i\rfloor=69\,119\,786\,964\).
The scaled reciprocal sum lies between this integer and this integer
plus \(128\). Substituting these endpoints gives~\eqref{eq:harmonic}.

In particular, \(5/7<2c\) and \(c<1/2\).
For any working dimension \(d'\), set \(A=4\), \(a_0=1/2\)
and use \(0.386302\) as an upper bound on \(c\) in~\eqref{eq:coef}.
At \(\zeta=1\) and \(257/256\) the resulting coefficients are
\(4096015625/1256853504\) and \(4112046875/1261763088\), both below
\(3.259\). By convexity this bounds the whole interval.

\subsection{The cost of a negative score}
Fix integers \(d'\ge1\), \(T\ge0\) and any \(T\) replies of norm at most
one. Run the 128-part rule from initialization in dimension \(d'\).
We will take \(d'=d\) in IO and homogeneous play and \(d'=d+1\)
for the strong-game lift. The parameters \(K,\alpha\) use \(d'\).
For any comparator \(w\) in the unit ball, write
\[
 r_t=(w-p_t)^\top g_t,\quad
 \Lambda_t=\sum_{i\le t}(r_i)_+,\quad C_t=\sum_{i\le t}(r_i)_-,
 \qquad \mathcal A_{d'}=\alpha^2 d'(4+P)\le1+2^{-17}.
\]
We first allow only as much error as the distance bound \(5\) permits.
If \(\|w\|^2+\mathcal A_{d'}+7\alpha C_T\le25\), we claim that for
every \(0\le t\le T\),
\[
 \|w-p_{t+1}\|_{B_{t+1}}^2+\lambda\alpha\Lambda_t
 \le\|w\|^2+\mathcal A_{d'}+7\alpha C_t .
\]

\paragraph{A new record.}
The distance comparison and deletion argument for
\eqref{eq:stagedpotential} hold for every \(y_i\). So does the motion
bound~\eqref{eq:motion} for every \(r\). At creation
\(\alpha s^2 y_i=r+e\) with \(e\ge0\).
Keep the absolute value in the birth term above.
Combining the motion and the new record gives
\[
 \begin{aligned}
 \Delta\V
 &\le -2\alpha r+\alpha^2s^2-\alpha e
      -\alpha^2s^2-2\alpha(r+e)+2\alpha(1+c)|r+e|\\
 &\le -\lambda\alpha r_+ +(6+2c)\alpha r_--(1-2c)\alpha e\\
 &\le -\lambda\alpha r_+ +7\alpha r_- .
 \end{aligned}
\]
The second line uses \(|r+e|\le |r|+e\). In particular, a record born
with negative score needs no correction at a later deletion.

\paragraph{A light update.}
Suppose the starting distance in \(B\) is at most \(5\), so
\(|r|\le5u\). Now the mixed term in the square may be positive.
Since \(0\le\xi\le\alpha s^2\) and
\(\eta s^2\le\eta u\le\alpha/7\le1/14\), we have
\[
 \eta(r-\xi)^2\le(5\alpha/7)|r|+(\alpha/7)r_-+\eta\alpha^2s^4.
\]
Adding~\eqref{eq:motion} gives
\(\Delta\V\le-\lambda\alpha r_+ +7\alpha r_-+\alpha^2 j\),
since \(5/7<2c\) and \(2+6/7<7\).

\paragraph{Induction.}
The bounds on \(J_t,M_t\) in~\eqref{eq:floor} use only the norm
bound on the replies. Under the premise, the conclusion at \(t-1\)
implies the starting distance is at most \(5\), since \(C_{t-1}\le C_T\).
Summing the round inequalities from initialization, including zero
replies which change nothing, gives
\[
 \V_{t+1}+\lambda\alpha\Lambda_t\le
 \|w\|^2+\alpha^2J_t+7\alpha C_t.
\]
Add \(\alpha^2M_t\) and use \(\alpha^2(J_t+M_t)\le \mathcal A_{d'}\). This proves
the implication by induction from \(t=0\).

\subsection{Removing the restriction on the total error}
Suppose \(p_t^\top g_t\le0\) for every \(t\le T\).
After fixing the prefix, take \(\rho=(1+\alpha C_T/3)^{-1}\) in the proof.
At the comparator \(\rho w\), the scores satisfy
\(r'_t=\rho r_t-(1-\rho)p_t^\top g_t\ge\rho r_t\).
Hence \(\Lambda'_T\ge\rho\Lambda_T\) and \(C'_T\le\rho C_T\).
The choice of \(\rho\) ensures
\[
 \|\rho w\|^2+\mathcal A_{d'}+7\alpha C'_T
 \le \rho^2+\mathcal A_{d'}+21(1-\rho)\le21+\mathcal A_{d'}<25 .
\]
Apply the implication at \(\rho w\), drop the final distance and
divide by \(\lambda\alpha\rho\). With
\(\mathcal B_{d'}=(1+\mathcal A_{d'})/(\lambda\alpha)<3.259\sqrt{d'}\)
by the endpoint calculation above, this gives
\[
 \Lambda_T\le\frac{\rho+\mathcal A_{d'}/\rho}{\lambda\alpha}
       +\frac7\lambda C_T
 \le\mathcal B_{d'}+\frac{7+\mathcal A_{d'}/3}{\lambda}C_T
 \le\mathcal B_{d'}+6C_T .
\]
The second step uses \(1/\rho=1+\alpha C_T/3\) and \(\rho\le1\).
The last uses \(7+(1+2^{-17})/3<6\cdot1.227396<6\lambda\).
Keeping the factor \(\rho^2\) on the initial squared distance is
important when we divide by \(\rho\).

\subsection{From scores to losses}
\paragraph{Feasible reports in IO.}
Use \(d'=d\), the estimate~\eqref{eq:estimate} and the reply
\(g_t=(\tilde x_t-\hat x_t)/2\). The recommendation maximizes the
estimate, so \(p_t^\top g_t\le0\). Write
\(\delta_t=w^\top(x_t^\star-\tilde x_t)\).
The recommendation is feasible, hence
\(r_t\ge w^\top g_t\ge-\delta_t/2\) and \(C_T\le\Delta_T/2\).
Keeping the negative scores when converting back to IO gives
\[
 \begin{aligned}
 \Reg_T^{\mathrm{IO}}
 &=\Delta_T+2\sum_{t\le T}w^\top g_t
 \le\Delta_T+2(\Lambda_T-C_T)\\
 &\le2\mathcal B_d+\Delta_T+10C_T
 \le2\mathcal B_d+6\Delta_T .
 \end{aligned}
\]

\paragraph{Homogeneous replies.}
Take \(d'=d\), \(g_t=v_t\). Again \(p_t^\top g_t\le0\), so
\(r_t\ge w^\top v_t\). Taking positive parts preserves this inequality,
and taking negative parts reverses it. Substitution proves
Theorem~\ref{thm:robust}(b).

\paragraph{Adding a coordinate for corrupted strong feedback.}
Run the 128-part rule in dimension \(d'=d+1\). Write \(\tilde p=(a,z)\) for its
query and \(\tilde w=2(w,1)/3\) for the comparator used in the proof, so
\(\|\tilde w\|^2\le8/9\). Choose the case and outer query \(p\) before
receiving \(g\). Write \(r=(w-p)^\top g\) for the outer score.
Feed the inner rule the reply \(G\) below. Its score is
\(R'=(\tilde w-\tilde p)^\top G\).
\[
 \begin{array}{@{}lccc@{}}
 \toprule
 \text{Case}&p&G&R'\\ \midrule
 z>0,\ \|a\|^2\le9z^2& a/z &(g,-p^\top g)/4&r/6\\
 z\le0&0&e_{d+1}&2/3-z\\
 z>0,\ \|a\|^2>9z^2&0&(-a/(2U_a),3/4)&\ge1/6\\
 \bottomrule
 \end{array}
\]
In the first case, \(\|p\|\le3\), \(\|G\|^2\le10/16\) and
\(\tilde p^\top G=0\). In the second case, \(\tilde p^\top G=z\le0\).
In the last case, start \(U_a\) at \(\|a\|_\infty>0\) and double it until
\(U_a^2\ge\|a\|^2\) first holds. Then \(U_a\le2\|a\|\), so
\(\|G\|^2\le13/16\), \(\tilde p^\top G\le(3z-\|a\|)/4<0\), and
\(\tilde w^\top G\ge(2/3)(3/4-1/2)=1/6\).
In rows two and three, \(p=0\) gives \(r_+\le1\). In row one, \(R'=r/6\) holds
even when \(a=0\).
Thus \(r_+\le6R'_+\) and \(6R'_-\le r_-\) on every round, even when the outer
reply is zero. Since \(\|G\|\le1\) and
\(\tilde p^\top G\le0\), apply the preceding rescaling with
\(\rho=(1+\alpha\sum_{t\le T}(R'_t)_-/3)^{-1}\) to the inner scores. With \(\Lambda_T,C_T\) formed from the outer scores, we get
\[
 \Lambda_T\le6\sum_{t\le T}(R'_t)_+
 \le6\mathcal B_{d+1}+36\sum_{t\le T}(R'_t)_-
 \le6\mathcal B_{d+1}+6C_T<28\sqrt d+6C_T .
\]
Computing the squared norm once gives \(O(d)\) overhead.
The work bound in Section~\ref{sec:proof} is independent of score signs, and
\(d'\le2d\).

\clearpage
\section{Finite memory and a rounded implementation}\label{app:memory}
\subsection{Finite memory and fixed query laws}\label{sec:precision}
In IO, the query is the estimate announced before the menu.
Fix \(S\ge1\) probability laws
\(\mu_j\) on the query
space, which is \(\R^d\) in the strong game and \(\R^d\setminus\{0\}\)
otherwise. A learner uses this list if, for every target,
admissible environment and round \(t\) played, its query \(Q_t\) satisfies
\[
 \mathcal L(Q_t\mid\mathcal F_{t-1})=
 \sum_{j=1}^S\pi_{t,j}\mu_j\quad\text{almost surely},
\]
where \(\mathcal F_{t-1}\) is generated by the public history through round \(t-1\)
and \(\pi_t\) is a probability vector measurable with respect to it.
The list is fixed across targets, horizons, rounds and histories.

With \(M\) bits of state, \(S=2^M\) suffices if each state always specifies
one conditional query law.

\begin{proposition}[Finite memory]\leavevmode\phantomsection\label{prop:finitememory}
Fix the game and dimension, with \(d\ge1\) in the strong game and \(d\ge2\)
in IO and homogeneous play. For every list there exist a target \(w\in\ball\)
and an adversary that sees each query before responding.
Against this pair, every learner using the list satisfies
\(\mathbb E\Reg_T\ge cT\) for every \(T\ge1\) within its horizon.
For each such learner run indefinitely, \(\liminf_{T\to\infty}\Reg_T/T\ge c\)
almost surely under that learner's law. Here \(\Reg_T\) is regret or cumulative
loss in the chosen game and \(c=S^{-1/d}\) in the strong game,
\(S^{-1/(d-1)}\) in IO and \(\tfrac12 S^{-1/(d-1)}\) in homogeneous play.
\end{proposition}

\paragraph{Choosing the target.}
The public history includes every past query. Let \(\Pi\) project
strong queries onto the unit ball. In homogeneous
play and IO, let \(\Pi\) normalize the estimate and keep its first
\(d-1\) coordinates. Let \(k=d\) in the strong game and \(k=d-1\)
in the other two games. Put \(m_j=\int \Pi(q)\,d\mu_j(q)\).
Choose \(z\) in the closed \(k\)-dimensional unit ball to maximize
\(\min_{1\le j\le S}\|z-m_j\|\). Compactness gives a maximizer.
Its minimum distance is at least \(S^{-1/k}\), since \(S\) balls of
any smaller radius have insufficient total volume to cover the ball.
Jensen's inequality gives
\(\int\|\Pi(q)-z\|\,d\mu_j(q)\ge S^{-1/k}\) for every \(j\). The same lower bound
therefore holds for the conditional expected distance for every
choice of mixture weights.

\paragraph{Turning distance into loss.}
In the strong game,
use \(w=z\) and reply with \((w-p)/\|w-p\|\) if \(p\ne w\) and
with \(e_1\) otherwise.
The loss in the strong game dominates the projected distance. For homogeneous play
and IO, lift \(z\) to a point \(w\) on the upper unit hemisphere and let \(u\)
be the normalized estimate. Dropping the last coordinate gives
\(\|w-u\|\ge\|z-\Pi(\hat w)\|\). If \(u\ne w\), take
\(v=(w-u)/\|w-u\|\). The scores of \(w,u\) on \(v\) are
\(\|w-u\|/2,-\|w-u\|/2\), respectively. The homogeneous loss is
therefore half the chord length. In IO, the menu \(\{\pm v\}\)
gives both players unique maximizers and forces a loss equal to the
full chord length. At \(u=w\), use the IO menu \(\{\pm w\}\). In homogeneous
play, normalize the projection onto \(w^\perp\) of the first basis vector
with nonzero projection, which exists since \(d\ge2\).

\paragraph{One environment for the entire list.}
The list fixes \(w\) and the entire response rule before we choose
a learner. Fix any learner using the list. Under its induced law,
the loss in round \(t\) dominates \(Z_t=f\|\Pi(Q_t)-z\|\), with \(f=1/2\) in homogeneous play
and \(f=1\) otherwise. Thus \(\mathbb E[Z_t\mid\mathcal F_{t-1}]\ge c\)
almost surely and \(\mathbb E\Reg_T\ge cT\) for every \(T\ge1\) within its horizon.
Strong-game loss can have infinite expectation, but \(Z_t\) is bounded.
For an infinite run of this learner, set
\(D_t=Z_t-\mathbb E[Z_t\mid\mathcal F_{t-1}]\).
Since \(0\le Z_t\le2\) even for unbounded strong queries, these
martingale differences satisfy \(|D_t|\le2\). For each \(\eta>0\), the
Azuma--Hoeffding bound gives
\(\Pr\{\sum_{t\le T}D_t\le-\eta T\}\le\exp(-\eta^2T/8)\).
Apply the Borel--Cantelli lemma for \(\eta=1/j\), \(j=1,2,\ldots\), and take
the countable intersection. This proves the liminf bound almost surely
under the chosen learner's law.

\subsection{A learner with logarithmic word width}\label{app:roundedtheorem}
We adopt the bit model of \citet[Appendix~A]{gupta}. The learner
sees real vectors only through reads. Reading a
true input \(x\in\ball\) at integer precision \(q\ge1\) may return any
\(m\in\mathbb Z^d\) with \(\|2^{-q}m-x\|_\infty\le2^{-q}\), at a cost
of \(O(dq)\) bit operations. Repeated reads need not agree.
The learner outputs exact dyadic queries and uses schoolbook arithmetic. In IO,
the learner fixes an integer objective before
it sees the menu, and the single LO call maximizes this objective over
the menu exactly. The model excludes the cost of the LO call and the
representation of the menu. The learner reads the two actions at finite
precision, while
regret is measured using their true utilities.

\begin{theorem}[Rounded learner]\phantomsection\label{thm:rounded}
For every \(d\ge1\) and each of the three games, there is an anytime learner
in the bit model above, deterministic given the reads and oracle responses.
For every \(w\in\ball\) and \(T\ge0\), the corresponding bound below holds
for every legal \(T\)-round play of that learner against \(w\), including
all admissible reads consistent with the true inputs at the requested
precisions.
\[
 \Reg_T^{\mathrm{str}}<8.35\sqrt d,\qquad
 \Reg_T^{\mathrm{hom}}<8.35\sqrt d,\qquad
 \Reg_T^{\mathrm{IO}}<16.7\sqrt d\qquad(T\ge0).
\]
In IO, the bound holds for every pair of maximizing choices by the learner and
the expert. The learner makes one LO call per IO round and none in the
vector games.
In round \(t\ge1\), it stores
\(O(d^2\log(2d))\) integer words of \(O(\log(d(t+1)))\) bits and uses
\(O(d^4\log(2d)\log^3(2d(t+1)))\) bit operations.
The average cost is \(O(d^3\log^3(2d(T+1)))\) bit operations per round
over every nonempty prefix of length \(T\).
\end{theorem}

\citet[Theorem~A.1 and Corollary~A.5]{gupta} give the corresponding
unit-radius bounds of \(21\sqrt d\) in the strong game and \(42\sqrt d\)
in IO. Both algorithms allow the word width to grow. The rounded
algorithm below uses its own parameters and trajectory.
\subsection{Details of the rounded learner}\label{app:roundeddetails}
We specify the learner of Theorem~\ref{thm:rounded} in the model above. All loss bounds use the true
replies and actions.
Define \(K_2\) as the least power of two
with \(K_2^2\ge d\). For \(t\ge1\), set
\[
 D_d=\log_2(2d),\quad j_t=\left\lceil\log_2
 \big(2^{100}K_2^4(2+2d(t+1))\big)\right\rceil,\quad j_0=j_1 .
\]
In the strong game, the learner queries the stored dyadic point
\(p_t\) before receiving the reply. In homogeneous play and IO, it
publishes the integer vector \(Y_t=2^{600j_{t-1}}p_t\), using
\(+e_1\) if \(Y_t=0\). This fallback differs from the exact-real fallback in
\eqref{eq:estimate}. In IO, the learner fixes the objective before seeing
\(X_t\). A single external LO call then maximizes that objective exactly over
the menu. In homogeneous play and IO, \(p_t\) is a
nonnegative multiple of the published objective, so the sign conditions in
Section~\ref{sec:model} still apply.

Set \(q=10j_t\) in round \(t\). In each vector game, let
\(g_t^{\mathrm{true}}\) be the true reply and let \(\nu\in\mathbb Z^d\)
be the result of reading it at precision \(q\). In IO, let
\(g_t^{\mathrm{true}}=(x_t^\star-\hat x_t)/2\). Read the two actions
at precision \(q+2\), obtaining \(m^\star,\hat m\), and take
\(\nu\) to be \((m^\star-\hat m)/8\) rounded coordinatewise to the
nearest integer, breaking half ties toward \(+\infty\). The IO error
in units of \(2^{-q}\) is at most \(2/8+1/2=3/4\). Thus, in all three games,
\(\|2^{-q}\nu-g_t^{\mathrm{true}}\|_\infty\le2^{-q}\).
The learner advances its clock even when the actions agree. It never tests
the actions for exact equality.

\subsection{Proof of the rounded bound}\label{app:rounded}
Fix \(d\ge1\), the game, \(w\in\ball\), \(T\ge0\) and a legal
\(T\)-round play including the actual reads and all maximizing choices.
For every \(1\le t\le T\), let
\(R_t=(w-p_t)^\top g_t^{\mathrm{true}}\).
In the strong game, \(R_t\) is the actual loss. In homogeneous play
and IO, the commitment in Appendix~\ref{app:roundeddetails} ensures the sign
conditions in Section~\ref{sec:model}, so the actual losses are at most \(R_t\)
and \(2R_t\), respectively. In all three games, \(R_t\ge0\), regardless
of the rounding errors in the reads.

A rounding error can change which wall the learner hits first.
We therefore analyze the trajectory the learner actually follows.
First we show that every computed step is well defined and every
deletion occurs inside a narrow interval. Then we bound the cost of
these errors per round and sum it over time. We count bits last.

\subsubsection{The dyadic rule}\label{app:roundrule}
Use \(K_2,j_t\) from Appendix~\ref{app:roundeddetails}. The parameters below apply throughout
Appendix~\ref{app:rounded}. In round \(t\), put \(j=j_t\). We write \(J=2^j\) for the
precision scale in this round. Set
\[
 \begin{gathered}
 \alpha=1/(4K_2),\quad \tau=\alpha/8,\quad \mu=\tau/4,\quad
 b=1/8,\quad k=9/2,\quad \Theta=2^{-80}K_2^{-4},\\
 m_0=9,\quad c=b(k-1)=7/16,\quad \lambda=2(1-c)=9/8,\quad
 A=(1+b)m_0=81/8,\\
 h=J^{-10},\quad \delta=J^{-8},\quad
 \varepsilon=J^{-100},\quad \sigma=J^{-300}.
 \end{gathered}
\]
The input grid has spacing \(h\). We allow error \(\delta\) in a score
and \(\varepsilon\) in a velocity or variance. The finer grid \(\sigma\)
also sets the duration of a tick.
For each grid step \(a>0\), use \([x]_a=a\lfloor x/a+1/2\rfloor\)
entrywise, including at negative half ties. Compute dot products
exactly before each displayed rounding. Initialize at
\(t=1,\ p_1=0,\ B=I\) with an empty list, and advance the counter after
every round.

\paragraph{Input and state.}
Shrink each coordinate by one unit of read precision toward zero.
This keeps the proxy inside the unit ball for every admissible read.
From the integer vector \(\nu\) in Appendix~\ref{app:roundeddetails}, form the
proxy \(g[\ell]=h\,\operatorname{sgn}(\nu_\ell)(|\nu_\ell|-1)_+\)
for \(\ell=1,\ldots,d\). If \(g=0\), retain the point, permanent matrix and records.
Otherwise, perform the steps below. Index each record by its creation
round \(i\). It stores a vector
\(g_i\), an anchor \(a_i=g_i^\top p_i^+\) at the endpoint where the
record was created, a positive weight \(\gamma_i\) and a fixed
allowance \(d_i=2^{1-8j_i}\). Define
\[
 H=B+\sum_i\gamma_i g_i g_i^\top,\qquad
 z_i(x)=1+\frac{\gamma_i}{\alpha b}(g_i^\top x-a_i),\qquad
 S_i=b/\gamma_i .
\]
The last quantity may be nondyadic and is used only in the proof.

\paragraph{Matrix routine.}
To approximate the inverse of \(M=B\) or \(H\), take the least power
of two \(L\ge\max_\ell\sum_a|M_{\ell a}|\) and start from \(X_0=I/L\).
Apply the following step \(N_{\mathrm{inv}}=\lceil\log_2(300jL)\rceil\)
times and return \(X(M)=X_{N_{\mathrm{inv}}}\).
\[
 P=[X_n M]_\sigma,\qquad Q=[P X_n]_\sigma,\qquad
 X_{n+1}=2X_n-[(Q+Q^\top)/2]_\sigma .
\]
Each call starts from the exact dyadic input matrix.

\paragraph{Wall events.}
We jump to the first tick at or beyond a wall. This avoids
stepping through all the ticks in a round.
The initial number of ticks is \(n=\alpha/\sigma\), a positive integer. While
\(n>0\), rebuild \(H\) and compute \(f=[X(H)g]_\sigma\) for the next
segment. For each live record, set \(z=z_i(p)\) and
\(D_i=\sigma\gamma_i g_i^\top f/(\alpha b)\), and compute
\[
 n_i=\begin{cases}
 \lceil(71/16-z)/D_i\rceil & D_i>0,\\
 \lceil(z+63/16)/(-D_i)\rceil & D_i<0,\\
 +\infty & D_i=0
 \end{cases}
 \qquad\text{and}\qquad a=\min(\{n\}\cup\{n_i\}_i).
\]
Use a flag for infinity, and mark all \(i\) with \(n_i=a\) in the
same scan. Set \(p\gets p+a\sigma f,\ n\gets n-a\) exactly and then delete
the entire marked set, even if \(n=0\). Keep the point on its exact
dyadic grid throughout the motion.

\paragraph{Endpoint.}
Keep the final \(p^+\) as \(p_{t+1}\). Rebuild \(H^-\) after all
deletions, including those on the last tick. Use the computed variance
\(\widehat S=[g^\top X(H^-)g]_\sigma\) to choose the update.
\begin{itemize}
\item If \(\widehat S>\Theta\), let \(a_0=\widehat S-\varepsilon\) and
\(\gamma=\sigma\lceil b/(\sigma a_0)\rceil\).
Append \((g,g^\top p^+,\gamma,2\delta)\) as a new record and retain
the permanent matrix.
\item If \(\widehat S\le\Theta\), including equality, compute
\(U_0=g^\top X(B)g\) without further rounding and use
\[
 \tilde u=\sigma\left\lfloor\sqrt{U_0/\sigma^2}\right\rfloor,\qquad
 \eta=[\tau/(2\tilde u)]_\sigma,\qquad
 B^+=[B+\eta gg^\top]_\sigma+d\sigma I .
\]
Compute the floor by comparing integer squares and round symmetric entries
identically. Store the new permanent matrix with the
existing records.
\end{itemize}

\subsubsection{Accuracy and validity on every segment}\label{app:roundvalid}
\paragraph{Finite inversion.}
We first bound the inversion error under two conditions that the
next induction will verify. For \(I\preceq M\) and \(L\le J^4\)
as above, symmetry gives \(M\preceq LI\). The initial iterate
\(X_0\) lies on the \(\sigma\) grid.
Set \(F_n=I-M^{1/2}X_nM^{1/2}\) in the proof.
The exact iteration squares the residual, giving
\(F_n^0=(I-M/L)^{2^n}\) with norm at most one. Write
\(e_n=\|F_n-F_n^0\|\) in spectral norm. While \(e_n\le1/2\),
\(\|X_n\|\le1+\|F_n\|\le5/2\). Each rounding contributes
at most \(d\sigma/2\) in norm. Multiplication by \(X_n\) propagates the first
product error. Symmetrization is nonexpansive, and conjugation costs a factor
of at most \(L\). Using
\(F^2-G^2=F(F-G)+(F-G)G\) gives
\[
 e_{n+1}\le3e_n+3dL\sigma,\qquad
 e_n\le3dL\sigma\,3^{N_{\mathrm{inv}}}\le3dL\sigma(600jL)^2<J^{-200}
 \quad(0\le n\le N_{\mathrm{inv}})
\]
where the recurrence applies for \(n<N_{\mathrm{inv}}\). These bounds
close the induction from \(e_0=0\), since
\(d,j\le J,\ L\le J^4,\ J\ge2^{100}\).
The reference residual has final norm at most
\(\exp(-2^{N_{\mathrm{inv}}}/L)\le\exp(-300j)\le J^{-300}\), even for \(L=1\).
Conjugating back gives \(\|X(M)-M^{-1}\|\le J^{-101}\).
For a nonzero proxy, write
\(s^2=g^\top(H^-)^{-1}g,\ u^2=g^\top B^{-1}g\) for the full and
permanent variances at the endpoint before the update.
For \(\|g\|\le1\), each computed quantity satisfies its corresponding bound
\[
 \|f-H^{-1}g\|\le\varepsilon,\qquad
 |\widehat S-s^2|\le\varepsilon,\qquad |U_0-u^2|\le J^{-101}.
\]
The velocity and variance roundings contribute at most \(\sqrt d\,\sigma/2\)
and \(\sigma/2\), respectively.

\paragraph{An induction independent of regret.}
We verify that the computations are valid throughout the motion and
under either endpoint update. At the start of round \(t\), we maintain
\(I\preceq B,\ \|B\|\le t^2,\ \|p_t\|\le2\alpha(t-1)\).
There are at most \(t-1\) live records, each satisfying
\[
 \Theta/2<S_i\le s_i^2\le1,\qquad -63/16<z_i(p_t)<71/16 .
\]
Here \(s_i^2\) is the exact variance of the proxy at record creation.
These conditions hold at initialization. The read error is at most
\(h\) per coordinate. Whenever \(|\nu_\ell|\ge2\), the true
coordinate has the sign of \(\nu_\ell\) and magnitude at least
\(h(|\nu_\ell|-1)\). For \(|\nu_\ell|\le1\), the proxy coordinate is zero. Thus
\(\|g\|\le1,\ \|g-g_t^{\mathrm{true}}\|\le2\sqrt d\,h\),
and \(g\ne0\) implies \(\|g\|\ge h\). The proxy loss \(r=(w-p_t)^\top g\)
may be negative. We have
\[
 |r-R_t|\le(1+2\alpha(t-1))2\sqrt d\,h\le\delta,\qquad r\ge-\delta .
\]
For a zero proxy, the point, permanent matrix and records stay fixed.
The clock advances, and \(R_t\) can be positive.

For nonzero \(g\), every existing weight is below \(2b/\Theta\le J\).
During motion, the full matrix changes only at deletions. Thus all
matrices supplied for inversion satisfy \(I\preceq M\),
\(\|M\|\le t^2+(t-1)J\le2J^2\).
The maximum absolute row sum is at most \(\sqrt d\,\|M\|\), giving
\(L\le4J^{5/2}\le J^4\). Hence \(\|f\|\le2\). Throughout the motion of duration
\(\alpha\), we have
\(\|p\|\le2\alpha t,\ \|p-w\|\le J\).
Every finite candidate tick is positive. Since
\[
 |D_i|\le2\sigma/(\alpha S_i)<4\sigma/(\alpha\Theta)
             \le4J^{-298}<1/16 ,
\]
the record's position lies strictly between the inner walls on the tick before
a marked hit. At the hit, its position lies in \([-4,-63/16]\) or
\([71/16,9/2]\).
All survivors stay strictly inside the inner walls. Since the wall
coordinates vary affinely, the whole segment stays within the outer
walls, including when different continuous crossings share the same
ceiling. Each nonfinal segment removes at least one record, so a round
starting with \(m\) records uses at most \(m+1\) segments.

\paragraph{Record creation.}
On the ordinary branch, \(\Theta-\varepsilon<a_0\le s^2\le1\)
and \(s^2-a_0\le2\varepsilon\). Write \(\gamma=b/a_0+\zeta\)
with \(0\le\zeta<\sigma\). The new \(S=b/\gamma\) satisfies
\[
 0\le a_0-S=\frac{\zeta a_0^2}{b+\zeta a_0}\le8\sigma,\qquad
 \Theta/2<S\le s^2,\qquad s^2-S\le3\varepsilon .
\]
Subtracting the variance tolerance before rounding the weight upward
ensures \(S\le s^2\). The new record starts at \(z=1\).

\paragraph{Permanent update.}
On the light branch, \(J^{-12}\le h/t\le u\), \(0<s\le u\le1\),
and \(s^2\le2\Theta\).
In particular, \(U_0>0\) and
\(\lvert\tilde u-u\rvert\le\sigma+J^{-101}/u\le u/8\).
Thus \(\tau u/(2\tilde u)\in[4\tau/9,4\tau/7]\).
Rounding \(\eta\) changes the product by at most \(u\sigma/2\le\tau/16\),
giving \(\mu\le\eta u\le\tau\) and \(\eta\le\tau J^{12}\).
Symmetric rounding costs at most \(d\sigma/2\) in spectral norm.
The diagonal correction therefore yields a positive semidefinite error term
in the decomposition
\[
 B^+=B+\eta gg^\top+E,\qquad 0\preceq E\preceq2d\sigma I .
\]
Since \(u\ge\|g\|/t\), the rank-one increment has norm at most
\(\tau t\). Hence \(\|B^+\|\le t^2+\tau t+2d\sigma\le(t+1)^2\).
We next use this induction to sharpen the bound on the list length.

\subsubsection{Charging the true loss}\label{app:roundloss}
\paragraph{Survivors.}
We bound the length of the live list by reinserting its records into \(C=I\) in
order of creation, as in Lemma~\ref{lem:survivors}. When each record was
created, all earlier survivors were already present with their current weights.
Thus
\(C\preceq H_i^-\) and \(x=g_i^\top C^{-1}g_i\ge s_i^2\ge S_i\).
The trace of the inverse drops by at least \(b x^2/(S_i+bx)\ge bS_i/(1+b)\).
The determinant grows by a factor of at least \(1+b\), while the trace
increases by at most \(2b/\Theta\). Consequently,
\[
 \sum_i bS_i\le(1+b)d,\qquad
 (1+b)^m\le(1+2mb/(d\Theta))^d,\qquad m=O(dD_d).
\]
The last implication uses \(\Theta^{-1}=O(d^2)\) and the logarithm
estimate in that lemma. The bound also holds during a round.

\paragraph{Motion and the sign at birth.}
To bound the rounded motion for a nonzero proxy, interpolate its
segments linearly in elapsed time \(x\in[0,\alpha]\).
Put \(\xi(x)=g^\top(p(x)-p_t)\),
\(\xi=\xi(\alpha)\). The integral \(F(x)\) of \(g^\top H^{-1}g\)
from zero to \(x\), along these same matrices and segment times, is
convex with slopes in \([0,s^2]\), since the full matrix changes only
by deletions. We use monotonicity only for the exact slopes along
these matrices. The velocity error gives
\(|\xi(x)-F(x)|\le x\varepsilon\).
The chord bound on \(F\) gives
\[
 -\alpha\varepsilon\le\xi\le\alpha(s^2+\varepsilon),\qquad
 2\int_0^\alpha \xi(x)\,dx\le\alpha\xi+2\alpha^2\varepsilon .
\]
For a new ordinary record, let \(e=\alpha S-\xi\), \(y=z_i(w)\).
The weight bound and exact endpoint anchor give
\[
 e\ge-4\alpha\varepsilon,\qquad
 \alpha S y=r+e\ge-\delta-4\alpha\varepsilon\ge-2\delta=-d_i .
\]
This bound uses the precision at creation throughout the record's lifetime. The
quantity that was nonnegative in \eqref{eq:sign} can now be negative.

\paragraph{Potential and jumps.}
We give each record a fixed allowance at creation. It covers the
possible negative value of \(y_i\) even if the record survives for
many rounds. As in Section~\ref{sec:proof}, let \(\Phi(B)=\tr(B^{-1/6})\). Write \(z_i=z_i(p)\), \(y_i=z_i(w)\) and use
\[
 \begin{aligned}
 V&=\|p-w\|_B^2+\alpha^2[Ad+\Phi(B)]+\sum_i L_i,\\
 L_i&=\alpha^2 b S_i\{z_i^2+2y_i(k-z_i)-m_0\}+17b\alpha d_i .
 \end{aligned}
\]
Because \(0\le2(k-z_i)\le17\), the fixed allowance covers a negative
linear term. The survivor inequality and \(A=(1+b)m_0\)
give \(V\ge\|p-w\|_B^2\). At a deletion, \(z_i^2\ge(63/16)^2>m_0\),
so removing all marked terms, including their allowances, cannot
increase \(V\).

On a segment, the varying part of the potential is exactly
\(\|p-w\|_H^2\), since
\(\alpha^2 bS_i(z_i-y_i)^2=\gamma_i(g_i^\top(p-w))^2\).
Its derivative differs from \(-2r+2\xi(x)\) by at most
\(2\|p-w\|\|H\|\varepsilon\le4J^3\varepsilon\).
Combining the chord bound with the nonpositive jumps gives
\[
 \Delta_{\mathrm{move}} V\le-2\alpha r+\alpha\xi+J^{-90},
 \qquad 2\alpha^2\varepsilon+4\alpha J^3\varepsilon\le J^{-90}.
\]
The velocity error is thus charged over the total motion time,
including in rounds with several deletions. At the creation of an ordinary
record, \(z_i=1\), so the new term is
\(\alpha^2 S(2cy-1)+34b\alpha\delta\). Substituting it gives
\[
 \Delta V\le-\lambda\alpha r-\alpha e/8
             +34b\alpha\delta+J^{-90}
 \le-\lambda\alpha R_t+2J^{-7}.
\]
Here \(r\ge R_t-\delta\) and the possible cost of a negative \(e\)
is at most \(\alpha^2\varepsilon/2\).

\paragraph{Light rounds.}
With the rounded parameters, \(s^2\le2\Theta\le(\alpha/2^{22})^3\) and
\(\alpha/32\le\eta u\le\alpha/8\le1/32\). For
\(B'=B+\eta gg^\top\), the same calculation as in~\eqref{eq:drop} gives
\[
 \frac{s^2(1+\eta s^2)}{\Phi(B)-\Phi(B')}
 \le \frac{6(1+1/32)^2\cdot32}{2^{22}}<1 .
\]
Since \(B^+=B'+E\succeq B'\), eigenvalue order gives
\(\Phi(B^+)\le\Phi(B')\). Thus the trace drop covers the light
cost even after rounding.

Assume \(V_t\le4\) at the start of the round. The lower bound on the
potential gives \(|r|\le2u\). To bound the quadratic charge, replace \(\xi\) in
this calculation by the nearest point \(z\in[0,\alpha s^2]\). The change is at
most \(\alpha\varepsilon\). The weighted square changes by at
most \(6\eta\alpha\varepsilon\le J^{-80}\). Since
\(\eta z\le\alpha\tau\), the quadratic charge satisfies
\[
 \eta(r-\xi)^2\le 2\tau|r|+2\alpha\tau r_-+
                  \eta\alpha^2s^4+J^{-80}.
\]
The matrix correction error adds at most \(2d\sigma J^2\). Use
\(\alpha\xi\le\alpha^2(s^2+\varepsilon)\) in the motion bound and
pay \(\alpha^2 s^2(1+\eta s^2)\) from the trace. This yields
\[
 \begin{aligned}
 \Delta V&\le-2\alpha r+2\tau|r|+2\alpha\tau r_-+4J^{-80}\\
 &\le-(2\alpha-2\tau)R_t+
           (2\alpha+2\tau+2\alpha\tau)\delta+4J^{-80}\\
 &\le-\lambda\alpha R_t+2J^{-7}.
 \end{aligned}
\]
The second line uses \(|r|\le R_t+\delta,\ r_-\le\delta\) to return to
the true score. Since that score is nonnegative, we can weaken its coefficient
in the last line.

\paragraph{All prefixes.}
For a zero proxy, the same decrement bound holds because \(V\) is unchanged and
\(0\le R_t\le\delta\). To close the induction, note
that initially
\(V_1\le1+(A+1)/16=217/128\). Since \(2^{j_t}\ge2^{100}(t+1)\),
\(\sum_{t\ge1}2^{1-7j_t}\le2^{-699}\sum_{t\ge1}1/[t(t+1)]<1/64\).
The decrement bounds from preceding rounds thus give
\(V_t<219/128<4\) at the start of each round. Induction and
summation give
\[
 \boxed{\displaystyle
 \|p_{T+1}-w\|_{B_{T+1}}^2+\lambda\alpha\sum_{t=1}^T R_t
 \le V_{T+1}+\lambda\alpha\sum_{t=1}^T R_t<219/128 .}
\]
For the coefficient, retain the dependence of the initial bound on
\(K_2/\sqrt d\). Write
\(z=K_2/\sqrt d\in[1,2)\), so that \(\alpha^2d=1/(16z^2)\) and
\(V_1\le1+89/(128z^2)\). Summing the decrement bounds gives
\(\lambda\alpha\sum_{t\le T}R_t\le V_1+2^{-699}\), and
\(1/(\lambda\alpha)=(32/9)z\sqrt d\). Hence
\[
 \frac1{\sqrt d}\sum_{t\le T}R_t\le\frac{32}{9}
 \Bigl[(1+2^{-699})z+\frac{89}{128z}\Bigr].
\]
The bracketed term increases for \(z\ge1\). Thus the strong-game coefficient is
strictly less than
\((32/9)(601/256+2^{-698})<8.35\). The loss bounds for homogeneous play
and IO now follow from the reduction at the start of
Appendix~\ref{app:rounded}.

\subsubsection{Integer widths, peak space and work}\label{app:roundwork}
We first bound the integer widths and then count the stored words and
operations. An index \(a\) means that the denominator divides
\(J^a=2^{aj_t}\).
We align older grids by shifting left because \(j_t\) never decreases.
Addition uses the larger index. Multiplication adds the indices.
The following bounds include unrounded products.
\[
 \begin{array}{@{}lr@{}}
 \toprule
 \text{Quantity}&\text{Index or bit bound}\\ \midrule
 g,\ d_i,\ \varepsilon &10,\ 8,\ 100\\
 B,\ \eta,\ \gamma_i,\ f,\ X_n,\ P,\ Q\text{ after rounding}&300\\
 \text{Rank-one terms and exact }H &320\\
 X_nM,\ PX_n&620,\ 600\\
 (Q+Q^\top)/2 &300j_t+1\ \text{fractional bits}\\
 Xg,\ g^\top Xg &310,\ 320\\
 a\sigma f\ \text{for integer ticks }a,\ p&600\\
 g_i^\top p,\ a_i &610\\
 z_i,\ D_i &910\\
 \bottomrule
 \end{array}
\]
The wall calculation uses the integer \(1/(\alpha b)=32K_2\).
The point starts at zero. Each increment is an integer multiple of the product
of two quantities with index 300,
so \(2^{600j_{t-1}}p_t\) is integral even after a zero proxy.
For a candidate tick, divide the wall gap by the absolute increment
on the common index-910 grid. Every nonzero increment has magnitude at least
\(J^{-910}\), so every finite candidate is at most \(1+9J^{910}\).
The ceiling computes the tick directly.

For the integer parts, use \(d,t,j\le J,\ \|p\|\le J,\ \|H\|\le2J^2\),
\(\gamma_i\le J,\ \eta\le J^{12}\).
Matrix assembly sums at most \(t\) bounded terms into each entry.
The inverse iteration starts each step with \(\|X_n\|\le3\), and
\(\|P\|\le3L+d\sigma\). Every partial dot product is bounded by \(d\)
times the largest absolute summand, even under cancellation. All other
products between roundings have bounded depth and polynomial magnitude
in \(J\). The light radicand \(U_0 J^{600}\) is an integer in
\((0,3J^{600}]\). A binary search takes \(O(j_t)\) comparisons of squares.
For the two weight formulas put \(U=J^{300}\). On the record branch
let \(\ell=Ua_0\), and on the light branch let \(v=U\tilde u\).
These are positive integers on their respective branches. We compute
\[
 \gamma/\sigma=\left\lceil U^2/(8\ell)\right\rceil,\qquad
 \eta/\sigma=\left\lfloor U^2/(64K_2 v)+1/2\right\rfloor
\]
by integer division with remainder. Bit lengths, shifts and comparisons
suffice for the powers of two and loop counts.
Thus all integers, including temporaries and counters, have \(O(j_t)\)
bits. Schoolbook products and long division need \(O(j_t^2)\) bit operations
and a constant number of word buffers.

Let \(m\) be the number of records at the start of round \(t\).
Keep a constant number of matrix and vector buffers,
\(O(d)\) words per record, \(O(m)\) flags and candidates, one extra slot and
reusable storage for scalars. Even if we keep a second copy while widening the
words, we use
\(O(d^2+(m+1)d)=O(d^2D_d)\) words at any one time. The inverse routine
reuses the same buffers at each iteration, and the learner discards
each approximate inverse after use.

Rebuilding a matrix takes \(O((m+1)d^2)\) integer operations, and each
inversion takes \(O(d^3j_t)\), since
\(N_{\mathrm{inv}}=O(j_t)\).
Computing the velocity, scanning the records, moving the point and compacting
the list together cost \(O(d^2+(m+1)d)\)
per segment. At the endpoint, we need one more rebuild, at most two inversions
and \(O(d^2+j_t)\) operations. As \(D_d\le j_t\), the worst-round
count, including setup, widening and output, is
\[
 O\!\left((m+1)((m+1)d^2+d^3j_t)\right)=O(d^4 D_d j_t).
\]
For the average over \(T\ge1\) rounds, charge each nonfinal segment to
a record permanently removed on that segment. The learner creates at most \(T\)
records. There are also at most \(T\) final segments and \(O(T)\) inversions at
endpoints. Each matrix rebuild or inversion costs \(O(d^3j_T)\)
because \(j_t\le j_T\) for \(t\le T\). This also bounds the average
number of integer operations per round.
We multiply the per-round and average counts by \(O(j_t^2)\)
and \(O(j_T^2)\), respectively, and include \(O(dj_t)\) bit operations
in round \(t\) for reads and query output. This gives both bit bounds
in Theorem~\ref{thm:rounded}.

\clearpage
\section{Further related work and notes on Table~\ref{tab:history}}\label{app:table-notes}
\subsection{Further related work}\label{app:related}
Two distinctions matter for the comparison. Which quantity does the
learner try to predict, and what does it know when it acts? A guarantee
on recovering an objective or predicting one fresh choice need not
bound cumulative regret on adaptive menus.
\paragraph{Inverse optimization and revealed preferences.}
Offline inverse optimization seeks an objective under which given
decisions are optimal. \citet{ahuja} treat linear programs, and
\citet{chan} survey models and applications. \citet{aswani} estimate
the parameters of convex forward problems from noisy solution data, and
\citet{esfahani} allow imperfect information, such as bounded
rationality, a misspecified class of objectives or measurement noise.
Revealed-preference learning infers utility from optimal choices.
\citet{beigman} study statistical learnability. In the online model of
\citet{amin}, a merchant observes a consumer's optimal purchases under linear
utility.

\paragraph{Consistent estimation under i.i.d.\ contexts.}
For noiseless demonstrations with unique expert choices, fix a context
distribution \(P\). Let \(D_T\) be the demonstrations from \(T\)
independent draws and let \(s\) be a fresh, independent context. For each
\(\beta\in(0,1)\), \(\eta\in(0,1]\) and \(T\ge1\) with
\(\Pr\{\operatorname{Bin}(T,\eta)\le d-1\}\le\beta\),
\citet[Proposition~2.1]{fatemi} give
\[
 \Pr_{D_T}\!\left\{\Pr_{s\sim P}(\text{failure on }s\mid D_T)
                         \le\eta\right\}\ge1-\beta .
\]
Their scenario program (6) must have a unique optimizer almost surely.
Failure means that the fitted parameter makes the expert's action suboptimal.
For the incenter estimator, Theorem~2.2 also counts ties as failures.
We assume almost surely that the consistency set has nonempty
interior, ensuring feasibility, and that the incenter program (11)
has a unique optimizer. At fixed confidence both failure bounds
are \(O_\beta(d/T)\). If the two incenter conditions hold at each sample
size from \(1\) to \(T-1\) and the target and features have norm at most
one, Proposition~B.1 gives expected incenter regret
\(O(d(1+\log(T/d)))\) for \(T\ge d+1\).

Their lower bound uses a different scale and a restricted class of estimators.
Consider their Theorem~3.2 with \(k\ge2\) free parameters.
The domain is \(\{1\}\times\R^k\) in \(k+1\) dimensions.
For unit contexts \(s\) and \(a\in[-1,1]\), the features
\((-2|a|+a,as)\) have maximum norm \(\sqrt{10}\), attained at \(a=-1\).
For any measurable action tie rule and \(T\ge k+1\), Proposition~3.5,
Eq.~(18), gives on this scale
\[
 \sup_{\theta^\star,P}\ \inf_{J\in\mathcal J}
 \mathbb E_{\theta^\star,P} R_T(J)\ \ge\ k\log\frac{T+1}{k+1}.
\]
For any \(\xi>0\), one pair \((\theta^\star,P)\) thus gives at least
the right side minus \(\xi\) for every fixed \(J\in\mathcal J\).
These estimators minimize a strictly monotone transform of a nonconstant
affine score over consistent parameters (their Section~3.1).
Their Appendix~B.7 uses only \(t\ge k+1\), allowing arbitrary earlier actions.
Scaling features by \(1/\sqrt{10}\) preserves maximizers and scales every
gap by the same factor. Our updates lie outside this class.

\paragraph{Online inverse optimization.}
\citet{barmann17,barmann} studied regret in online inverse optimization.
The 2020 paper gives the gradient bound in Table~\ref{tab:history}.
The earlier coactive learning analysis of \citet[Theorem~1]{shivaswamy}
applies when the menu is the set of available features. With unit feature
and target bounds, full informativeness and zero slack, their average
regret bound gives \(2\sqrt T\) cumulatively. The Preference Perceptron
updates its weight using only past feedback, so it can commit before
seeing the next menu. The proof of their Lemma~2 matches this bound
for deterministic policies when \(T\le d\) by choosing the target sign
opposite the recommendation on each fresh axis.

\citet{dong} give an
online algorithm for inverse optimization with noisy decisions, and
\citet{besbes} study contextual inverse optimization offline and online.
For exact feedback, \citet[Definition~5.1 and Theorem~5.2,
arXiv v3]{sakauebao} obtain a horizon-free bound under a uniform
gap. In their norm, one \(\Delta>0\) must satisfy
\(w^\top(x_t^\star-x)\ge\Delta\|x_t^\star-x\|\) for every round \(t\)
and every \(x\in X_t\). This implies uniqueness. The algorithm uses a strongly
convex regularizer. The menu diameters, parameter domain diameter and
regularizer range must be uniformly bounded. The
learner need not know \(\Delta\).
\citet[Section~2]{gollapudi} study the same utility loss and action
feedback with the menu available before the learner chooses an action.
They obtain regret bounds of \(O(d\log(2T))\) and \(\exp(O(d\log(2d)))\).
The online Newton step \citep{hazan,sakaue2025} and a projection-free
second-order method \citep{sakauepf} give \(O(d\log(2T))\) regret with
per-round work independent of \(T\) apart from the Newton projection.

For M-convex menus with a uniformly bounded utility range,
\citet[Theorem~4.2 and Appendix~D, arXiv v2]{okisakaue}
give \(O(d\log(2d))\) regret with optimal feedback, allowing tied target
coordinates. With corrupted feedback, their Theorem~5.3 assumes
pairwise distinct target coordinates (Assumption~2.2) and bounds
regret against reports by
\(O((C+1)d\log(2d))\), where \(C\) counts rounds with a nonoptimal
report and is unknown to the learner. Measuring regret against optimal actions
adds at most \(2C\) under our normalization.

\citet[Assumption~3.1 and Theorem~5.1]{kitaoka} bounds the number of mistakes
independently of \(T\) by skipping updates on correct rounds.
The assumptions include a bounded closed convex parameter domain,
uniformly bounded action differences, compact menus with finitely
many extreme points of their convex hulls, unique true optima and
one parameter separating each optimum from all competing extreme
points by a common positive margin. The integer points in our
unit ball are
\(\{0,\pm e_1,\ldots,\pm e_d\}\). For fixed \(w\) and unique optima, the
smallest positive utility gap in this set gives a margin if any menu has a
competitor.

For arbitrary compact menus, the withdrawn preprint of
\citet[v1, Corollary~6]{dewasurendra} reports \(O(d)\) regret
using a multiscale vote that need not be proper.
For the finite construction with a known horizon,
\citet[Table~1]{sakaue2026} lists \(T^{O(d)}\) LO calls per round. This count
excludes the cost of the nonconvex vote maximization. \citet{cai} obtain
\(O(d)\) regret with a proper
learner and \(O(d^2)\) work per round.
The randomized rule of \citet{sakaue2026}, the deterministic proper rule of
\citet{gupta} and the mixture of \citet{sakaue2026small} attain optimal-order
regret for \(T\ge d\) under exact feedback. The mixture also adapts to suboptimal feedback.

\paragraph{Contextual search.}
Contextual search learns a hidden vector from binary feedback on inner
products \citep{lobel,paeslemeschneider}.
Using a trace-square-root potential, \citet[Algorithm~2 and Theorem~2.4]{cosson}
bound expected total absolute loss by \(12\sqrt d\) with \(O(d^2)\) work per
round for adversarial contextual search on the unit ball.
Their learner observes the context before posting a randomized price.
In IO, the learner commits to a linear objective before seeing the menu.
Corruption-robust versions of contextual search \citep{krishnamurthy,paeslemepodimata} are close in spirit to
the corrupted strong game of Theorem~\ref{thm:robust}(c), although the
feedback and losses differ from ours.

\subsection{Notes on Table~\ref{tab:history}}
\paragraph{Arithmetic and tie conventions.}
We count square roots at unit cost for \citet{barmann}, \citet{cai},
\citet{gupta} and \citet{sakaue2026small}. For gradient descent, we
maximize the estimated utility as in \citet[Eq.~(2)]{barmann},
correcting the minimization sign in line~5 of their Algorithm~3.
When an unstarred learner's estimate is zero, we retain it internally and
commit to the fallback in \eqref{eq:estimate}. Every action maximizes the zero
objective.

\paragraph{Measurable tie-breaking.}
For the minimax upper bounds in Section~\ref{sec:lower-bounds}, LO can use
a Borel selector. For a closed cube \(C\), the pairs of objectives and menus
whose maximizers meet \(C\) form a closed set. Indeed, along a convergent
sequence of pairs, take a convergent subsequence of maximizers in \(C\).
Hausdorff convergence puts its limit in the limiting menu and lets us
approximate every competing action, so the limit still maximizes.
Starting with \([-1,1]^d\), repeatedly choose the first closed dyadic child
in a fixed order that meets the maximizer set. The cube centers are Borel
functions and converge to a maximizer. This selection is internal to LO.

\paragraph{Why the starred row counts calls separately.}
The matrix-weights learner of \citet[Section~2.1]{sakaue2026}
chooses a distribution after seeing the menu and samples an action.
The menu may depend on the past but precedes the current draw.
The guarantee is in expectation over the learner's randomness. Conditional on the chosen
distribution, the expected utility equals the utility of the mean action, which
may lie outside the menu.
The call count uses the implementation in Appendix~F
of that paper. It requires rational feedback and an approximate LO
oracle returning a rational feasible point for every rational objective
and positive rational tolerance. The grid requires \((32d^2(t+1)^2+1)^d\) calls
in round \(t\),
at most \((dT)^{O(d)}\) for \(t\le T\) and \(T\ge2\).

\paragraph{Average work.}
The Newton step's worst-round bound also bounds its average work.
The deterministic mixture of \citet{sakaue2026small} can fix its estimate
before seeing the menu. Table~\ref{tab:history} uses \(\Delta_T=0\)
and divides the total work below by \(T\).

In the setting of \citet[Section~5.2, Corollary~8]{sakaue2026small}, the menu
diameter bound is \(G=2\) and a valid width bound is \(W\asymp\sqrt d\).
Substitute these bounds into \(O(GW+\sqrt{GW D_T})\) with \(D_T=\Delta_T\).
For the cost of Algorithm~5, take \(N=d,\ A=I_d,\ M_0=0\)
in that paper's Appendix~D.5.3, equation~(148). The arithmetic bound
becomes \(O(T(d^2+dT)\log(T+2))\). The \(O(T\log(T+2))\)
projections onto the Euclidean ball and products with the identity
add at most \(O(Td\log(T+2))\) work when square roots cost one unit.
The count excludes optimization over the menus.

\paragraph{A single base learner under exact feedback.}
We specialize Algorithm~4 of \citet{sakaue2026small} by fixing
\(\epsilon=1\) before play. On every prefix of optimal reports,
\(N_T(w)=0\) in that paper's notation. By its equation~(2),
\(R_T^{\mathrm{abs}}(w)=R_T^{\mathrm{lin}}(w)\), so Theorem~6 with
\(\epsilon=1\) bounds the linearized regret of Algorithm~4 by
\(O(\sqrt d)\). The linearized regret dominates IO regret. The paper counts
\(O(Td^2\epsilon^{-2}\log(T+2))\) operations for Algorithm~4 on
the ball, excluding projections, coordinate conversions and feedback
correction. Proposition~20 bounds the work of round \(t\) by
\(O(d^3\epsilon^{-4}\log^2(t+2))\). On the ball, the coordinate map
is the identity, and projection and correction cost another \(O(d)\)
per round \citep[p.~56]{sakaue2026small}. Thus Algorithm~4 has regret
\(O(\sqrt d)\) and uses \(O(d^3\log^2(t+2))\) operations in round \(t\) and
\(O(d^2\log(T+2))\) on average with unit-cost square roots. Both work bounds
grow with time.

\paragraph{Conversion of the revocable metric to IO (\(\dagger\)).}
\citet[Section~1 and proof of Corollary~2.2]{gupta} run the strong
learner on disagreements, normalizing each nonzero
\(a=x_t^\star-\hat x_t\) to the unit reply \(a/\|a\|_2\). Since
\(p_t^\top a\le0\le w^\top a\) and \(\|a\|_2\le2\), the IO loss
satisfies \(w^\top a\le\|a\|_2(w-p_t)^\top a/\|a\|_2\le
2(w-p_t)^\top a/\|a\|_2\). At \(R=1\), doubling the bound
\((51/8+0.03/d)\sqrt d\) for their rule that skips small stretches
\citep[Proposition~3.3]{gupta} gives the IO coefficient
\(51/4+0.06/d\). The proposition bounds work by \(O(d^3\log^2(2j))\) in round
\(j\) of the strong game and \(O(Jd^2\log(2J))\) over \(J\ge1\) such rounds.
Each IO prefix has \(J\le T\) disagreements. For \(J=0\), the strong learner
makes no update on the prefix. The proof of their Corollary~2.2 uses the same
device. \citet[Definition~4.1]{kitaoka} skips both the parameter update
and the internal state update on correct rounds in online inverse
integer linear optimization. The reduction
adds one LO call and \(O(d)\) operations per IO round, including a square root
on disagreement. We write \(\log(2t)\) and \(\log(2T)\) so that the bounds stay
positive in the first round.

\paragraph{Our learner.}
Table~\ref{tab:history} reports Theorem~\ref{thm:clock}.
Only the additional exact operations and comparisons count toward
the quadratic bound. Appendix~\ref{cl:work} includes initialization,
simultaneous deadlines and canceled work.

\end{document}